\documentclass[12pt]{article}

\usepackage[utf8]{inputenc}
\usepackage[margin=1in]{geometry}
\usepackage{setspace}
\usepackage{color}
\usepackage{verbatim}
\usepackage{mathrsfs}
\usepackage{amsmath}
\usepackage{amsthm}
\usepackage{amssymb}
\usepackage{amsfonts}
\usepackage{bbm}

\usepackage[authoryear,round]{natbib}
\usepackage[
  bookmarks=false,
  breaklinks=false,
  pdfborder={0 0 1},
  backref=section,
  colorlinks=true
]{hyperref}
\hypersetup{allcolors=blue}

\usepackage{subcaption}
\usepackage{tikz}
\usepackage{epstopdf}
\usepackage{caption}
\usepackage[titletoc, title]{appendix}
\usepackage{enumitem}
\usepackage{accents}

\newcommand{\red}[1]{{\color{red} #1}}

\newcommand{\argmax}{\mathop{\arg \max}}
\newcommand{\argmin}{\mathop{\arg \min}}

\MakeRobust{\underaccent}
\newcommand{\ubar}[1]{\underaccent{\bar}{#1}}

\theoremstyle{plain}

\theoremstyle{plain}
\newtheorem{thm}{\protect\theoremname}
\newtheorem{lem}{\protect\lemmaname}
\newtheorem{prop}{\protect\propositionname}
\theoremstyle{definition}
\newtheorem{defn}{\protect\definitionname}
\newtheorem{example}{\protect\examplename}
\theoremstyle{plain}

\providecommand{\lemmaname}{Lemma}
\providecommand{\propositionname}{Proposition}
\providecommand{\theoremname}{Theorem}
\providecommand{\examplename}{Example}
\providecommand{\definitionname}{Definition}

\begin{document}
\title{Robust Delegation\thanks{We thank Nageeb S. Ali, Benjamin Brooks, Gabriel Carroll, Wouter Dessein, Th{\'e}o Durandard, Piotr Dworczak, Alex Frankel, Andrea Galeotti,  Johannes H\"orner, Jiangtao Li, Shota Ichihashi, Andreas Kleiner, Nenad Kos, Daniel Kr{\"a}hmer,  Xiao Lin, Elliot Lipnowski, Andrea Prat,
Daniel Rappoport, Doron Ravid, Jakub Steiner, Frank Yang, Andy Zapechelnyuk, Mu Zhang, 
and the participants of several seminars and conferences for their useful comments and suggestions. All mistakes are, of course, our own. Funding from NSFC (Grant No. 72273007) is
gratefully acknowledged.}}
\author{Ricardo Alonso\thanks{Department of Management, London School of Economics and CEPR. \emph{e-mail}:
r.alonso@lse.ac.uk.},$~$ Tan Gan\thanks{Department of Management, London School of Economics. \emph{e-mail}:
t.gan2@lse.ac.uk.} $~$ and Ju Hu\thanks{National School of Development, Peking University. \emph{e-mail}:
juhu@nsd.pku.edu.cn.}}
\maketitle
\begin{abstract}
\begin{singlespace}

We study delegation rules by principals uninformed of underlying states
(external uncertainty) and  preferences of better-informed agents (internal
uncertainty). Under rich internal uncertainty about how the agent trades off
different actions when constrained, making any delegation rule
flexible—allowing all intermediate
choices between permitted actions—improves the principal’s worst-case
payoff. This provides a rationale for convex delegation sets and, in one
dimension, for interval delegation, without imposing parametric assumptions on
primitives. Internal uncertainty can justify greater discretion, allowing
actions never optimal for the principal in any state; and a version of
the ally principle holds: alignment along enough dimensions implies
unconstrained delegation.

\end{singlespace}

\medskip{}



\textbf{Declarations of interest: }none

\end{abstract}
\thispagestyle{empty}\linepenalty=2000

\pagebreak{}

\section{Introduction}



Rules help organizations cope with two distinct sources of uncertainty (\cite{CyertMarch1963}). The first is \textit{external}: fluctuations in the competitive environment, operational constraints,
or technological developments alter the set of decisions
an organization should ideally undertake. The second is \textit{internal}:
heterogeneity in the preferences, skills, and
beliefs of the individuals charged with making those decisions. Starting with \cite{Holmstrom1984}, the delegation literature has explored how external uncertainty
shapes decision-making processes and organizational boundaries. However, \cite{CyertMarch1963} stress that internal uncertainty may
be more consequential for the rules that firms elect to implement:

\begin{quotation}
``...we cannot assume that a rational manager can treat the organization as a simple instrument in his dealings with the external world. Just as he needs to predict and attempt to manipulate the `external' environment, he must predict and attempt to manipulate his own firm. Indeed, our impression is that most actual managers devote much more time and energy to the problems of managing their coalition than they do to the problems of dealing with the outside world.''\footnote{\cite{CyertMarch1963}, pp. 205-206.}
\end{quotation}

In this paper, we fill this gap by incorporating internal uncertainty
in the design of organizational rules. Internal uncertainty is particularly
salient in jobs exhibiting high rotation or turnover---which
are often accompanied by limited screening---because these
features widen the heterogeneity of the preferences of those performing
them.\footnote{Heterogeneity of decision-maker preferences also resonates with the garbage-can perspective of \cite{CohenMarchOlsen1972}, who argue that shifting goals and fluid participation make preferences highly unpredictable. See also \cite{Gibbons2013CMatFifty}. The quote from \cite{CyertMarch1963} was also cited in \cite{Gibbons2013CMatFifty}.} Similarly, moves to team production and collective decision-making make outcomes more unpredictable, as bargaining among agents broadens the set of outcomes that the principal may face, even under symmetric information.\footnote{Collective bargaining dynamics generate diverse and often unstable equilibria that complicate predictions (\cite{HLW24}). Group preference aggregation can yield cycles and paradoxes, such as the Condorcet paradox, further heightening unpredictability (\cite{ListPettit2014}).
Collective performance depends on dynamic processes of team formation, coordination, and adaptation, which introduce additional sources of unpredictability beyond individual decision-making---see \cite{Gersick1988,Gersick1989,ArrowMcGrathBerdahl2000}.}

Our main finding is that (internal) uncertainty about how agents
make trade-offs renders \emph{flexible} rules---specifically, convex
delegation rules---\emph{robustly} optimal. This stands in
stark contrast to the Bayesian benchmark when preferences are known, as
optimal delegation rules can be quite intricate, forcing the agent at times to choose between extreme actions, even in unidimensional
environments.\footnote{For instance, the principal may want to force the
agent to choose between extremes to (i) incentivize information acquisition
\citep{Szalay2005,BallGao24}; (ii) control his bias or make him more responsive
to his information \citep{Alonso2008a}; (iii) screen agents to learn the distribution of the state \citep{kraehmer2016optimal}; or (iv) suppress his reputational
incentives \citep{rappoport2022reputational}.}
However, when the principal is uncertain about how the agent trades off losses between extreme actions, she worries that inflexible rules may perform poorly when the agent's preferences are unfavorable to her and optimally offers a compromise by allowing all intermediate actions. 

To explore these ideas formally, we consider the following delegation problem: a principal (she) must select an action $a\in A$ to maximize her utility
$v(a,\theta)$; she does not know the state $\theta\in\Theta$, so
she delegates the choice to an agent (he) who privately observes $\theta$
but whose preferences $u(a,\theta)$ may differ. The
principal restricts the agent’s discretion through a delegation set
$D\subset A$, i.e., the subset of actions from which the agent can choose.
There are two distinct sources of uncertainty. External uncertainty concerns the state $\theta$ and is captured
by the principal's prior belief $F(\theta)$. Internal uncertainty concerns the agent's payoff function $u$ and is formalized by a class of possible utility
functions $\mathscr{U}$; the principal evaluates each delegation set by its worst-case performance over $\mathscr{U}$ as in \cite{GILBOA1989141}.

To highlight the complexities arising from internal uncertainty, suppose that a principal delegates investments in technology and marketing $a=(a_{1},a_{2})\in A\subset\mathbb{R}^{2}$ to an agent. The principal's
optimal choice is $(a_{1}^{P},a_{2}^{P})=(\theta_{1},\theta_{2})$, and, through
past observations, she learns that, under full delegation, the agent's choice is $(\theta_{1}+b,\theta_{2})$, where $\theta=(\theta_{1},\theta_{2})\in\Theta_{1}\times\Theta_{2}$
is the underlying state and $b>0$. This information about the \emph{bias} $(b,0)$ suffices, given her prior $F$, to compare full delegation with centralization (i.e., imposing her ex ante
optimal choice).

\begin{figure}[t!]
\centering

\begin{subfigure}[h]{0.32\textwidth}
  \centering
\begin{tikzpicture}[every node/.style={font=\scriptsize}, scale=0.8]
    \draw[fill = gray!30] (0, -0.5) -- (2.5, -0.5) -- (2.5, 3.5) -- (0, 3.5);

    \draw[->, >=latex] (-0.5, 1.5) -- (5,1.5) node[right] {$a_1$};
    \draw[->, >=latex] (0,-1) -- (0,4) node[above] {$a_2$};

    \node at (1,0.7) {$D$};
    
    \fill[green] (1.5, 1.5) circle (2pt) node[above, black] {$(\theta_1,
      \theta_2)$};
    
    \fill[red] (3.5,1.5) circle (2pt) node[black, xshift=.9cm, yshift=-1.1cm]
      {$(\theta_1 + b, \theta_2)$};
    \draw[->, >=latex] (4.3, .35) -- (3.6, 1.4);
    \draw (3.5,1.5) circle (1);
    \fill (2.5, 1.5) circle (2pt);
    \node at (2.5, -0.8) {$\bar{a}_1$};
\end{tikzpicture}
\caption{$\beta = 0.$}
\label{Quadratic_fig1}
\end{subfigure}
\hfill
\begin{subfigure}[h]{0.32\textwidth}
  \centering
\begin{tikzpicture}[every node/.style={font=\scriptsize}, scale=0.8]

    \draw[fill = gray!30] (0, -0.5) -- (2.5, -0.5) -- (2.5, 3.5) -- (0, 3.5);

    \draw[->, >=latex] (-0.5, 1.5) -- (5,1.5) node[right] {$a_1$};
    \draw[->, >=latex] (0,-1) -- (0,4) node[above] {$a_2$};

    \node at (1,0.7) {$D$};
    
    \fill[green] (1.5, 1.5) circle (2pt) node[above, black] {$(\theta_1,
      \theta_2)$};
    
    \fill[red] (3.5,1.5) circle (2pt) node[black, xshift=0.9cm, yshift=0.7cm]
      {$(\theta_1 + b, \theta_2)$};
    \draw[->, >=latex] (4.2, 2.15) -- (3.6, 1.6);
    \draw[rotate around={-45:(3.5,1.5)}] (3.5,1.5) ellipse (1.3 and 0.5);
    \fill (2.5, 2.24) circle (2pt);
    \node at (2.5, -0.8) {$\bar{a}_1$};
\end{tikzpicture}
\caption{$\beta < 0.$}
\label{Quadratic_fig2}
\end{subfigure}
\hfill
\begin{subfigure}[h]{0.32\textwidth}
  \centering
\begin{tikzpicture}[every node/.style={font=\scriptsize}, scale=0.8]

    \draw[fill = gray!30] (0, -0.5) -- (2.5, -0.5) -- (2.5, 3.5) -- (0, 3.5);

    \draw[->, >=latex] (-0.5, 1.5) -- (5,1.5) node[right] {$a_1$};
    \draw[->, >=latex] (0,-1) -- (0,4) node[above] {$a_2$};
    \draw[very thick, red] (2.5, -0.5) -- (2.5, 3.5);

    \node at (1,0.7) {$D$};
    
    \fill[green] (1.5, 1.5) circle (2pt) node[above, black] {$(\theta_1,
      \theta_2)$};
    
    \fill[red] (3.5,1.5) circle (2pt) node[below, black, xshift=.2cm, yshift =
      -.1cm] {$(\theta_1 + b, \theta_2)$};
    \node at (3.2, 2.6) {$A_D(\theta)$};
    \node at (2.5, -0.8) {$\bar{a}_1$};
\end{tikzpicture}
\caption{$A_D(\theta).$}
\label{Quadratic_fig3}
\end{subfigure}
  \caption{The agent's choice under the delegation set
  $D=\{a:\, a_{1}\leq\overline{a}_{1},\ a_{2}\in\Theta_{2}\}$.}
  \label{Quadratic}
\end{figure}
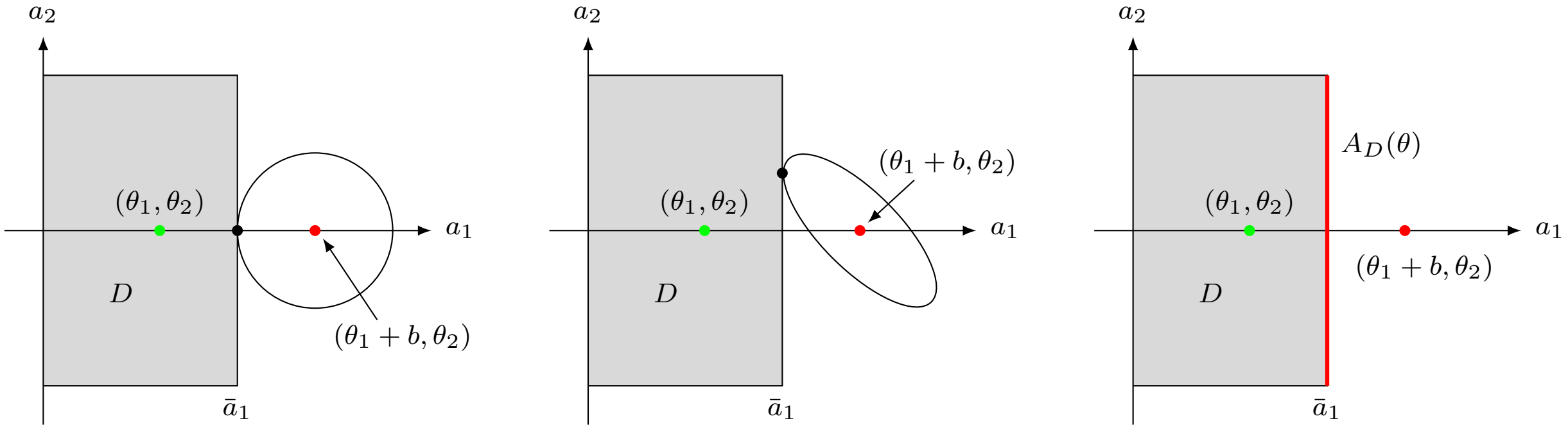

The principal may want to improve upon full delegation by imposing an upper cap $\overline{a}_{1}$ only on
the technology investment as in Figure \ref{Quadratic_fig1}. Such a cap can be rationalized under a standard quadratic loss, $u(a,\theta)=-(a_1-\theta_1-b)^2-(a_2-\theta_2)^2$: when the cap binds, the agent lowers his technology investment to $\overline{a}_1$ while leaving marketing at $\theta_2$.

However, this canonical quadratic preference implicitly assumes that the agent weighs deviations in technology and marketing equally and separately. In practice, the principal may well suspect that the agent might view the two investments as either substitutes or complements, and so consider
$u(a,\theta)=-\alpha_{1}(a_{1}-\theta_{1}-b)^{2}-\alpha_{2}(a_{2}-\theta_{2})^{2}+\beta(\theta)(a_{1}-\theta_{1}-b)(a_{2}-\theta_{2})$, with $\alpha_{1},\alpha_{2}>0$ and $\beta(\theta)$ of either sign with $\beta(\theta)^2<4\alpha_1\alpha_2$. However, if $\alpha_{1}$, $\alpha_{2}$, and $\beta(\theta)$ are unknown, the agent's response to a binding cap can still lie anywhere on the boundary segment $A_{D}(\theta)=\{\overline{a}_{1}\}\times\Theta_{2}$---see Figures \ref{Quadratic_fig2} and \ref{Quadratic_fig3}. A seemingly innocuous cap on $a_{1}$ may thus backfire by pushing the agent toward an extreme marketing investment.

As the example illustrates, bias captures only one aspect of the agent’s preferences, so focusing on bias alone can lead to misleading conclusions about optimal delegation rules. We therefore distinguish the principal's uncertainty about the agent's bias from her uncertainty about how he evaluates losses from suboptimal actions. For each state $\theta$, the principal knows the set $A^{*}(\theta)\subset A$ of actions the agent might choose under full delegation; relative to her preferred action $a_P(\theta)$, this set determines the agent's possible biases. By contrast, when the agent's preferred action lies outside a proposed delegation set $D$, she is uncertain how he compares the losses from the permitted actions in $D$. This distinction reflects the different informational requirements of two problems: the binary choice between centralization and full delegation requires knowledge only of the bias, whereas the finer problem of constrained delegation requires estimates of the agent's rates of substitution across dimensions.\footnote{Screening at the hiring stage is typically better at identifying the agent's bias, which requires estimating only his unconstrained choice, than at predicting his choices under arbitrary constraints. Indeed, when the class of admissible preferences is sufficiently rich, the agent's behavior under one constraint need not reveal the curvature of his utility function, and hence need not allow the principal to predict his choice under another.}

Our main result is that, when the principal faces Knightian uncertainty about
how the agent trades off losses across dimensions, making a rule \emph{more
flexible} by allowing any intermediate choice (weakly) improves the principal's
max--min payoff, regardless of the nature of bias uncertainty. Formally, replacing any delegation set by its convex hull (weakly) leads to a worst-case improvement---see
Theorem \ref{theorem:convex}---so that there is always a \emph{convex}
delegation set that is max--min optimal. This finding relies on the characterization of $A_{D}(\theta)$ in
terms of the points on $D$ that are \textit{visible} from the agent's
preferred actions $A^{*}(\theta)$---see Lemma \ref{lem: admissible_segment}---together
with the geometric properties of visible sets---specifically, how
they vary when $D$ is replaced by its convex hull $\mathrm{co}D$. A practical implication is that principals concerned that agents with unknown preferences may exploit formal rules at the expense of organizational performance\footnote{See, for instance, \cite{EdererHoldenMeyer18} for examples of gaming in organizations.} optimally respond by implementing \textit{flexible} rules: if two actions are permitted, so are 
all intermediate actions between them.

We next examine how preference
alignment shapes discretion. A central tenet of the theory of delegation---the \textit{ally principle}---posits that principals place fewer
restrictions on agents whose preferences are state-wise closer to their own.\footnote{For instance, \cite{Holmstrom1984} shows that the ally principle holds when restricting delegation sets to intervals; \cite{Alonso2008a} provide conditions for
interval delegation to be optimal with sufficient alignment; and \cite{Dessein2002} shows that a principal will prefer to engage in unconstrained delegation rather than ask the agent for advice when the
bias is sufficiently small.} We obtain two similar results in multidimensional
environments plagued with internal uncertainty. First, if the agent's
unconstrained choice coincides with the principal's along some dimensions
(which we dub ``aligned dimensions''), then a small enough bias in the other
dimensions will lead the principal to put no restrictions on the agent's
choice. For instance, in our example above, there is a bias $\underline{b}>0$
on the choice of technology such that the principal \emph{fully} delegates to
the agent whenever $b\leq\underline{b}$.\footnote{For example, if the state is
uniformly distributed and the principal's payoff is $-||a-\theta||^2$, then we can set $\underline{b}=1/\sqrt{12}$.} Second,
for a fixed bias along the ``misaligned dimensions,'' it is optimal to remove
\emph{all} constraints on the agent if there are sufficiently many aligned
dimensions (Proposition \ref{prop:Aligned-Misaligned}). This perspective is
consistent with practitioners’ views that excessive micromanagement can be
counterproductive; for example, hospitals rarely impose strict quotas on
resource utilization, including diagnostic testing, in Emergency Departments
(ED) despite increased utilization by physicians (in certain categories) when such tests
produce little benefit relative to their cost (see
\cite{AbaluckAghaKabrhelVenkatesh2016}, \cite{Chan2018},
\cite{mullainathan2022}).

Do principals react to internal uncertainty by reducing agents' discretion? A naive view answers yes: more discretion opens the door for more agent misbehavior when preferences are unknown. Our main result points to the opposite: judiciously increasing discretion, by making rules more flexible, (weakly) improves the principal's worst-case payoff---see Theorem \ref{theorem:convex}. To elucidate this question, we analyze
a multidimensional setting with radially symmetric (external)
uncertainty. Our first specification considers a known bias: the agent's unconstrained preferred decision is $\theta$, while
the principal's is $\lambda\theta$, with $\lambda\leq1$.
The simplicity of this setup allows us to solve both the Bayesian
case (known preferences) and the robust case (unknown preferences). As the agent overreacts to the state, the principal sets in the Bayesian
case a cap $r_{S}(\lambda)$ on the size of any permitted choice;
this cap increases smoothly as the agent is more aligned (i.e., as
$\lambda$ increases). By contrast, the max--min solution exhibits \textit{bang-bang}
behavior: it puts no constraints on the agent when sufficiently
aligned (i.e., when $\lambda>1/2$) but eliminates all agent
discretion when misaligned (i.e., when $\lambda<1/2$)---see Proposition
\ref{prop:Ball-Robust}. We also show that the bang-bang nature of optimal rules persists when uncertainty over the agent's bias increases, even though the principal is less willing to fully delegate as the size of $A^*(\theta)$ grows---see Proposition
\ref{prop:Ball-Robust}. 

These findings speak to the heterogeneous organizational responses in environments
with high employee rotation or job turnover. For example, in wholesalers'
fulfillment centers or multinational fast-food chains, employee rotation
is a common practice; workers are seldom paid based on performance; tasks are standardized and worker discretion is limited.\footnote{For example, in fast-food restaurants, employees
must adhere to predefined cooking times, portion sizes, and customer
service scripts, reducing their ability to make independent decisions
(\cite{Barker93}).} By contrast, rotation programs in knowledge-intensive
industries (e.g., consulting or engineering) often involve learning
multiple roles, allowing employees to develop broader competencies
and exercise greater autonomy in decision-making (\cite{CampionCheraskinStevens1994}, \cite{HackmanOldham1980}). In our framework, low-powered incentives and a short tenure imply weak alignment (low \(\lambda\)) and hence tighter rules; stronger career concerns in knowledge work imply higher \(\lambda\) and thus greater discretion.

While our analysis showcases the value of flexibility in complex, multidimensional
decision-making environments, we also examine the unidimensional case
$A\subset\mathbb{R}$, as the availability of general characterizations of optimal rules in the absence of internal uncertainty allows us to clarify the role of internal uncertainty. For instance, a direct
implication of the optimality of convex delegation sets
is that \textit{interval delegation} is max--min optimal regardless of the distribution of the underlying state. Moreover, robust
delegation exhibits two distinctive properties not observed in Bayesian
settings. First, delegation is \textit{tight}: the principal never
allows actions she would categorically reject if she knew $\theta$.
Second, the “\emph{ally principle}” holds. These two properties hold because, in the unidimensional context and when delegation sets are intervals, preference uncertainty for a fixed bias does not translate into choice uncertainty.

Our baseline model takes a Knightian approach to internal uncertainty and a Bayesian
approach to external uncertainty. We show in Section~\ref{sec:Extensions} that our results hold if the principal is instead uncertain over the distribution of the state. This allows us to restate our main insight more generally: when the principal faces fundamental uncertainty about how the agent trades off losses across dimensions, greater rule flexibility weakly increases her max--min payoff, regardless of the nature of external and bias uncertainty.

We also show in Section~\ref{sec:Extensions} that decision-contingent monetary transfers do not improve the principal's max--min payoff: as she does not know how the agent trades off his decision payoffs against money, transfers only add a second layer of uncertainty---see Proposition~\ref{prop_moneyandDelegation}. This clarifies why it is often difficult to design clear and strong monetary incentives for complex tasks. Finally, we explore the robustness of our results in the unidimensional case by allowing the principal to know more about how the agent trades off losses. We show that the optimality of interval delegation is monotone in this trade-off uncertainty: if an interval is optimal when the principal knows more about the agent's trade-offs, it remains optimal when she knows less---see Proposition~\ref{prop_monotoneOptimal}. Moreover, interval delegation remains max--min optimal when the principal knows that the agent's payoff is supermodular, as is typically assumed in the delegation literature---see Proposition~\ref{prop_supermodular}.

The rest of the paper is organized as follows. We next review the literature, and Section \ref{sec:The-Model} sets out the model. Section \ref{sec:Convex} provides our main
result on the optimality of convex delegation sets. Section \ref{sec:Unidimensional}
studies max--min optimal delegation sets in the unidimensional
case, while Section \ref{sec:Multidimensional} studies the multidimensional
case. Section \ref{sec:Extensions} explores some extensions, and we conclude in Section \ref{sec:Conclusion}. All proofs
are relegated to the appendices.

\paragraph{Literature Review}
\label{sec:Literature_Review}

This paper relates to three strands of the literature. The first is robust
mechanism design, in which the designer has limited knowledge of the
environment and typically evaluates mechanisms by their worst-case performance;
see \cite{Carroll19} for a survey. \cite{BergemannMorris05} and
\cite{ChungEly2007} relax the designer's knowledge of agents' beliefs and
higher-order beliefs, and \cite{BrooksDu21,BrooksDu24} take the worst case over
the information that agents hold. Other papers take the worst case over
fundamentals the designer does not know, such as the technology in moral hazard
problems \citep{Carroll15,DaiToikka2022}, or the distribution of 
values \citep{Carroll17,Auster18,KimKos26}. \cite{LiDworczak24} relax the designer's knowledge of how
strategically unsophisticated agents choose among strategies they cannot rank.
Robust approaches have also been applied to delegation
\citep{Frankel14,Malladi22,GuoShmaya23,HeLiLiYe26}, regulation
\citep{GuoShmaya25,DurandardGhersengorin25}, and sequential search
\citep{SchlagZapechelnyuk21,DurandardVaidyaXu25,AusterChe25}, often with worst-case regret
or the worst-case ratio to the optimal payoff as the criterion.

The paper most closely related to ours is \cite{Frankel14}, which also studies a
robust multidimensional delegation problem with uncertainty about the agent's
preferences. In his model, the agent performs repeated one-dimensional tasks,
and the principal knows little about the agent's preferences beyond their being
supermodular within each task and additively separable across tasks. In the
language of our paper, the principal faces full uncertainty over the bias, but her uncertainty over how
the agent makes trade-offs is limited: additive separability pins down how the agent weighs
losses across dimensions, and supermodularity disciplines the trade-off within
each task. The uncertainty in \cite{Frankel14} is thus orthogonal to ours, where bias
uncertainty can be arbitrary but trade-off uncertainty is rich. This
distinction has implications for delegation: quota rules that are max--min
optimal in his setting are not optimal under the trade-off uncertainty
considered here.

Second, our paper relates to the theoretical literature on delegation, which
studies how an uninformed principal delegates decisions to an informed agent
when transfers are not allowed. Following the analysis of interval delegation in
\cite{holmstrom1977incentives,Holmstrom1984}, subsequent work has
explored how preference misalignment and external uncertainty shape the optimal
delegation set, primarily in the unidimensional case.\footnote{See, for example,
\cite{Melumad1991}, \cite{Alonso2008a}, \cite{AmadorBagwell2013}, and
\cite{KolotilinZapechelnyuk25}.} A recurring goal in this literature is to
identify conditions under which interval delegation is optimal. These conditions
are mostly technical, often lack a clear economic interpretation, and may fail
in reasonable applications. We contribute a distinct rationale
for interval delegation, rooted in uncertainty about the agent's preferences that does not rely on parametric
assumptions.

There are fewer contributions on multidimensional delegation, reflecting the
difficulty of high-dimensional screening problems. \cite{Frankel16} shows that,
in a Gaussian--quadratic environment with constant biases, capping a weighted
average of the agent's actions is exactly optimal. \cite{kleiner2026} develops a
general approach to the problem, and
provides necessary and sufficient conditions for an arbitrary mechanism,
including a stochastic one, to be optimal. Both papers focus on external uncertainty and highlight how optimal delegation rules leverage knowledge of the agent's
preferences, especially how he trades off actions across dimensions. We focus instead on internal uncertainty and ask what the
principal should do when she does not know these trade-offs.

Third, the paper contributes to the organizational design literature on why
firms rely on flexible rules and how such rules affect gaming and manipulation.
Simple rules that allow flexible choices reduce ambiguity and enhance clarity,
thereby limiting
interpretive discretion (\cite{BevanHood2004BMJTargets}); improve
enforceability by making compliance more easily verifiable
(\cite{Kaplow1992RulesVsStandards,SullEisenhardt2015SimpleRules}); and shift
emphasis from output-based performance metrics---often
susceptible to distortion---to process-oriented behaviors that are less
susceptible to strategic effort reallocation
(\cite{HolmstromMilgrom1991Multitask}). We add to this literature by showing
that principals concerned with worst-case performance under uncertainty about
agents' responses to complex constraints will favor flexible rules.

\section{The Model}\label{sec:The-Model}

\paragraph{Notation}
For any set $D$, let $D^{c}$ and $\mathrm{cl}D$ be its complement and closure; $\mathrm{aff}D$ and $\mathrm{dim}D$ be its affine hull and its dimension,
and $\mathrm{co}D$ and $\overline{\mathrm{co}}D\equiv\mathrm{cl}(\mathrm{co}D)$ be its convex hull and the closed convex hull. For any vector $x \in \mathbb{R}^n$, let $\|x\|$ be the standard
Euclidean norm; $d(x,D)$ the distance from $x$ to the set $D$; and $(x)_{+}\equiv(\max(0,x_{i}))$ and $(x)_{-}\equiv(-x)_{+}$
be the componentwise positive and negative parts.

\paragraph{Environment} 
A principal (she) and an agent (he) need to make a decision. Payoffs depend
on the action $a\in A\subset\mathbb{R}^{n}$ and the state of the world
$\theta\in\Theta\subset\mathbb{R}^{m}$, where $A$ is nonempty, compact,
and convex and $\Theta$ is nonempty and compact.
The agent knows the state $\theta$ but the principal does not; she believes
that its realization is distributed according to a probability measure $F$
with density $f$.

\paragraph{Preferences and Uncertainty}

The principal's payoff $v(a,\theta)$ is continuous in $(a, \theta)\in A\times\Theta$ and
quasiconcave in $a$ for each $\theta$. The principal has partial
knowledge of the agent's preferences: she knows that the agent's payoff
function $u: A \times \Theta \rightarrow \mathbb{R}$ belongs to a set
$\mathscr{U}$, which captures the extent of her uncertainty over the agent's
preferences.

To formally describe $\mathscr{U}$, we distinguish the principal's
uncertainty regarding the agent's bias from her uncertainty regarding how the agent
trades off losses associated with suboptimal actions. First, the principal knows
that the agent's payoff function $u$ is Borel measurable in $(a,\theta)$
and continuous in $a$, and that its unique state-wise maximizer
$a^*(\theta)$ belongs to $A^*(\theta)\subset A$. We assume that the
correspondence $A^*:\Theta\rightrightarrows A$ is nonempty-valued,
closed-valued, and weakly measurable.\footnote{A correspondence $\Gamma$
from a measurable space $(X,\mathcal{F})$ to a topological space $Y$ is
weakly measurable if, for every open $W\subset Y$, the set
$\{x\in X:\Gamma(x)\cap W\neq\emptyset\}$ belongs to $\mathcal{F}$.
See Definition 18.1 in \citet{aliprantis2006infinite}. On $\Theta$ and $A$
we use their Borel sigma-algebras.}
Thus, $\mathscr{U}\subseteq\mathscr{U}_{A^*}$, where
\[
\mathscr{U}_{A^*} \equiv \bigcup_{\substack{\text{measurable}\\ \text{selector
} a^* \text{ of }A^*}}
 \left\{u \,: \, u \text{ is measurable,
    continuous in } a \text{, and } \argmax_{a \in A}
    u(a, \theta) = a^*(\theta), \,\,\forall \theta \right\}.
\]

Second, the principal does not know how the agent trades off between available
choices when $a^{*}(\theta)$ is unavailable, although she knows that his utility function satisfies some regularity conditions. As we will show, these conditions help her narrow considerably her uncertainty over the agent's choice.
In our leading specification, the principal knows that
the agent's preference is strictly quasiconcave; if we let $\mathscr{U}_{qc} \equiv \left\{u :~
    u\text{ is strictly quasiconcave in } a \right\}$, then 
\[
  \mathscr{U} = \mathscr{U}_{A^*} \cap \mathscr{U}_{qc} .
\]
Apart from this leading specification, our results hold under a wide range of specifications of the uncertainty set
$\mathscr{U}$. To describe them, we introduce some definitions. First, a
payoff function $u$ is \emph{strictly
star-shaped} in $a$ if for every $\theta$ there is a vantage point $a^*(\theta)$ such that $u(a, \theta) < u(\lambda a+(1-\lambda)a^{*}(\theta),
\theta) < u(a^{*}(\theta), \theta)$ holds for any $a\neq a^{*}(\theta)$ and any
$\lambda\in(0,1)$.\footnote{The nonempty upper contour sets of strictly star-shaped functions are star-shaped sets with vantage point $a^*(\theta)$. Star-shaped sets generalize convex sets, as convex sets are star-shaped with every point being a vantage point.} We can then define the class of strictly
star-shaped payoff functions, $\mathscr{U}_{ss} \equiv\left\{u:~ u\text{ is strictly star-shaped in }a \right\}$.
Second, a payoff function $u$ is \emph{generalized quadratic} in $a$ if
there exist measurable matrix-valued functions
$W_1,W_2:\Theta\rightarrow\mathbb{R}^{n\times n}$ such that
\begin{equation}\label{RD:eq:two-term}
 u(a,\theta)=
 -\big\|[W_1(\theta)(a-a^*(\theta))]_+\big\|^2
 -\big\|[W_2(\theta)(a-a^*(\theta))]_-\big\|^2.
\end{equation}
Here, we allow for directional asymmetries along every dimension.
Ordinary weighted quadratic payoff functions are obtained by setting
$W_1(\theta)=W_2(\theta)=W(\theta)$, with $W(\theta)$ nonsingular.
We define
\[
 \mathscr{U}_{gq}\equiv
 \{u\in\mathscr{U}_{qc}:u\text{ is generalized quadratic in }a\}.
\]

We have
$\mathscr{U}_{gq}\subseteq\mathscr{U}_{qc}\subseteq\mathscr{U}_{ss}$.
Consequently, moving from $\mathscr{U}_{A^*}\cap\mathscr{U}_{gq}$ to
$\mathscr{U}_{A^*}\cap\mathscr{U}_{qc}$, or from
$\mathscr{U}_{A^*}\cap\mathscr{U}_{qc}$ to
$\mathscr{U}_{A^*}\cap\mathscr{U}_{ss}$, increases the uncertainty faced
by the principal. Unless otherwise specified, all our results hold for
any $\mathscr{U}$ satisfying
\begin{equation}\label{eq:uncertainty}
 \mathscr{U}_{A^*}\cap\mathscr{U}_{gq}
 \subseteq\mathscr{U}\subseteq
 \mathscr{U}_{A^*}\cap\mathscr{U}_{ss}.
\end{equation}


\paragraph{Robust delegation problem}

The principal delegates the choice of action to the better-informed agent by offering a compact set $D\subset A$ from
which he chooses his preferred action. We refer to $D$ as
a delegation set. Given $D$, if the agent's payoff function is $u$
and the state is $\theta$, he will choose an action, 
\[
\tilde{a}(\theta;u,D)\in\argmax_{a\in D}u(a,\theta).
\]

How the agent breaks ties when indifferent among multiple actions is
inconsequential for the baseline results under
(\ref{eq:uncertainty}).\footnote{See the remark after the proof of
Proposition \ref{prop:V_I=V_U} in the appendix.}
For ease of exposition and consistent with our robust approach, we assume
that the agent breaks ties to the principal's disadvantage.

Since the principal considers every $u\in\mathcal{\mathscr{U}}$
possible, she adopts a \emph{robust design} approach: she evaluates the performance of a delegation set $D$ by
its \emph{worst-case expected payoff}. This allows, however, two different
formulations of the principal's problem. First, under an ex ante minimization
perspective, the principal would solve: 
\begin{equation}
V^{U}\equiv\sup_{D}\inf_{u\in\mathscr{U}}\mathbb{E}_{F}[v(\tilde{a}(\theta;u,D),\theta)].\label{eq: definition V_U}
\end{equation}
Second, under a state-by-state minimization perspective, the principal
solves: 
\begin{equation}
V^{I}\equiv\sup_{D}\mathbb{E}_{F}[\inf_{u\in\mathscr{U}}v(\tilde{a}(\theta;u,D),\theta)].\label{eq: definition V_I}
\end{equation}

The key distinction between these two design problems lies
in the principal’s beliefs about the relationship between uncertainty
over preferences and uncertainty over states. In (\ref{eq: definition V_U})
the principal assumes that these uncertainties are independent, so she is concerned with the worst-case performance of an agent when averaging across states. In contrast, (\ref{eq: definition V_I}) allows for the possibility that they may be correlated, so that she must guard against the worst-case agent for each possible state. 
Clearly, $V^{I}\leq V^{U}$ as statewise minimization permits a different choice in each state. 
However, given the richness of preferences entertained by the principal, both objectives lead to the
same solutions.
\begin{prop}\label{prop:V_I=V_U}
The two max--min designs (\ref{eq: definition V_U}) and (\ref{eq: definition
V_I}) are equivalent in the sense that (i) $V^U = V^I$, and (ii) optimal
delegation sets coincide. Moreover, both problems admit a solution.
\end{prop}

Given this equivalence, in what follows we focus on the principal's problem
formalized by (\ref{eq: definition V_I}). In general, the solution to (\ref{eq:
definition V_I}) will not be unique as different optimal delegation sets can be
created by adding to an optimal $D$ decisions that are never chosen by the
agent. For some results, we therefore restrict attention to
\emph{minimal} optimal delegation sets. We call a delegation set $D$
minimal if, for each $a\in D$, there is a pair
$(u,\theta)\in\mathscr{U}\times\Theta$ for which the agent chooses $a$
from $D$ at state $\theta$.

\subsection{Model Discussion}

\paragraph{Uncertainty Set}

We decompose internal uncertainty into uncertainty about the agent's bias and
uncertainty about how he makes trade-offs. We impose no
restrictions on what the principal knows about the bias: her knowledge can range
from \emph{perfect identification}, $A^{*}(\theta)=\{a^{*}(\theta)\}$, in which
she knows the bias exactly, to $A^{*}(\theta)=A$, in which case she cannot rule out any bias. Beyond her information about the bias, the principal knows only that the agent's utility function satisfies certain conditions, such as quasiconcavity. These conditions restrict how the agent trades off losses across dimensions without specifying the relative importance of those dimensions, the relative costs of overshooting and undershooting, or whether choices in different dimensions are complements or substitutes. This formulation helps us isolate the role of uncertainty about trade-offs while accommodating any degree of uncertainty about the agent's bias.

\paragraph{Knightian over Preferences, Bayesian over States}

Our model takes a Knightian approach to internal uncertainty and a Bayesian
approach to external uncertainty. This combination allows us to depart
minimally from the standard delegation literature, making our comparisons
with Bayesian benchmarks transparent. Nevertheless, our main result does not rely on this difference: as
we show in Section~\ref{sec:Extensions}, convexifying a delegation set weakly
improves the principal's worst-case guarantee even when she also takes a
Knightian approach to the prior distribution of the state, whatever set of
distributions she considers. 

Our main message can therefore be stated more
generally: whatever the nature of external and bias uncertainty, when the
principal faces Knightian uncertainty about how the agent trades off losses
across dimensions, making a rule \emph{more flexible} by allowing any
intermediate choice (weakly) improves her max--min payoff.

\paragraph{Principal's Max--Min Approach}
Several observations motivate our max--min approach. First, the agent's
preferences are typically much harder to estimate than the state. Preferences
are defined over the joint space of states and actions, and are thus a
higher-dimensional object than the state itself. Estimating them also requires
a revealed-preference design: the principal must observe the decision problem
repeatedly, and the agent's potential strategic behavior further complicates
inference.

Second, the distinction between bias and trade-offs matters because screening
may narrow the principal's uncertainty about one more easily than about the
other. By fully delegating to the agent, for example, she can refine her
knowledge of his bias, shrinking $A^{*}(\theta)$ on the basis of his observed
choices. When the class of preferences is sufficiently rich, however, his responses
to a fixed constraint need not identify the curvature or the marginal rates of
substitution of his payoff function, and hence need not allow her to predict
his choice under a different constraint.

Third, our results require less uncertainty than may appear, because
constrained choices can be highly sensitive to preference parameters. In the
introductory example, the agent's response to a binding cap is governed by the
ratio $\beta/\alpha_{2}$. If $\alpha_{1}$, $\alpha_{2}$, and $\beta$ range over
a small neighborhood of zero (with $\alpha_{1},\alpha_{2}>0$), this ratio can
take any value, showing that small parametric uncertainty
can translate into substantial uncertainty about trade-offs. Such situations
arise naturally when the agent is nearly indifferent among the available
actions. For example, a civil servant in a large public organization may
decide on programs with large welfare consequences while facing weak
incentives and being nearly indifferent over the alternatives.
His choices may then hinge on small private considerations, such as political
deals or minor personal gains, that the principal cannot anticipate.

Finally, as is well known from the screening literature, screening over
high-dimensional preferences raises serious tractability challenges. It is
particularly challenging to incorporate trade-off uncertainty because internal
uncertainty inevitably interacts with external uncertainty in a
non-linear manner.\footnote{Limited examples of tractable analyses of screening
  with multidimensional states
typically assume specific ``linear'' structure on utility function-- 
$a\cdot\theta+b(a)$-- to simplify the envelope formula and the characterizations
of indirect utility functions. See
\cite{Rochet87,RochetChone98,Frankel16,kleiner2026}. Capturing uncertainty
about trade-offs would force one to move out of this class.} A max--min
objective over the agent's preferences sidesteps these difficulties while
delivering  insights with clear economic interpretation under fairly general
conditions.

\section{Max--Min Optimal Delegation Sets.}\label{sec:Convex}

\subsection{Admissible Sets}
We begin by examining the principal's problem in (\ref{eq: definition V_I}). The inner
term $\inf_{u \in \mathscr{U}} v(\tilde{a}(\theta; u, D), \theta)$
depends on the principal's uncertainty over the agent's choice in state $\theta$ as $u$ is unknown. A more convenient representation of (\ref{eq: definition V_I}) is obtained by translating the principal's uncertainty over $u\in\mathscr{U}$ to her uncertainty over the agent's choice rule by defining the \emph{admissible set} $A_D(\theta)$:  the set of plausible decisions from $D$ selected by the agent in state $\theta$, given the range of potential payoff
functions in $\mathscr{U}$. Formally,
\[
A_{D}(\theta)\equiv \left\{a\in D:\exists u\in\mathscr{U} \text{ such that }
u(a,\theta)\geq u(a^{\prime},\theta), \forall a^{\prime}\in
D \right\}.
\]
For example, when the agent's preferred actions are available---i.e.,
  $A^*(\theta) \subseteq D$---we have $A_D(\theta) =A^*(\theta)$.
Defining $\ubar{V}_{D}(\theta) \equiv \inf_{u \in
\mathscr{U}} v(\tilde{a}(\theta; u, D), \theta)$, we can write 
\begin{equation}
\ubar{V}_{D}(\theta)= \inf_{a\in A_{D}(\theta)}v(a,\theta),\label{eq: V_D}
\end{equation}
and $V^I$ in (\ref{eq: definition V_I}) can be written succinctly as 
\begin{equation}
  \label{eq:V_Isimplified}
  V^I =	\sup_{D} \mathbb{E} [\ubar{V}_D(\theta)]. 
\end{equation}

%
%

%
%
%
%

\subsection{The Geometry of Admissible Sets.}

The key to our analysis lies in the properties of $\ubar{V}_{D}(\theta)$
as the principal judiciously modifies the delegation set $D$. Understanding
these properties requires examining the structure of the admissible set
$A_D(\theta)$. For this, we introduce a geometric concept---the ``visible
set''---which provides a convenient characterization of admissible
sets.\footnote{To our knowledge, \citet{deutsch2012visiblepointsconvexsets} is the only paper that discusses this concept
in the study of best approximation, but they assume $D$ is convex. The properties of visible sets discussed in this paper, relating to non-convex $D$, were not documented before.}

\begin{defn}
The \textit{visible set} $C(x,D)$ to $x\in A$ with respect to the
nonempty closed $D\subset A$ is the set of points in $D$ that one
can see from $x$, 
\[
C(x,D)\equiv\left\{ a\in D:[a,x]\cap D= \{a \}\right\},
\]
where $[a,x]$ denotes the line segment connecting $a$ and $x$.
\end{defn}

\begin{figure}[t]
  \centering
  \begin{subfigure}[t]{.45\textwidth}
    \centering
    \begin{tikzpicture}[every node/.style={font=\footnotesize}]
      \draw[fill=gray!30] (0, 4) .. controls (-3, 3) and (-1, -.2) .. (0,
        -.2) .. controls (.5, -.2) and (1, -.1) .. (1.5, .5) .. controls (2,
        1.2) and (1.8, 1.52) .. (0.5, 1.2) .. controls (.8, 1.29) and (1.6,
        1.7) .. (1.5, 2.1) .. controls (1.49, 2.15) and (1.45, 2.2) .. (1.3,
        2.32) -- (.7, 2.8) -- (1.2, 3.2) .. controls (2, 3.9) and (1.7, 4.3)
        .. cycle; 
      \node at (-.5, 3) {$D$};
      \begin{scope}
        \clip (0.35, .36) rectangle (1.8, 3.95);
        \draw[red, very thick] (0, 4) .. controls (-3, 3) and (-1, -.2) ..
          (0, -.2) .. controls (.5, -.2) and (1, -.1) .. (1.5, .5) ..
          controls (2, 1.2) and (1.8, 1.52) .. (0.5, 1.2) .. controls (.8,
          1.29) and (1.6, 1.7) .. (1.5, 2.1) .. controls (1.49, 2.15) and
          (1.45, 2.2) .. (1.3, 2.32) -- (.7, 2.8) -- (1.2, 3.2) .. controls
          (2, 3.9) and (1.7, 4.3) .. cycle; 
      \end{scope}
      \draw[fill] (3, 2) circle (1.5pt);
      \draw[dashed, orange] (1.58, 3.94) -- (3, 2) node[below, xshift=.2cm,
        black] {$x$}; 
      \draw[dashed, orange] (1.32, 3.2) -- (3, 2);
      \draw[dashed, orange] (.8, 2.78) -- (3, 2);
      \draw[dashed, orange] (1.57, 1.9) -- (3, 2);
      \draw[dashed, orange] (.6, 1.23) -- (3, 2);
      \draw[dashed, orange] (1.75, 1.2) -- (3, 2);
      \draw[dashed, orange] (1.38, .357) -- (3, 2);
    \draw[red, >=latex, ->] (0.7, 1.9) node[left, xshift=0.1cm, yshift=-0.06cm]
      {$C(x,D)$} -- (1.2, 2.3);
      \pgfresetboundingbox
      \path[use as bounding box] (-1.69,-.27) rectangle (4.79,4.18);
    \end{tikzpicture}
    \vspace{.2cm}
    \caption{Visible set.}
    \label{fig:AD1}
  \end{subfigure}
  \hfill
  \begin{subfigure}[t]{.45\textwidth}
    \centering
    \begin{tikzpicture}[every node/.style={font=\footnotesize}]
      \draw[fill=gray!30] (0, 4) .. controls (-3, 3) and (-1, -.2) .. (0,
        -.2) .. controls (.5, -.2) and (1, -.1) .. (1.5, .5) .. controls (2,
        1.2) and (1.8, 1.52) .. (0.5, 1.2) .. controls (.8, 1.29) and (1.6,
        1.7) .. (1.5, 2.1) .. controls (1.49, 2.15) and (1.45, 2.2) .. (1.3,
        2.32) -- (.7, 2.8) -- (1.2, 3.2) .. controls (2, 3.9) and (1.7, 4.3)
        .. cycle; 
      \node at (-.5, 3) {$D$};
      \begin{scope}
        \clip (0.35, .36) rectangle (1.8, 3.95);
        \draw[red, very thick] (0, 4) .. controls (-3, 3) and (-1, -.2) ..
          (0, -.2) .. controls (.5, -.2) and (1, -.1) .. (1.5, .5) ..
          controls (2, 1.2) and (1.8, 1.52) .. (0.5, 1.2) .. controls (.8,
          1.29) and (1.6, 1.7) .. (1.5, 2.1) .. controls (1.49, 2.15) and
          (1.45, 2.2) .. (1.3, 2.32) -- (.7, 2.8) -- (1.2, 3.2) .. controls
          (2, 3.9) and (1.7, 4.3) .. cycle; 
      \end{scope}
      \coordinate (ideal) at (3,2);
      \begin{scope}[shift={(ideal)}]
        \begin{scope}[cm={-1.5933,1.4006,.4616,.5088,(0,0)}]
          \foreach \level in {1,.66,.34}
            \draw[blue] (0,0) circle[radius=\level cm];
          \coordinate (choice) at (1,0);
        \end{scope}
      \end{scope}
      \fill (choice) circle (1.5pt) node[above left,inner sep=1.6pt] {$a$};
      \fill (ideal) circle (1.5pt) node[above left,inner sep=1.4pt] {$x$};
    \draw[red, >=latex, ->] (0.7, 1.9) node[left, xshift=0.1cm, yshift=-0.06cm]
      {$C(x,D)$} -- (1.2, 2.3);
      \pgfresetboundingbox
      \path[use as bounding box] (-1.69,-.27) rectangle (4.79,4.18);
    \end{tikzpicture}
    \vspace{.2cm}
    \caption{$a \in A_D^{\mathscr{U}_{gq}}(\theta)$.}
    \label{fig:AD2}
  \end{subfigure}
  \vspace{.5cm}

  \begin{subfigure}[t]{.45\textwidth}
    \centering
    \begin{tikzpicture}[every node/.style={font=\footnotesize}]
      \draw[fill=gray!30] (0, 4) .. controls (-3, 3) and (-1, -.2) .. (0,
        -.2) .. controls (.5, -.2) and (1, -.1) .. (1.5, .5) .. controls (2,
        1.2) and (1.8, 1.52) .. (0.5, 1.2) .. controls (.8, 1.29) and (1.6,
        1.7) .. (1.5, 2.1) .. controls (1.49, 2.15) and (1.45, 2.2) .. (1.3,
        2.32) -- (.7, 2.8) -- (1.2, 3.2) .. controls (2, 3.9) and (1.7, 4.3)
        .. cycle; 
      \node at (-.5, 3) {$D$};
      \begin{scope}
        \clip (0.35, .36) rectangle (1.8, 3.95);
        \draw[red, very thick] (0, 4) .. controls (-3, 3) and (-1, -.2) ..
          (0, -.2) .. controls (.5, -.2) and (1, -.1) .. (1.5, .5) ..
          controls (2, 1.2) and (1.8, 1.52) .. (0.5, 1.2) .. controls (.8,
          1.29) and (1.6, 1.7) .. (1.5, 2.1) .. controls (1.49, 2.15) and
          (1.45, 2.2) .. (1.3, 2.32) -- (.7, 2.8) -- (1.2, 3.2) .. controls
          (2, 3.9) and (1.7, 4.3) .. cycle; 
      \end{scope}
      \coordinate (ideal) at (3,2);
      \begin{scope}[shift={(ideal)}]
        \coordinate (kink) at (-2.3,.8);
        \foreach \level in {1,.66,.34} {
          \begin{scope}[scale=\level]
            \draw[blue] (-2.3,.8) .. controls (2.5,1.1) and (2.5,-2.5) .. cycle;
          \end{scope}
        }
      \end{scope}
      \fill (kink) circle (1.5pt) node[left,inner sep=2pt] {$a^1$};
      \fill (ideal) circle (1.5pt) node[right,inner sep=1.6pt] {$x$};
    \draw[red, >=latex, ->] (0.7, 1.9) node[left, xshift=0.1cm, yshift=-0.06cm]
      {$C(x,D)$} -- (1.2, 2.3);
      \pgfresetboundingbox
      \path[use as bounding box] (-1.69,-.27) rectangle (4.79,4.18);
    \end{tikzpicture}
    \vspace{.2cm}
    \caption{$a^1 \notin A_D^{\mathscr{U}_{gq}} (\theta)$, but $a^1 \in
    A_D^{\mathscr{U}_{qc}} (\theta)$.}
    \label{fig:AD3}
  \end{subfigure}
  \hfill
  \begin{subfigure}[t]{.45\textwidth}
    \centering
    \begin{tikzpicture}[every node/.style={font=\footnotesize}]
      \draw[fill=gray!30] (0, 4) .. controls (-3, 3) and (-1, -.2) .. (0,
        -.2) .. controls (.5, -.2) and (1, -.1) .. (1.5, .5) .. controls (2,
        1.2) and (1.8, 1.52) .. (0.5, 1.2) .. controls (.8, 1.29) and (1.6,
        1.7) .. (1.5, 2.1) .. controls (1.49, 2.15) and (1.45, 2.2) .. (1.3,
        2.32) -- (.7, 2.8) -- (1.2, 3.2) .. controls (2, 3.9) and (1.7, 4.3)
        .. cycle; 
      \node at (-.5, 3) {$D$};
      \begin{scope}
        \clip (0.35, .36) rectangle (1.8, 3.95);
        \draw[red, very thick] (0, 4) .. controls (-3, 3) and (-1, -.2) ..
          (0, -.2) .. controls (.5, -.2) and (1, -.1) .. (1.5, .5) ..
          controls (2, 1.2) and (1.8, 1.52) .. (0.5, 1.2) .. controls (.8,
          1.29) and (1.6, 1.7) .. (1.5, 2.1) .. controls (1.49, 2.15) and
          (1.45, 2.2) .. (1.3, 2.32) -- (.7, 2.8) -- (1.2, 3.2) .. controls
          (2, 3.9) and (1.7, 4.3) .. cycle; 
      \end{scope}
      \node[below, xshift=-.35cm, yshift=.5cm] at (3.2, 0.8) {$x$};
      \draw[->, >=latex] (2.85, 1.25) .. controls (2.8, 1.5) and (2.8, 1.6) ..
        (2.95, 1.9);
      \draw[fill] (3, 2) circle (1.5pt);
      \node[left, xshift=2pt] at (.5, 1.197) {$a^2$};
      \draw[fill] (.55, 1.2) circle (1.5pt);
    \draw[blue] (0.55, 1.21) .. controls (1.3, 1.5) and (2.5, 1.9).. (3.6, 3)
      .. controls (3.25, 2) .. (3.5, 1.2) .. controls (2.5, 1.6) and (1.3, 1.5)
      .. cycle;
    \draw[blue] (1.6, 1.55) .. controls (2.1, 1.7) and (2.7, 2).. (3.35, 2.6)
      .. controls (3.17, 2) .. (3.3, 1.4) .. controls (2.5, 1.6) and (2, 1.6)
      .. cycle;
    \draw[blue] (2.2, 1.7) .. controls (2.4, 1.75) and (2.7, 1.9).. (3.2, 2.35)
      .. controls (3.1, 2) .. (3.2, 1.5) .. controls (3, 1.6) and (2.7, 1.75)
      .. cycle;
    \draw[red, >=latex, ->] (0.7, 1.9) node[left, xshift=0.1cm, yshift=-0.06cm]
      {$C(x,D)$} -- (1.2, 2.3);
      \pgfresetboundingbox
      \path[use as bounding box] (-1.69,-.27) rectangle (4.79,4.18);
    \end{tikzpicture}
    \vspace{.2cm}
    \caption{$a^2 \notin A_D^{\mathscr{U}_{qc}} (\theta)$, but $a^2 \in
    A_D^{\mathscr{U}_{ss}} (\theta)$.}
    \label{fig:AD4}
  \end{subfigure}
  \caption{Visibility and admissibility}
  \label{fig:combined}
\end{figure}
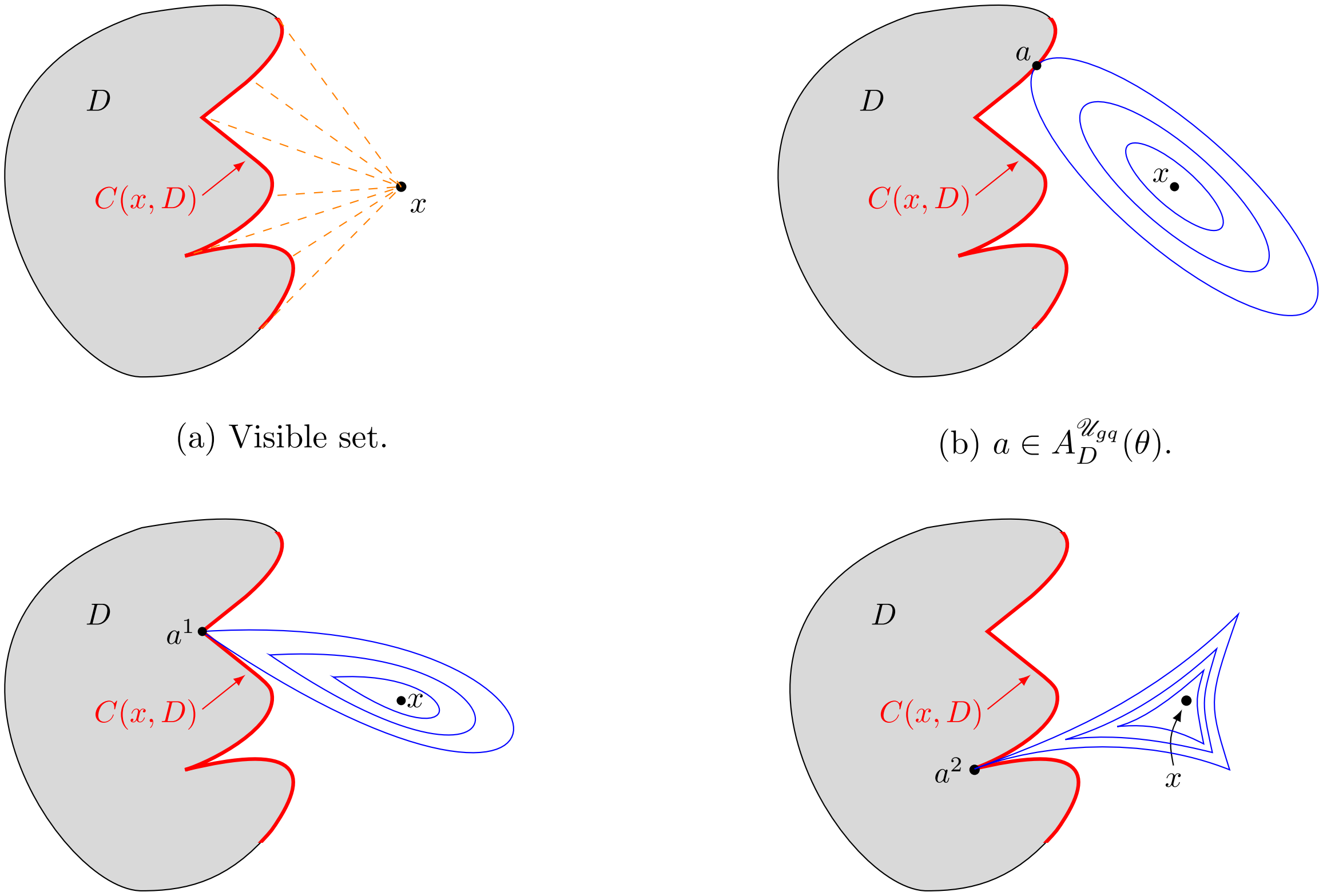

By definition, $C(x,D)=\{x\}$ whenever $x\in D$; otherwise, $C(x,D)$ is the set
of points in $D$ that would be illuminated by an omnidirectional source of
light located at $x$---see Figure~\ref{fig:AD1}.  Visible sets enjoy continuity
properties that are key to the proofs of existence and equivalence in
Proposition~\ref{prop:V_I=V_U}. 

\begin{lem}\label{lem: Visible_continuous}
  Let $\mathcal{C}$ be the
space of compact subsets of $A$, endowed with the Hausdorff metric. For every $D\in\mathcal{C}$, the correspondence $x\mapsto C(x,D)$ is lower
  hemicontinuous. For every $x\in A$, the correspondence $D\mapsto C(x,D)$ is
  lower hemicontinuous on $\mathcal{C}$. 
\end{lem}

The concept of a visible set also greatly simplifies
the analysis of admissible sets as only visible actions to an agent's preferred action $a^{*}\in A^*(\theta)$ are admissible.

\begin{lem}\label{lem: admissible_segment}

  Under (\ref{eq:uncertainty}), for every nonempty compact $D\subseteq A$
  and every state $\theta$,
\begin{equation}\label{eq:AD=C}
 \mathrm{cl}A_D(\theta)
 =\mathrm{cl}\left(\bigcup_{x\in A^*(\theta)}C(x,D)\right).
\end{equation}
If $\mathscr{U}=\mathscr{U}_{A^*}\cap\mathscr{U}_{ss}$, then
\begin{equation}\label{eq:AD=C2}
 A_D(\theta)=\bigcup_{x\in A^*(\theta)}C(x,D).
\end{equation}
\end{lem}

To see why any admissible action must be visible from some most-preferred action in $A^*(\theta)$, consider any $a\in A_D(\theta)$.  There exists a payoff
function $u\in\mathscr{U}$ under which $a$ is optimal given $D$. Let $x\in
A^*(\theta)$ be the agent's most preferred action under $u$. Since $u$ is
strictly star-shaped, every action along the segment $(a,x]$ is strictly
preferred to $a$. Hence, none of these actions can belong to $D$. That is,
$a\in C(x,D)$.

The converse is more subtle. Fixing $x \in A^*(\theta)$,  consider
action $a \in C(x, D)$ in Figure \ref{fig:AD2} first.  For this action, there
is always a generalized-quadratic payoff function $u \in
\mathscr{U}_{A^*}\cap\mathscr{U}_{gq} \subseteq \mathscr{U}$ such that the
agent with payoff $u$ prefers $x$ and selects $a$ from $D$. To see this, think
of the blue circles in Figure \ref{fig:AD2} as the contours of upper level sets
of $u(\,\cdot\,,\theta)$, where smaller circles correspond to higher payoffs,
with $x$ achieving the maximum. It is clear that action $a$ is the agent's
optimal choice when constrained to $D$.  Hence, $a \in A_D(\theta)$. However,
this argument cannot be applied to all actions in $C(x,D)$, 
since the admissible set $A_D(\theta)$ depends on the properties of payoff functions in $\mathscr{U}$. Specifically, more uncertainty over payoff functions---larger $\mathscr{U}$---may increase the number of admissible actions. 
For example, action $a^1$ in
Figure \ref{fig:AD3}, which is located at a ``\emph{kink}'', can never be
optimal for an agent with smooth preferences whose most preferred action is
$x$. It is, however, optimal under certain non-smooth, strictly quasiconcave
preferences whose indifference curves are represented by the pointed blue
curves. For another example, action $a^2$ in Figure \ref{fig:AD4} is located at
a ``\emph{cusp}'' where two curves meet tangentially. It is never optimal under
quasiconcave preferences with most preferred action $x$, because any convex
upper contour set containing $x$ in its interior and $a^2$ must also contain
other available actions that are strictly preferred to $a^2$. However, $a^2$
can be selected under strictly star-shaped preferences, as illustrated by the
blue ``stars'' in Figure \ref{fig:AD4}.

  Despite this subtlety, equation (\ref{eq:AD=C}) states that the closure of
  $A_D(\theta)$ for any uncertainty set $\mathscr{U}_{A^*} \cap
  \mathscr{U}_{gq} \subset \mathscr{U} \subset \mathscr{U}_{A^*} \cap
  \mathscr{U}_{ss}$ is the same as the closure of the union of visible sets
  $\cup_{x \in A^*(\theta)} C(x, D)$. An important consequence is that
  increasing payoff uncertainty does not change the principal's worst-case
  payoff whenever $\mathscr{U}_{A^*} \cap \mathscr{U}_{gq} \subset \mathscr{U}
  \subset \mathscr{U}_{A^*} \cap \mathscr{U}_{ss}$. This follows from continuity
  of the principal's payoff function: the infimum of her payoffs from actions in
  $A_D(\theta)$ or its closure is the same.

\subsection{Improving Performance through Flexible Rules}

How does the principal evaluate incremental changes in a delegation
set? We first show that  making rules more flexible by ``convexifying'' a delegation set may introduce new visible points for each state, but they all must be convex combinations of previously visible points.

\begin{lem}
\label{lem: coC} For any nonempty compact $D\subset A$ we have 
\[
C(x,\mathrm{co}D)\subset\mathrm{co}C(x,D).
\]
\end{lem}

Although the principal enjoys broad latitude to expand discretion, Lemma
\ref{lem: coC} helps us show that making rules more flexible---i.e.,
by ``convexifying'' a delegation set---always generates a (weak)
improvement.

\begin{thm}
\label{theorem:convex} For any delegation set $D$, we have $\ubar{V}_{D}(\theta)\leq\ubar{V}_{\mathrm{co}D}(\theta)$
and hence $\mathbb{E} [\ubar{V}_{D}(\theta)] \leq \mathbb{E}
[\ubar{V}_{\mathrm{co}D}(\theta)]$.
Consequently, there is always a max--min optimal delegation set that
is convex. 
\end{thm}

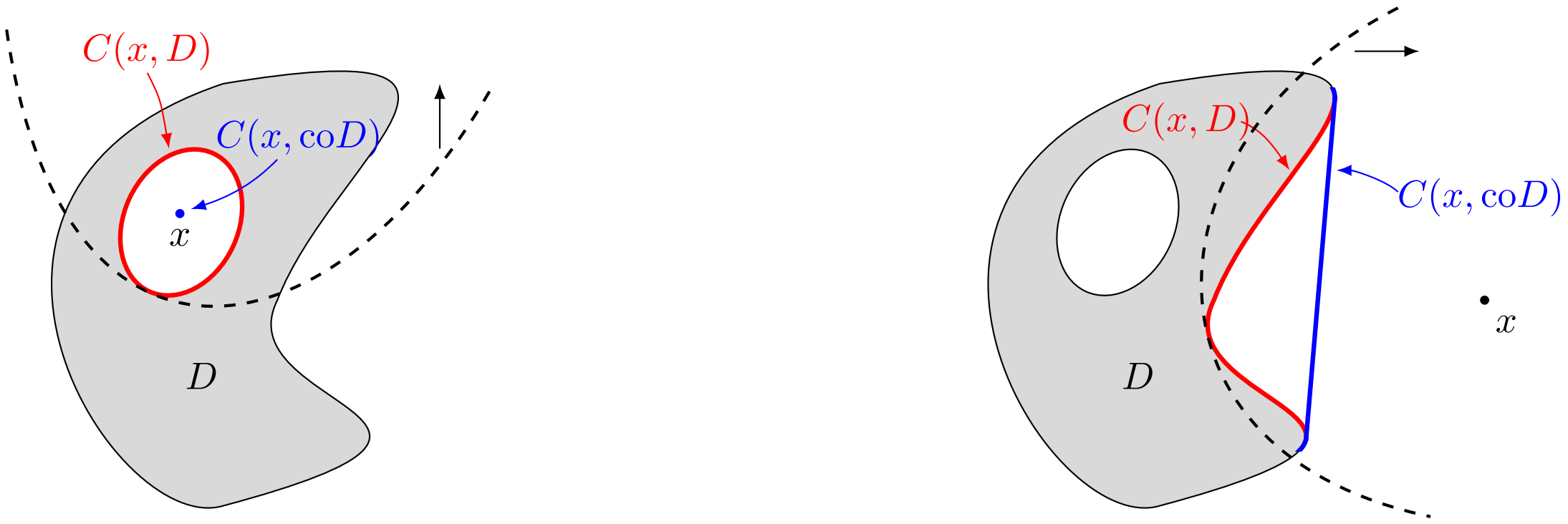
\begin{figure}[htbp]
\centering
\begin{subfigure}[t]{.45\textwidth}
  \centering
  \begin{tikzpicture}[
    every node/.style={font=\footnotesize},
    scale=1
  ]
    \draw[fill=gray!30]
      (0,4) .. controls (-3,3) and (-1,-.2) .. (0,.1)
      .. controls (3,.9) and (0,1) .. (.5,2)
      .. controls (1,3.3) and (3,4.5) .. cycle;

    \node at (-.2,1.3) {$D$};

    \draw[red, rotate=-25, fill=white, very thick]
      (-1.5,2.3) ellipse (15pt and 20pt);

    \draw[red, >=latex, ->]
      (-.7,4.1) node[yshift=.2cm] {$C(x,D)$}
      .. controls (-.58,3.86) .. (-.5,3.4);

    \draw[blue, fill]
      (-.4,2.8) circle (1pt) node[below, black] {$x$};

    \draw[dashed, thick]
      (-2,4.5) .. controls (-1.5,1) and (1,1.35) .. (2.5,4);

    \draw[blue, >=latex, ->]
      (.5,3.3) node[xshift=.2cm, yshift=.2cm]
      {$C(x,\mathrm{co}D)$}
      .. controls (.4,3.2) and (.2,3) .. (-.3,2.84);

    \draw[->, >=latex] (2,3.4) -- (2,4);
  \end{tikzpicture}
  \caption{$x\in\mathrm{co}D\setminus D$.}
  \label{fig:convexify}
\end{subfigure}\hfill
\begin{subfigure}[t]{.45\textwidth}
  \centering
  \begin{tikzpicture}[
    every node/.style={font=\footnotesize},
    scale=1
  ]
    \draw[fill=gray!30]
      (0,4) .. controls (-3,3) and (-1,-.2) .. (0,.1)
      .. controls (3,.9) and (0,1) .. (.5,2)
      .. controls (1,3.3) and (3,4.5) .. cycle;

    \node at (-.2,1.3) {$D$};

    \draw[rotate=-25, fill=white]
      (-1.5,2.3) ellipse (15pt and 20pt);

    \draw[fill]
      (3,2) circle (1pt) node[below, xshift=.2cm] {$x$};

    \begin{scope}
      \clip (.35,.6) rectangle (1.7,3.96);
      \draw[red, very thick]
        (0,4) .. controls (-3,3) and (-1,-.2) .. (0,.1)
        .. controls (3,.9) and (0,1) .. (.5,2)
        .. controls (1,3.3) and (3,4.5) .. cycle;
    \end{scope}

    \node[red] at (.25,3.65) {$C(x,D)$};

    \draw[red, ->, >=latex]
      (.75,3.65) .. controls (.9,3.59) and (1,3.5) .. (1.2,3.2);

    \draw[blue, ->, >=latex]
      (2.2,3) node[right, xshift=-.15cm, yshift=-.05cm]
      {$C(x,\mathrm{co}D)$}
      .. controls (2.1,3.1) and (1.8,3.2) .. (1.63,3.2);

    \draw[blue, very thick] (1.62,3.89) -- (1.35,.7);

    \begin{scope}
      \clip (1.5,3.96) rectangle (1.65,3.85);
      \draw[blue, very thick]
        (0,4) .. controls (-3,3) and (-1,-.2) .. (0,.1)
        .. controls (3,.9) and (0,1) .. (.5,2)
        .. controls (1,3.3) and (3,4.5) .. cycle;
    \end{scope}

    \begin{scope}
      \clip (1.2,.6) rectangle (1.45,.71);
      \draw[blue, very thick]
        (0,4) .. controls (-3,3) and (-1,-.2) .. (0,.1)
        .. controls (3,.9) and (0,1) .. (.5,2)
        .. controls (1,3.3) and (3,4.5) .. cycle;
    \end{scope}

    \draw[dashed, thick]
      (2.2,4.7) .. controls (-.17,3.5) and (-.37,.6) .. (2.5,0);

    \draw[->, >=latex] (1.8,4.3) -- (2.4,4.3);
  \end{tikzpicture}
  \caption{$x\notin\mathrm{co}D$.}
\end{subfigure}

\caption{Illustration of Theorem \ref{theorem:convex} for a fixed state
$\theta$ and a possible preferred action $x\in A^*(\theta)$. In both
panels, the dashed curve represents the principal's indifference curve at
payoff level $\inf_{a\in C(x,D)}v(a,\theta)$. The black arrow indicates
the direction in which the principal's payoff increases.}
\label{fig:convex}
\end{figure}

Recall that $\ubar{V}_{D}(\theta)$ is the principal's worst-case payoff
from actions in $A_D(\theta)$. By Lemma \ref{lem: admissible_segment}
and the continuity of $v$, it is also the infimum, over
$x\in A^*(\theta)$, of the principal's worst payoff over $C(x,D)$.
Fix one such $x$. The upper contour set of $v(\,\cdot\,,\theta)$ at
payoff level $\inf_{a\in C(x,D)}v(a,\theta)$, indicated by the dashed
curve in Figure \ref{fig:convex}, contains $C(x,D)$, shown in red.
Because $v(\,\cdot\,,\theta)$ is continuous and quasiconcave, this
upper contour set is closed and convex. Hence, it contains
$\mathrm{cl}(\mathrm{co}C(x,D))$ and, by Lemma \ref{lem: coC}, also
$C(x,\mathrm{co}D)$, shown in blue. Every action visible after
convexification therefore yields at least this payoff. Since this
comparison holds for every $x\in A^*(\theta)$, taking the infimum over
possible preferred actions gives
$\ubar{V}_{D}(\theta)\leq\ubar{V}_{\mathrm{co}D}(\theta)$.
Therefore, under general conditions, a principal facing considerable
preference uncertainty can restrict her search for a max--min optimal
delegation set to convex sets.

Theorem \ref{theorem:convex} establishes our first main result: starting from an arbitrary rule constraining the agent's discretion, making that rule more flexible, by allowing all intermediate choices, always (weakly) improves the principal's worst-case payoff. This result holds regardless of the extent of uncertainty about the agent's bias, as measured by the size of $A^*(\theta)$, which supports our interpretation that uncertainty about how the agent trades off losses drives rule flexibility.

Importantly, because convexification improves on any given delegation rule, it is a more practical prescription than one that requires estimating the model's primitives and taking the resulting optimal mechanism at face value. In practice, these primitives may be hard to estimate, or the designer may face considerations outside the model that also shape the design. Our message is that, whatever delegation set such considerations lead to, making it more flexible weakly improves the principal's worst-case payoff.

 Theorem \ref{theorem:convex} guarantees the existence of a convex max--min optimal delegation set. Nevertheless, the above argument suggests that if $v(a, \theta)$ is instead \emph{strictly} quasiconcave
  in $a$, then any max--min optimal delegation set must be convex. This is
  because for any delegation set $D$, its convexification $\mathrm{co} D$
  outperforms $D$ in any state $\theta$, and strictly outperforms it for any
  $\theta$ where $a^*(\theta) \in \mathrm{co} D/D$. Thus, from an ex ante
  perspective, convexifying a non-convex set yields a strict improvement,
  provided that the agent's preferred action is distributed on the whole action
  space.\footnote{The corresponding version of Proposition
  \ref{prop:mustconvex} for the general case $A^*(\theta)$ is in the
  online
  appendix.}

\begin{prop}\label{prop:mustconvex}
Suppose $A^{*}(\theta)=\{a^{*}(\theta)\}$, the principal's payoff
$v(a,\theta)$ is strictly quasiconcave in $a$ for each $\theta$, and the
distribution of $a^{*}(\theta)$ induced by $F(\theta)$ has a positive density almost everywhere on $A$. If $D$ is optimal and minimal, then $D$ is
convex.
\end{prop}

\section{Robust Delegation in a Unidimensional World}\label{sec:Unidimensional}

We now focus on the unidimensional case to identify core features of max--min
optimal delegation rules and to compare them with those that arise when
preferences are known \citep{Alonso2008a,AmadorBagwell2013}. This comparison
reveals that internal uncertainty can lead the principal to grant less, but in
some cases more, discretion to the agent. Throughout this section,
$A\subset\mathbb{R}$ is a compact interval.


\subsection{Interval Delegation Is Max--Min Optimal}

A central theme in the delegation literature is to derive conditions under
which interval delegation is optimal. These conditions are often technical,
lack a clear economic interpretation, or fail in reasonable applications.
Applied to the unidimensional case, Theorem~\ref{theorem:convex} implies that
interval delegation is max--min optimal, which provides a transparent
justification for interval delegation that does not rely on parametric
assumptions.

Restricting attention to intervals also shows that the principal faces comparatively less, if any, uncertainty about the agent's state-contingent choice. To see this, let for each $\theta$
\[
  \underline{a}^{*}(\theta)\equiv\min A^{*}(\theta)
  \qquad\text{and}\qquad
  \overline{a}^{*}(\theta)\equiv\max A^{*}(\theta),
\]
be the lowest and highest actions that the agent may prefer. For any interval
$D=[a_{0},a_{1}]\subseteq A$, let
$\pi_{D}(a)\equiv\min\{\max\{a,a_{0}\},a_{1}\}$ denote the projection of $a$
onto $D$.

\begin{prop}\label{prop:interval-reduction}
For any interval $D=[a_{0},a_{1}]\subseteq A$ and any state $\theta$,
\begin{equation}\label{eq:interval-worst-case}
  \ubar{V}_{D}(\theta)
  =\min\bigl\{
  v(\pi_{D}(\underline{a}^{*}(\theta)),\theta),\,
  v(\pi_{D}(\overline{a}^{*}(\theta)),\theta)
  \bigr\}.
\end{equation}
Consequently, the max--min optimal interval solves
\[
  \sup_{[a_{0},a_{1}]\subseteq A}
  \mathbb{E}\Bigl[
  \min\bigl\{
  v(\pi_{[a_{0},a_{1}]}(\underline{a}^{*}(\theta)),\theta),\,
  v(\pi_{[a_{0},a_{1}]}(\overline{a}^{*}(\theta)),\theta)
  \bigr\}\Bigr].
\]
\end{prop}

Interval delegation simplifies the principal's state-by-state worst-case evaluation as it is reduced to comparing the choices of an agent at $\underline{a}^{*}(\theta)$ and at $\overline{a}^{*}(\theta)$. In particular, replacing $A^{*}(\theta)$ by its convex hull does not change the principal's worst-case payoff from any interval.

Moreover, as we show in the proof of Proposition \ref{prop:interval-reduction},
interval delegation eliminates the impact of the uncertainty about the agent's
trade-offs so that the uncertainty of the agent's choice only comes from the
bias uncertainty: an agent with preferred action $a^*$ ends up choosing
$\pi_{D}(a^*)$. In particular, an agent whose preferred action lies
above $a_{1}$ (below $a_{0}$) selects $a_{1}$ ($a_{0}$) so all uncertainty
about the agent's choices comes solely from uncertainty about this bias.

\subsection{Perfect Identification: Tightness, Alignment, and Discretion}

An implication of Proposition \ref{prop:interval-reduction} is that, in the absence of any uncertainty about the agent's bias---i.e., in the \emph{perfect-identification} case
$A^{*}(\theta)=\{a^{*}(\theta)\}$ for all $\theta$--- there is no choice uncertainty when the delegation set is an
interval. Therefore, the max--min
optimal interval coincides with the optimal interval when preferences are
known \citep{Holmstrom1984}, and preference uncertainty has no impact on rule
design. Our robust approach thus justifies the classical interval solution not
only qualitatively but also quantitatively. It also yields sharp predictions
about the properties of max--min optimal delegation.

\paragraph{Tightness and Alignment}

We start by studying two properties satisfied by robust delegation under perfect identification.  We let
$a_{P}(\theta)\equiv\argmax_{a\in A}v(a,\theta)$ be the principal's preferred
action in state $\theta$, and let $A_{P}\equiv\{a_{P}(\theta):\theta\in\Theta\}$
denote the set of actions that are optimal for her in some state. 
\begin{defn}
Delegation is \textit{tight} if the principal allows only actions in
$A_{P}$---i.e., only actions that are optimal for her in some state. A
preferred-action function $\hat{a}^{*}$ is \textit{more aligned} with the
principal than $a^{*}$ if, for every state, either
$a_{P}(\theta)\le\hat{a}^{*}(\theta)\le a^{*}(\theta)$ or
$a^{*}(\theta)\le\hat{a}^{*}(\theta)\le a_{P}(\theta)$.
\end{defn}

When delegation is tight, the principal does not compromise with the agent by
allowing actions that she never finds optimal. The \textit{ally principle}
states that the principal should grant more discretion to a more aligned
agent.\footnote{See \citet{Holmstrom1984} and \citet{Alonso2008a}.} The
 following proposition shows that max--min optimal delegation is tight and that
 the ally principle holds.

 \begin{prop}\label{prop:tight-ally}
 Suppose that perfect identification holds, $\Theta\subset\mathbb{R}$ is a
 compact interval, $v(\,\cdot\,,\theta)$ is quasiconcave, and $a_{P}$
 is continuous. Then delegation is tight and the ally principle holds for a selection of optimal delegation sets.
 \end{prop}

 Both properties may fail when the principal knows the agent's preferences
 \citep[Proposition 2(iv) and Section 6.4]{Alonso2008a}, although both hold once
 attention is restricted to interval delegation.
 Proposition~\ref{prop:tight-ally} follows from this observation.

\paragraph{Robust Delegation and Discretion}

How does internal uncertainty affect the principal's willingness to delegate
and the discretion she grants the agent? We use an example to illustrate three
insights: (i) the max--min optimal delegation set generally does not coincide
with the convex hull of a set that would be optimal if preferences were known;
(ii) as a result, the max--min criterion may lead the principal to restrict the
agent's discretion more than she would absent internal uncertainty, although we
also construct examples in which preference uncertainty leads her to grant more
discretion; and (iii) delegation may cease to be valuable to the principal if
she faces substantial uncertainty about the agent's preferences.


\begin{example}\label{exa: Uniform-unresponsive}
Suppose that $\Theta=[-1/2,1/2]$, $F$ is the uniform distribution on $\Theta$,
$A^{*}(\theta)=\{\theta\}$, and $v(a,\theta)=-(a-a_{P}(\theta))^{2}$, with $a_P(\cdot)$ absolutely continuous and satisfying
\begin{equation}
a_{P}(0)=a^{*}(0)=0\quad\text{and}\quad\frac{da_{P}(\theta)}{d\theta}>2
\,\,a.s.
\label{eq:exa-unresponsive}
\end{equation}
Let $a_{P}^{*}\equiv\mathbb{E}[a_{P}(\theta)]$ denote the principal's ex ante
optimal action.
\end{example}

\begin{figure}[t]
\centering
\definecolor{holesAgent}{RGB}{126,48,160}
\newcommand{\holesPanel}[4]{%
  \begin{tikzpicture}[x=6.6cm,y=1.36cm,font=\small]
    \path[use as bounding box] (-.62,-2.18) rectangle (.62,2.18);
    \draw[black,->,>=latex,line width=.45pt] (-.56,0) -- (.56,0)
      node[right,inner sep=1.8pt] {$\theta$};
    \draw[black,->,>=latex,line width=.45pt] (0,-2) -- (0,2)
      node[above right,inner sep=1.5pt] {$a$};
    \foreach \action in {-2,-1,1}{
      \draw (-.009,\action) -- (.009,\action);
      \node[anchor=east,inner sep=1.5pt] at (-.012,\action) {$\action$};
    }
    \node[anchor=east,inner sep=1.5pt] at (-.012,2) {$2$};
    \foreach \state in {-0.5,0.5}{
      \draw (\state,-.04) -- (\state,.04);
      \node[below,inner sep=1.4pt] at (\state,-.04) {$\state$};
    }
    \ifdim #2pt=0pt
      \node[below right,inner sep=2pt] at (0,0) {$\tilde{\theta}=0$};
    \else
      \node[above left,inner sep=1.5pt] at (0,0) {$0$};
      \draw[black] (#2,0) -- (#2,-.066);
      \node[below,inner sep=1.6pt] at (#2,-.066) {$\tilde{\theta}$};
    \fi

    \begin{scope}
      \clip (-.5,-2) rectangle (.5,2);
      \draw[black,thick] (-.5,-1.5) -- (0,0) -- (.5,{#1/2});
      \draw[holesAgent,thick] (-.5,-.5) -- (.5,.5);
      \draw[blue,line width=.6mm] (-.5,#3) -- (#2,#3);
      \draw[blue,line width=.6mm] (#2,#4) -- (.5,#4);
      \fill[red] (#2,#3) circle[radius=2pt];
      \fill[red] (#2,#4) circle[radius=2pt];
    \end{scope}

    \pgfmathsetmacro{\holesVisibleEnd}{min(.5,2/#1)}
    \node[anchor=south east,text=black,inner sep=3pt]
      at ({.88*\holesVisibleEnd},{.88*#1*\holesVisibleEnd}) {$a_P(\theta)$};
    \node[text=holesAgent,inner sep=1pt] at (.455,.209) {$a^*(\theta)$};
    \node[anchor=east,text=red,inner sep=1pt] at (-.055,#4) {$a_H$};
    \node[anchor=west,text=red,inner sep=5pt] at (#2,#3) {$a_L$};
  \end{tikzpicture}%
}
\begin{subfigure}[t]{.487\linewidth}
  \centering
  \resizebox{\linewidth}{!}{\holesPanel{3}{0}{-0.75}{0.75}}
  \caption{$\beta=3$, cutoff $\tilde{\theta}=0$.}\label{fig:hole_a}
\end{subfigure}\hfill
\begin{subfigure}[t]{.487\linewidth}
  \centering
  \resizebox{\linewidth}{!}{\holesPanel{8}{0.035904721755}{-1.331360383979}{1.403169827489}}
  \caption{$\beta=8$, cutoff $\tilde{\theta}=0.0359$.}\label{fig:hole_b}
\end{subfigure}
\caption{Optimal delegation in Example~\ref{exa: Uniform-unresponsive} when the principal knows that $u(a,\theta)=-(a-\theta)^2$.}
\label{fig:holes}
\end{figure}
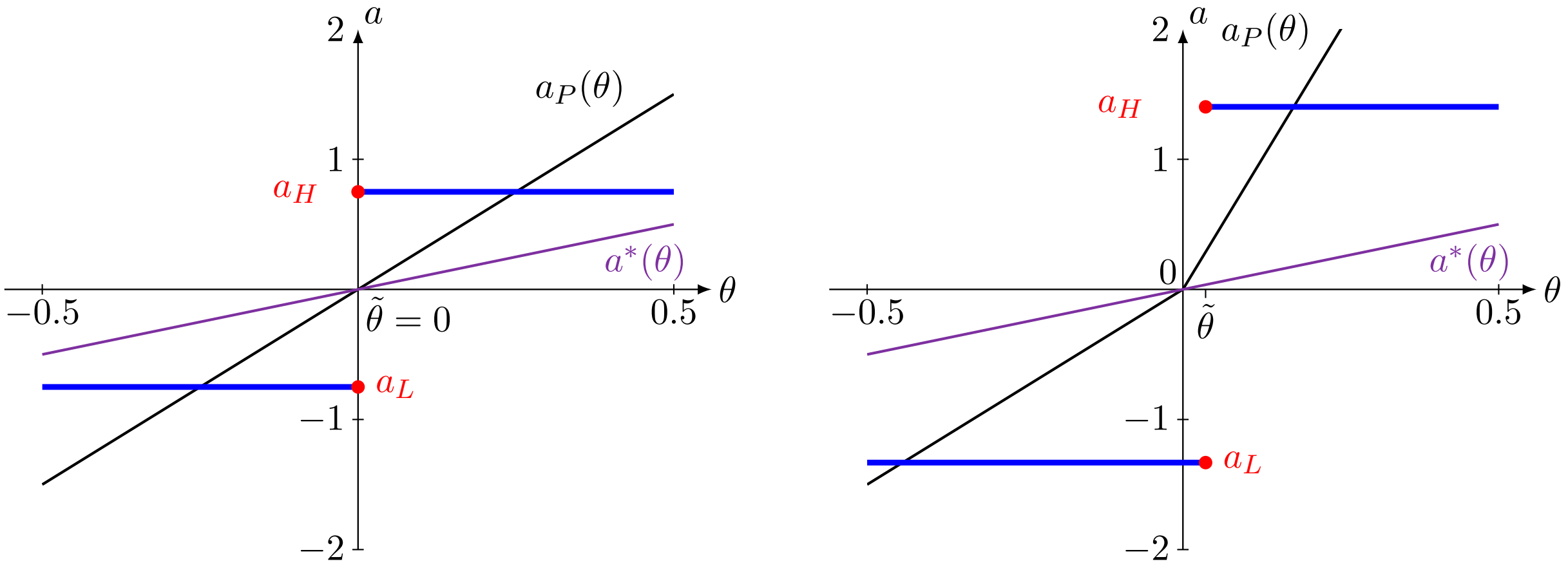

Figure~\ref{fig:holes} depicts the case in which $a_{P}(\theta)=3\theta$ if
$\theta<0$ and $a_{P}(\theta)=\beta\theta$, with $\beta\geq3$, if $\theta\geq0$.
We analyze this example in the Online Appendix and summarize the main
conclusions here. As a benchmark, suppose that the principal knows that
$u(a,\theta)=-(a-\theta)^{2}$. Optimal delegation then has two features: (i)
delegation is always valuable for any $a_{P}$ satisfying
(\ref{eq:exa-unresponsive}); and (ii) the optimal delegation set consists of
only two decisions, $a_{L}<a_{H}$, so that the agent must choose between
them---see Figure~\ref{fig:holes}.\footnote{In the specification of
Figure~\ref{fig:holes}, the optimal decisions are $a_{H}=-a_{L}=3/4$ 
when $\beta=3$, but $a_{L}=-1.331$ and $a_{H}=1.403$ when $\beta=8$.}

The max--min optimal delegation set is markedly different: it is either full
delegation or the singleton $D^{*}=\{a_{P}^{*}\}$. In particular, full
delegation is optimal if $a_{P}^{*}\in[-1/2,1/2]$---i.e., if the principal's ex
ante optimal action lies in the range of the agent's preferred actions---while
$D^{*}=\{a_{P}^{*}\}$ if disagreement is substantial, so that $a_{P}^{*}$ is
sufficiently far from $[-1/2,1/2]$. For example, in the setting of
Figure~\ref{fig:holes}, full delegation is optimal if
$\beta\leq(17+4\sqrt{19})/3\approx11.48$, but $D^{*}=\{a_{P}^{*}\}$ if
$\beta\geq11.48$.

In summary, while the principal always benefits from delegation when she knows
the agent's preferences, internal uncertainty can render delegation worthless:
when the agent is sufficiently misaligned, permitting all intermediate actions
leads to choices that are systematically too low or too high from her
perspective.

\section{Robust Delegation in a Multidimensional World}\label{sec:Multidimensional}

We now study robust delegation in the multidimensional
case, $A\subset\mathbb{R}^{n},n>1$, with a focus on how internal uncertainty
affects the level of discretion granted to agents. In particular, we show that (i) ``small'' delegation sets are suboptimal; (ii) preference uncertainty can
lead to less or more discretion granted to the agent, even allowing decisions
that are never optimal for the principal; and (iii) agent alignment
on some dimensions can increase discretion in conflicting dimensions.

\subsection{Suboptimality of ``Small'' Delegation}

As discussed in Section \ref{sec:Unidimensional}, when the principal
knows $u$, even a delegation set consisting of just two decisions may
be optimal---see Example \ref{exa: Uniform-unresponsive}. We now show
that, under internal uncertainty, delegation sets that offer some
discretion but are low-dimensional are suboptimal. 

\begin{prop}\label{prop:fulldimension}
Suppose that the principal's payoff function
$v(a,\theta)$ is strictly quasiconcave in $a$. Suppose that for every affine subspace $L\subseteq\mathbb{R}^n$ with
$\mathrm{dim}L<n$, we have
\begin{equation}
F\bigl(\{\theta\in\Theta:A^*(\theta)\subseteq L\}\bigr)=0
\label{eq:full_dimension_condition}
\end{equation}
 Then any delegation set $D$ with
$0<\mathrm{dim}D<n$ is strictly outperformed by a singleton and
cannot be max--min optimal.
\end{prop}

Condition (\ref{eq:full_dimension_condition}) requires that, for
any fixed proper affine subspace of $\mathbb{R}^n$, in almost
every state some preferred action lies outside it.  It is satisfied if $A^*$ contains a measurable
selector whose distribution has a density on $\mathbb{R}^n$.
It is also satisfied if $\mathrm{dim}A^*(\theta)=n$ almost surely. 

To see why low-dimensional delegation sets are suboptimal, first notice that
every action in $D$ is visible from any point outside its affine hull,
$\mathrm{aff}D$. Since $\mathrm{dim}D<n$, condition
(\ref{eq:full_dimension_condition}) guarantees that, in almost every state,
some possible preferred action lies outside $\mathrm{aff}D$. The principal must
therefore allow for every action in $D$ to be chosen by the agent, so her
worst-case payoff in such a state is $\min_{a\in D}v(a,\theta)$. Because $D$
contains at least two distinct actions, strict quasiconcavity implies that
replacing $D$ with the midpoint of any two distinct actions strictly improves
the principal's payoff in almost every state.

\subsection{Resource Allocation in a Radially Symmetric World }

\label{subsec.ball}

To clarify how preference uncertainty affects discretion, consider the
following resource allocation problem: a principal allocates resources
$a=(a_{1},a_{2})$ to two projects (for instance, she needs to staff both
projects, or assign computing time to each project). Her payoff depends on the
profitability of each project and is given by $v(a, \theta) = g(\|a - \lambda
\theta\|)$ where $0 < \lambda \leq 1$ captures how responsive the optimal
allocation is to the state $\theta=(\theta_{1},\theta_{2})$, and
$g:\mathbb{R}_{+}\rightarrow\mathbb{R}$ is a concave, strictly decreasing loss
function. For example, when $g(z)=-z^{2}$, then the principal's payoff becomes
$v(a,\theta)=-\sum_{i}(a_{i}-\lambda\theta_{i})^{2}$, which is the standard
quadratic payoff function.

Regarding the state, we assume that the prior is radially symmetric
around the mean $(\mu_{1},\mu_{2})$. We normalize the state around
this mean so that $\Theta$ is the closed unit ball $B(0,1)$
in $\mathbb{R}^{2}$ and $\theta$ is distributed radially symmetrically
around $(0,0)$ with full support: if $f$ is the density
of the distribution of $\theta$, then $f(\theta)=f(\theta')>0$ if
$\left\Vert \theta\right\Vert =\left\Vert \theta'\right\Vert $.

The principal knows that the agent's most preferred allocation belongs to
\[
A^*(\theta)=B(\theta,\delta\|\theta\|),\qquad 0\leq\delta<1.
\]
Thus, uncertainty about his preferred allocation grows proportionally
with the size of the state. We maintain the baseline assumptions on
$\mathscr{U}$ and assume that $A$ contains $B(0,1+\delta)$. \footnote{Since
$\bigcup_{\theta\in\Theta}A^*(\theta)=B(0,1+\delta)$, this disk is the
minimal set implementing full delegation.} When $\delta=0$, the principal
knows that $a^*(\theta)=\theta$, but she remains uncertain about how the
agent trades off allocations when this preferred choice is unavailable.

\paragraph{Max--Min Optimal Delegation}

Despite the uncertainty about both the agent's preferred allocation and his
response to constraints, the max--min optimal rule takes a simple form.

\begin{prop}
\label{prop:Ball-Robust}
In the environment described above,
the max--min optimal minimal delegation sets satisfy:
\begin{enumerate}[label=(\roman*), ref=\roman*]
\item If $\lambda<(1+\delta)/2$, $D^*=\{0\}$ is uniquely optimal.
\item If $\lambda>(1+\delta)/2$, $D^*=B(0,1+\delta)$ is uniquely optimal.
\item If $\lambda=(1+\delta)/2$, both $D^*=\{0\}$ and
$D^*=B(0,1+\delta)$ are optimal.
\end{enumerate}
\end{prop}

A robust approach leads in this case to simple optimal rules: the principal either foregoes any restriction
on the agent's choice when they are sufficiently aligned (i.e., when
$\lambda>(1 + \delta)/2$), or she grants no discretion to the agent when misaligned (i.e.,
when $\lambda<(1 + \delta)/2$). In turn, the knife-edge case $\lambda= (1 +
\delta)/2$ generates an indeterminacy as both rules are
optimal.

To understand the effect of internal uncertainty, we consider first the perfect-identification case
$\delta=0$---so that the principal knows
$a^*(\theta)=\theta$. This allows us to isolate the effect of uncertainty about
how the agent responds to constraints, while also facilitating the comparison
with the Bayesian benchmark, in which the principal knows the agent's
utility function. Specifically, suppose that the principal knows that the
agent's payoff function satisfies the symmetric specification
$u(a,\theta)=\tilde g(\|a-\theta\|)$, where $\tilde
g:\mathbb{R}_+\rightarrow\mathbb{R}$ is strictly decreasing.  The agent
therefore chooses the permitted allocation closest to $\theta$. The following lemma provides conditions under which
the principal optimally imposes a common bound on the size of the allocation
across all directions. For ease of comparison, we specialize the principal's payoff to the quadratic specification $g(z)=-z^2$. 

\begin{lem}
\label{lem:Ball-Bayesian}
Suppose $0<\lambda<1$; $g(z)=-z^2$; and the principal
knows that $u(a,\theta)=\tilde g(\|a-\theta\|)$, where $\tilde g$ is
strictly decreasing. Set direction $d=(0,1) \in \mathbb{R}^2$. If $r\mapsto
f(rd)$ is continuously differentiable on $[0,1]$ and
\begin{equation}
(3-2\lambda)f(rd)
+(1-\lambda)r\frac{d}{dr}f(rd)\geq0,
\qquad 0<r\leq1,
\label{eq:disk-bayesian-density}
\end{equation}
then $D^S=B(0,r^S)$ is optimal among all compact delegation
sets, where $r^S$ is the unique solution in $(0,\lambda)$ to
\begin{equation}
\int_{r^S}^1(r^S-\lambda r)\,r f(rd)\,dr=0.
\label{eq:disk-bayesian-radius}
\end{equation}
\end{lem}

Condition (\ref{eq:disk-bayesian-density}) holds whenever the
density is nondecreasing with distance from the origin, including
the uniform prior. Equation (\ref{eq:disk-bayesian-radius})
equates the optimal cap to the principal's average preferred radius among
the states in which the cap binds. Since $0<r^S<\lambda<1$, the
Bayesian-optimal disk grants positive but restricted discretion, and (weakly) increases as the agent is more aligned.

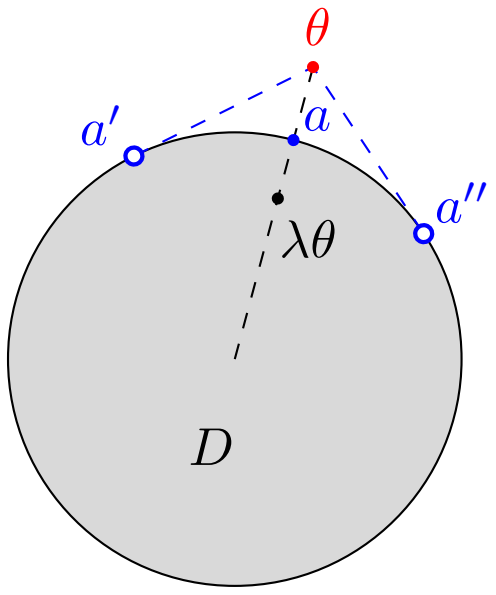
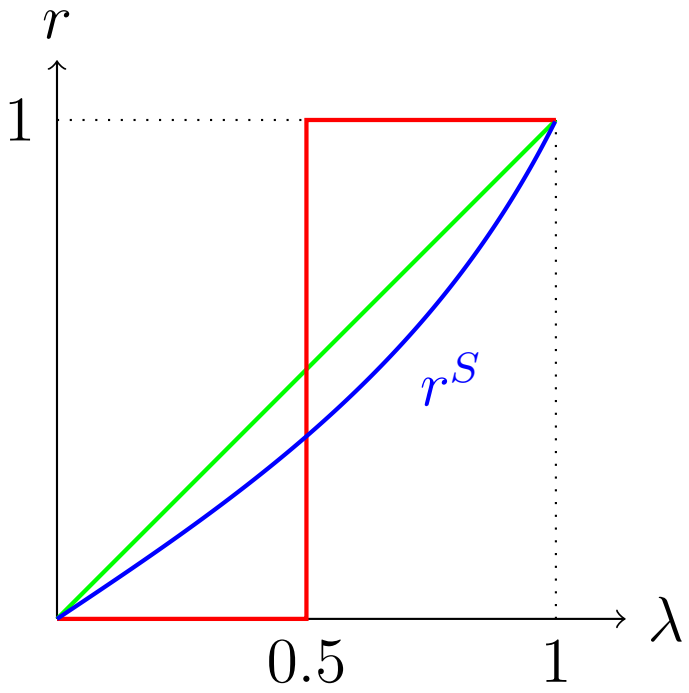
\begin{figure}[t]
\centering
\newcommand{\radiusTickSpace}{6mm}
\newcommand{\choiceRadius}{0.75}
\pgfmathsetlengthmacro{\choiceDiskRadius}{2*\choiceRadius*1cm}
\begin{subfigure}[b]{.48\linewidth}
  \centering
  \begin{tikzpicture}[every node/.style={font=\footnotesize}]
    \path (0,-\choiceDiskRadius) -- ++(0,-\radiusTickSpace);
    \draw[fill=gray!30] (0,0) circle[radius=\choiceDiskRadius];
    \begin{scope}[scale=2,rotate=-15]
      \pgfmathsetmacro{\tangentY}{\choiceRadius^2}
      \pgfmathsetmacro{\tangentX}{\choiceRadius*sqrt(1-\choiceRadius^2)}
      \coordinate (agentIdeal) at (0,1);
      \coordinate (principalIdeal) at (0,.55);
      \coordinate (projection) at (0,\choiceRadius);
      \coordinate (leftContact) at (-\tangentX,\tangentY);
      \coordinate (rightContact) at (\tangentX,\tangentY);

      \node at (0,-.3) {$D$};
      \draw[black,dashed] (0,0) -- (agentIdeal);
      \draw[blue,dashed] (leftContact) -- (agentIdeal) -- (rightContact);
      \fill[red] (agentIdeal) circle (.02) node[above,xshift=.03cm] {$\theta$};
      \fill[black] (principalIdeal) circle (.02)
        node[below,xshift=.2cm] {$\lambda\theta$};
      \fill[blue] (projection) circle (.02) node[above right,inner sep=1.6pt] {$a$};
      \draw[blue,thick,fill=white] (leftContact) circle (.028)
        node[above left,inner sep=1.7pt] {$a'$};
      \draw[blue,thick,fill=white] (rightContact) circle (.028)
        node[above right,inner sep=1.7pt] {$a''$};
    \end{scope}
  \end{tikzpicture}
  \caption{Different Choice Rules.}\label{disk_choicerule}
\end{subfigure}\hfill
\begin{subfigure}[b]{.48\linewidth}
  \centering
  \begin{tikzpicture}
    \path (0,0) -- ++(0,-\radiusTickSpace);
    \begin{scope}[scale=3.3]
      \draw[->] (0,0) -- (1.14,0) node[right] {$\lambda$};
      \draw[->] (0,0) -- (0,1.12) node[above] {$r$};
      \draw[dotted] (0,1) node[left] {$1$} -- (1,1);
      \draw[dotted] (1,0) node[below] {$1$} -- (1,1);
      \draw[green,thick] (0,0) -- (1,1);
      \draw[red,thick] (0,0) -- (.5,0) -- (.5,1) -- (1,1);
      \node[below] at (.5,0) {$0.5$};
      \draw[blue,thick,domain=0:1,samples=161] plot
        (\x,{(sqrt((3+6*\x)/(3-2*\x))-1)/2});
      \node[blue] at (.79,.48) {$r^S$};
    \end{scope}
  \end{tikzpicture}
  \caption{$F\sim U(B(0,1))$.}\label{radius_change}
\end{subfigure}
\caption{Choice rules and optimal delegation radii under perfect identification ($\delta=0$).}
\end{figure}

Comparing Proposition \ref{prop:Ball-Robust} when $\delta = 0$ and Lemma
\ref{lem:Ball-Bayesian}, we see that, qualitatively, optimal delegation sets are similar in both cases (i.e., closed balls centered at the origin).  However, the two criteria lead to
markedly different levels of discretion. With known preferences, the
principal gradually tightens the restriction as $\lambda$ falls, but always
grants some discretion for every $\lambda>0$. Under a max--min approach, she
instead maintains full delegation as long as $\lambda>1/2$ and grants no
discretion when $\lambda<1/2$. See Figure \ref{radius_change}, where the
optimal radius for the known-preference case is drawn for a uniform state distribution.

The reason is that, when preferences are known, the principal
anticipates that a constrained agent at $\theta$ will scale
resources down to $a=\tilde{\alpha}\theta$, with
$\tilde{\alpha}=r^S/\|\theta\|$. She can therefore ensure a closer
match to her preferred allocation in expectation by reducing
$r^S$ as $\lambda$ falls. However, when she does not know how the
agent trades off different allocations, reducing the cap can lead
to a more unequal scaling of resources under a worst-case
scenario---see Figure \ref{disk_choicerule}. If $\lambda>1/2$,
this worst-case response to a binding cap leads to an allocation
that is farther away from her preferred allocation
than simply allowing the agent to select $a=\theta$. Thus, as long as $\lambda>1/2$ the
principal does not reduce the agent's discretion as he becomes
more misaligned.
This logic changes drastically when $\lambda<1/2$: in every
nonzero state, both the agent's preferred allocation and his
worst-case choice from a disk $B(0,\rho)$ with $\rho>0$ are farther
away from the principal's ideal allocation than the origin.
Therefore, while a predictable response to constraints allows the
Bayesian principal to fine-tune the level of discretion,
uncertainty about this response makes it optimal for the robust
principal to grant no discretion and set $D^*=\{0\}$.

To understand the effect of uncertainty over the agent's bias, suppose that $\delta>0$. Consider the hypothetical
situation in which the principal knows that the agent's preferred
allocation is $(1+\delta)\theta$, but remains uncertain about how he trades off losses across permitted allocations. After rescaling allocations by $1+\delta$,
the perfect identification result shows that full delegation is
optimal when $\lambda>(1+\delta)/2$ and no delegation is optimal
when $\lambda<(1+\delta)/2$.
In fact, under full delegation, $(1+\delta)\theta$ is the worst
preferred allocation at every state when the principal faces the entire
uncertainty $A^*(\theta)=B(\theta,\delta\|\theta\|)$. Thus, under full
delegation, the principal's worst-case payoff is the same whether she knows
that the agent's preferred allocation is $(1+\delta)\theta$ or knows only that
it belongs to $B(\theta,\delta\|\theta\|)$.  Meanwhile, the worst-case payoff of any competing
rule cannot increase when all most-preferred allocations in $B(\theta,\delta\|\theta\|)$ become possible.
Therefore, whenever full delegation is optimal in the hypothetical situation,
it remains optimal under the entire correspondence.  The same argument applies
to no delegation: its payoff is independent of the agent's preferences and
hence remains unchanged, while no competing rule's worst-case payoff improves.

\paragraph{Tightness and Discretion}

This example shows that the tightness result in Proposition
\ref{prop:tight-ally} does not extend to multiple dimensions.
When $(1+\delta)/2<\lambda<1+\delta$, the unique optimal
delegation set is $B(0,1+\delta)$, which strictly contains the
principal's preferred-action range $A_P=B(0,\lambda)$. Thus,
the principal allows allocations that are never optimal for
her in any state. She allows these allocations because
restricting the agent to $B(0,\lambda)$ would expose her to
unfavorable adjustments across projects. This failure of
tightness occurs even under perfect identification, when
$\delta=0$ and $1/2<\lambda<1$.

The example also shows that preference uncertainty can lead to
either more or less discretion. When $\delta=0$, comparison with
the Bayesian benchmark in Lemma \ref{lem:Ball-Bayesian} shows
that uncertainty about the agent's constrained trade-offs leads
the agent to enjoy more discretion (when $\lambda>1/2$) or less discretion
(when $\lambda<1/2$)---see Figure \ref{radius_change}.

\subsection{Alignment and Discretion}\label{subsec.cube}

 A central tenet of the delegation literature is that increased alignment should lessen the constraints principals impose on their agents. We now introduce a stylized model to show that uncertainty about how the agent trades off losses from suboptimal choices can make full delegation optimal with sufficient alignment.
 
Suppose that the state space and the action space are 
$n$-dimensional cubes that can be written as $A=\Theta=\Theta_{1}\times\Theta_{2}=[0,1]^{n_1} \times [0,1]^{n_2}$ with $n_1+n_2=n$. To
model alignment, we write $a=(a_{1},a_{2})$ and for 
$\theta=(\theta_{1},\theta_{2})\in\Theta_{1}\times\Theta_{2}$ we let $a^{P}(\theta)=(a_{1}^{P}(\theta),a_{2}^{P}(\theta))$ denote the
principal's preferred action. The principal knows that the agent shares her
preferred action in $\Theta_{2}$, but she may be uncertain
about his preferred action in $\Theta_{1}$:
\begin{gather}
  A^{*}(\theta)=A_{1}^{*}(\theta_{1})\times\{\theta_{2}\}
  \qquad\text{and}\qquad
  a_{2}^{P}(\theta)=\theta_{2}.
  \label{eq:cube-Astar}\\
  \label{eq:max-bias}
\sup_{a_1 \in A^*_1(\theta_1)}\Vert a_1-a_1^P(\theta)\Vert_{\infty}\leq b, \quad \forall \theta.
\end{gather}
That is, $\Theta_{1}=[0,1]^{n_1}$
captures the conflicting dimensions, in which the preferred decisions of
principal and agent may differ, while $\Theta_{2}=[0,1]^{n_2}$ captures the
aligned dimensions, in which principal and agent are ``\emph{superficially
aligned}'' as their preferred actions coincide. We assume that $\theta_1$ and $\theta_2$ are
independent, and that no state in $\Theta_2$ is negligible: for some
$\gamma>0$, the marginal density of $\theta_2$ satisfies
$f_2(\theta_2) \geq \gamma$ for all $\theta_2\in\Theta_2$.

A key determinant of the constraints imposed on the agent is the principal's state-contingent loss from deviations from her preferred decision.
We assume that this loss cannot increase either too slowly or too
rapidly,
\begin{gather}
0\leq v(a^{P}_1(\theta),a_2,\theta)-v(a_1,a_2,\theta)\leq\bar{\kappa}\Vert a_{1}-a_{1}^{P}(\theta)\Vert_{q}^{q}\quad\forall a,\theta,\label{eq:bounds-loss-n2}\\
 v(a_1,a^{P}_2(\theta),\theta)-v(a_1,a_2,\theta)\geq\ubar{\kappa}\Vert a_{2}^{P}(\theta)-a_{2}\Vert_{q}^{q}\quad\forall a,\theta,\label{eq:bounds-loss-n1}
\end{gather}
for some $\bar{\kappa}$, $\ubar{\kappa}>0$ and $\Vert\theta\Vert_{q}^{q}=\sum_i|\theta_i|^q$ for some positive $q$.

In this context, sufficient alignment leads the principal to impose no restrictions on the agent's choice.

\begin{prop}
\label{prop:Aligned-Misaligned}Suppose that the maximum bias $b$ and the numbers of conflicting and aligned dimensions, $n_{1}$ and $n_{2}$, satisfy
\begin{gather}
\frac{n_{2}}{n_{1}}>\frac{\bar{\kappa}}{\ubar{\kappa}}\frac{(1+q)2^{q}}{\gamma}\,b^{q}.\label{eq:bounds-loss}
\end{gather}
Then full delegation is the essentially unique max--min optimal delegation set.
\end{prop}

This proposition shows that the principal does not need the bias to vanish to
lift all restrictions on the agent. Our model allows for two ways of
conceptualizing preference alignment: reducing the bias over conflicting
decisions for a fixed dimensional problem, or increasing the set of aligned
decisions for a given bias. We discuss each notion separately.

\paragraph{Mitigating Bias along Conflicting Dimensions}

Fix the conflicting and aligned dimensions $n_1$ and $n_2$. It is intuitive that the agent should get more discretion as the maximum bias $b$ decreases. In fact, \eqref{eq:bounds-loss} provides a bound on the bias so that full delegation is optimal. To understand \eqref{eq:bounds-loss}, note that uncertainty about how the agent trades
off $a_{1}$ and $a_{2}$ implies that a restriction on $a_{1}$ leads
the agent to shift away from the (mutually) preferred decision $a_{2}(\theta_2)$
in the aligned dimension. Thus, the principal weighs the potential gain
from restricting discretion on the conflicting decision $a_1$---which is bound by (\ref{eq:bounds-loss-n2})---
against the potential distortion induced in the aligned decision $a_2$---which is bounded below by (\ref{eq:bounds-loss-n1}). The former gain increases in the maximum bias $b$, while the latter loss does not. Therefore, when $b$
is small, as given by (\ref{eq:bounds-loss}), the principal would rather
tolerate the agent's bias in the conflicting decisions than risk a distortion
along the aligned ones. 

We argued in our introductory example (where $n_1=n_2=1$) that Knightian uncertainty about how the agent trades off losses may lead a (seemingly innocuous) cap on $a_1$ to backfire. If we apply Proposition \ref{prop:Aligned-Misaligned} to that example, and assume a uniformly distributed $\theta_2$, with $q=2$ and $\underline{\kappa}=\bar{\kappa}=1$, then whenever $b<1/\sqrt{12}$ the principal imposes no constraints on the agent.

\paragraph{Task Complexity: Aligned vs Misaligned Dimensions}
We can use this model to explore the role of task complexity
on the optimal level of discretion, where we capture task complexity by the number of different dimensions of the agent's decision. We have in mind high-dimensional tasks that
involve different interrelated decisions that are information-intensive. For example, physicians and surgeons in the ED must make multiple, interrelated decisions in the course of a shift that depend on information gathered from different sources---see, e.g., \cite{Chan2018}.

Condition \eqref{eq:bounds-loss} shows that the principal will refrain from micromanaging
the agent through restrictions on misaligned decisions $a_{1}$ when
the task becomes more complex along the aligned decisions $a_{2}$. The intuition mimics the case of small bias above: the principal trades off the potential gain
when restricting discretion along the conflicting dimensions---which is bounded by (\ref{eq:bounds-loss-n2})---
against the potential distortion induced in the aligned dimensions---which is bounded below by (\ref{eq:bounds-loss-n1}). The latter loss increases as
the aligned dimensions become more complex.
 
 There are several examples of firms foregoing formal controls on tasks over which workers may be misaligned. For example, hospitals seldom enact doctor- or time-specific limits on diagnostic testing, despite its potential overuse by physicians (see \cite{AbaluckAghaKabrhelVenkatesh2016}, \cite{Chan2018}, \cite{mullainathan2022}).

\section{Extensions}\label{sec:Extensions}
We now test the robustness of our results by considering three extensions: (i) the principal faces uncertainty about the
distribution of the state; (ii) monetary transfers are allowed; and (iii) the principal has more knowledge about how the agent makes trade-offs.


\subsection{Uncertainty over the Distribution of the State}
\label{Extension_Uncertainty_State}
 
In the baseline model, the principal evaluates delegation sets by weighting her state-wise
worst-case payoff by the likelihood of each state as given by her prior $F$. We could have, instead, adopted a Knightian approach towards the distribution of $\theta$. Formally,
denote by $\mathcal{F}$ a set of probability distributions over $\Theta$. The joint max--min design problem is
\begin{equation}
V_{\mathcal{F}}\equiv\sup_{D}\inf_{u\in\mathscr{U}} \inf_{F^{\prime} \in \mathcal{F}}
\mathbb{E}_{F^{\prime}}[v(\tilde{a}(\theta;u,D),\theta)].
\label{eq:doubly-robust-design}
\end{equation}
We obtain our main model as a special case of (\ref{eq:doubly-robust-design}) by setting $\mathcal{F}=\{ F\}$. Our main insight is that Theorem \ref{theorem:convex} extends to the joint max--min design problem: convexifying a delegation set always improves the principal's robust guarantee.
 
\begin{prop}\label{fully_robust_convex}
For any delegation set $D$ and any set of distributions $\mathcal{F}$,
\[
  \inf_{u\in\mathscr{U}}\inf_{F^{\prime}\in\mathcal{F}}
  \mathbb{E}_{F^{\prime}}[v(\tilde{a}(\theta;u,D),\theta)]
  \leq
  \inf_{u\in\mathscr{U}}\inf_{F^{\prime}\in\mathcal{F}}
  \mathbb{E}_{F^{\prime}}[v(\tilde{a}(\theta;u,\mathrm{co}D),\theta)].
\]
Consequently, there is always a solution to (\ref{eq:doubly-robust-design})
that is convex.
\end{prop}
 
Thus, convexification improves upon any delegation set regardless of the
principal's uncertainty about the distribution of the state. The reason is
that Theorem~\ref{theorem:convex} holds state by state: filling the holes of
a delegation set weakly raises the principal's worst-case payoff in every
state, and hence under every distribution of the state.

\subsection{Monetary Transfers}

Our analysis so far has followed the classical delegation framework and
restricted the principal to choosing a delegation set. In many settings,
however, the principal can also use monetary transfers to influence the agent's
decisions. We now extend the analysis to incorporate monetary transfers and
show that a robust approach clarifies why, in complex tasks, it is often
difficult to design clear and strong incentive schemes based on monetary
payments.

Suppose that the principal and the agent care about monetary transfers and their
payoffs are quasi-linear: $v(a, \theta) -t$ for the principal and $u(a, \theta)
+ t$ for the agent, with $t \in \mathbb{R}_+$ the transfer from the principal
to the agent. As before, the principal only knows that $u \in \mathscr{U}$. The
principal can now use monetary incentives in addition to a delegation set. By
the taxation principle,\footnote{See, for example, Lemma 4.2.3 in
\citet{rakesh2011mechanism}.} without loss of generality we can represent any
mechanism as a combination of a delegation set $D$ and a transfer scheme $t : D
\rightarrow \mathbb{R}_+$, with the agent obtaining $u(a, \theta) + t(a)$ upon
choosing $a \in D$ and the principal obtaining $v(a, \theta) - t(a)$. We denote
such a mechanism by $(D, t)$. To ensure that the agent always finds an optimal
action, we require the transfer scheme $t$ to be continuous.

A special class of mechanisms sets transfers identically to zero. Such a
mechanism, denoted $(D, 0)$, is equivalent to offering only the delegation set
$D$ as in the baseline model. Consequently, the principal can secure at least
as much as in the pure delegation environment. The proposition below shows that
this is in fact the most that the principal can obtain: monetary transfers can
not be used to achieve a higher worst-case payoff.

\begin{prop}
\label{prop_moneyandDelegation}
Let $D^*$ be a max--min optimal delegation set in the
baseline model. Then $(D^*,0)$ is max--min optimal
when decision-contingent monetary transfers are allowed.
\end{prop}

In the baseline model, the principal is uncertain about how the agent trades
off actions in terms of their payoffs, $u(a,\theta)$. Introducing transfers
adds a second layer of uncertainty, as she does not know how the agent trades
off decision-payoffs against money. This additional uncertainty prevents her
from improving her worst-case payoff by using monetary payments.

\subsection{More Knowledge about Trade-offs}
One concern with Theorem \ref{theorem:convex} is that, while allowing for an arbitrary form of external uncertainty and bias uncertainty, our model focuses on extreme uncertainty about how the agent trades off losses, allowing payoff functions that put little structure on how the agent's choice rule varies across states.

In this subsection, we utilize the tractability of the unidimensional environment to explore the robustness of our results by allowing the principal to possess more knowledge about the agent's trade-offs, which shrinks her uncertainty set. In particular, our first result shows that the optimality of interval delegation is monotone in trade-off uncertainty: if interval delegation is optimal under smaller trade-off uncertainty, it is also optimal under larger trade-off uncertainty. Our second result focuses on the canonical class of supermodular preferences and shows that interval delegation remains robustly optimal.

\paragraph{Monotone Comparative Statics}
We allow the principal to have better knowledge about how the agent makes trade-offs, so that her uncertainty set is
\[
  \mathscr{U}=\mathscr{U}_{A^{*}}\cap\mathscr{U}_{T},\qquad\text{where }\mathscr{U}_{T}\subseteq\mathscr{U}_{qc}.
\]
We require that $\mathscr{U}_{T}$ restricts only how the agent trades off losses, not his bias: every measurable selector of $A^{*}$ is the preferred-action function of some $u\in\mathscr{U}_{A^{*}}\cap\mathscr{U}_{T}$. The main model shows that when the trade-off uncertainty set $\mathscr{U}_{T}$ is as large as the set of all strictly quasiconcave utility functions, $\mathscr{U}_{qc}$, a convex (interval) delegation set is optimal.

\begin{prop}
  \label{prop_monotoneOptimal}
  For any $\mathscr{U}_{T_1}\subseteq\mathscr{U}_{T_2}\subseteq\mathscr{U}_{qc}$, if the interval delegation rule $[a_0,a_1]$ is optimal when $\mathscr{U}=\mathscr{U}_{A^{*}}\cap\mathscr{U}_{T_1}$, then $[a_0,a_1]$ is also optimal when $\mathscr{U}=\mathscr{U}_{A^{*}}\cap\mathscr{U}_{T_2}$.
\end{prop}

Proposition \ref{prop_monotoneOptimal} suggests that our main result, Theorem \ref{theorem:convex}, will hold when the uncertainty about how the agent makes trade-offs is sufficiently large.

\paragraph{Supermodular Preferences}
The delegation literature typically assumes that the agent's preferences change monotonically with the state. Thus, we restrict the agent's payoff to the class of supermodular payoff functions, 
\[
  \mathscr{U}_{s}\equiv\{u:\ u\text{ is supermodular in }(a,\theta)\}.
\]
The next proposition shows that interval delegation remains max--min optimal
even if the principal knows that the agent's payoff is supermodular, so that
her uncertainty set shrinks to
$\mathscr{U}_{A^{*}}\cap\mathscr{U}_{qc}\cap\mathscr{U}_{s}$. Because
generalized quadratic payoffs need not be supermodular, this set is not covered
by Theorem~\ref{theorem:convex}, and the result requires a separate argument.

\begin{prop}\label{prop_supermodular}
Suppose that $\Theta\subset\mathbb{R}$ is an interval; $v(\,\cdot\,,\theta)$ is
concave for every $\theta$; and the uncertainty set is
$\mathscr{U}=\mathscr{U}_{A^{*}}\cap\mathscr{U}_{qc}\cap\mathscr{U}_{s}\neq\emptyset$.
Then interval delegation is max--min optimal under both
(\ref{eq: definition V_U}) and (\ref{eq: definition V_I}).
\end{prop}

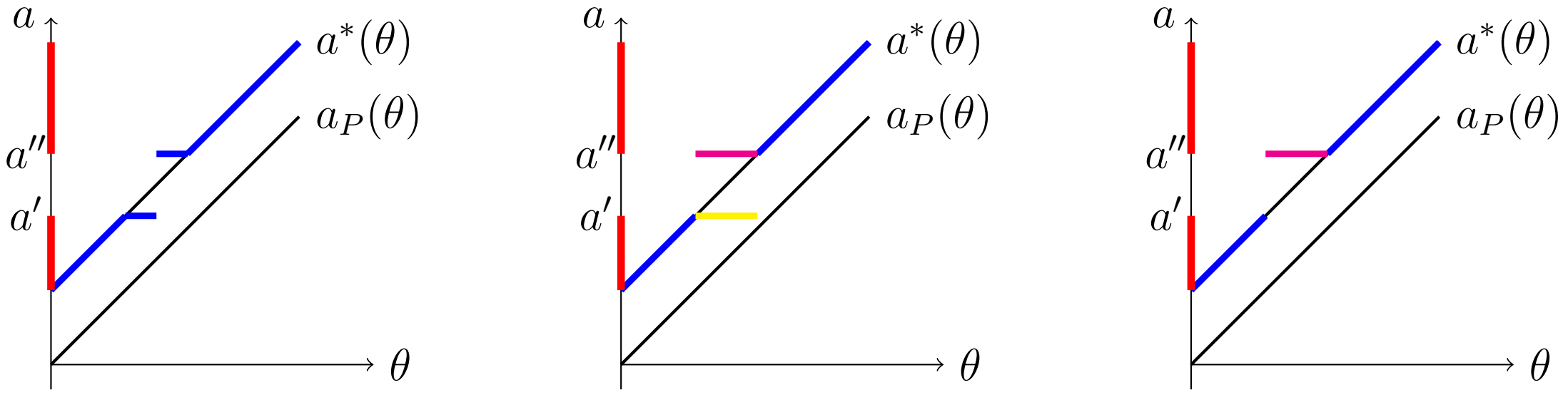
\begin{figure}[t]
\centering %
\begin{minipage}[c]{0.32\textwidth}%
\begin{tikzpicture}[scale=2.3]
                \draw[->] (0, 0) -- (1.3, 0) node[right] {$\theta$};
                \draw[->] (0, -0.1) -- (0, 1.4) node[left] {$a$};
                \draw[black, thick] (0, 0) -- (1, 1) node[right]{$a_P(\theta)$};
                \draw[black, thick] (0, 0.3) -- (1, 1.3) node[right]{$a^*(\theta)$};
\node at (-0.1,0.61) {$a'$};
\node at (-0.1,0.86) {$a''$};
                \draw[blue, line width=0.6mm] (0, 0.3) -- (0.3, 0.6);
                \draw[blue, line width=0.6mm] (0.3, 0.6) -- (0.425, 0.6);
                \draw[blue, line width=0.6mm] (0.55, 0.85) -- (1, 1.3);
                \draw[blue, line width=0.6mm] (0.425, 0.85) -- (0.55, 0.85);
                \draw[red, line width=0.7mm] (0, 1.3) -- (0, 0.85);
                \draw[red, line width=0.7mm] (0, 0.3) -- (0, 0.6);
            \end{tikzpicture} \subcaption{Principal knows $u$.} \label{fig:unidimension_a} %
\end{minipage}%
\begin{minipage}[c]{0.32\textwidth}%
\begin{tikzpicture}[scale=2.3]
\node at (-0.1,0.61) {$a'$};
\node at (-0.1,0.86) {$a''$};
                \draw[->] (0, 0) -- (1.3, 0) node[right] {$\theta$};
                \draw[->] (0, -0.1) -- (0, 1.4) node[left] {$a$};
                \draw[black, thick] (0, 0) -- (1, 1) node[right]{$a_P(\theta)$};
                \draw[black, thick] (0, 0.3) -- (1, 1.3) node[right]{$a^*(\theta)$};
                \draw[blue, line width=0.6mm] (0, 0.3) -- (0.3, 0.6);
                \draw[yellow, line width=0.6mm] (0.3, 0.6) -- (0.55, 0.6);
                \draw[blue, line width=0.6mm] (0.55, 0.85) -- (1, 1.3);
                \draw[magenta, line width=0.6mm] (0.3, 0.85) -- (0.55, 0.85);
                \draw[red, line width=0.7mm] (0, 1.3) -- (0, 0.85);
                \draw[red, line width=0.7mm] (0, 0.3) -- (0, 0.6);
            \end{tikzpicture} \subcaption{Possible choices if $u\in\mathscr{U}.$}
\label{fig:unidimension_b} %
\end{minipage}%
\begin{minipage}[c]{0.32\textwidth}%
\begin{tikzpicture}[scale=2.3]
\node at (-0.1,0.61) {$a'$};
\node at (-0.1,0.86) {$a''$};
                \draw[->] (0, 0) -- (1.3, 0) node[right] {$\theta$};
                \draw[->] (0, -0.1) -- (0, 1.4) node[left] {$a$};
                \draw[black, thick] (0, 0) -- (1, 1) node[right]{$a_P(\theta)$};
                \draw[black, thick] (0, 0.3) -- (1, 1.3) node[right]{$a^*(\theta)$};
                \draw[blue, line width=0.6mm] (0, 0.3) -- (0.3, 0.6);
                \draw[blue, line width=0.6mm] (0.55, 0.85) -- (1, 1.3);
                \draw[magenta, line width=0.6mm] (0.3, 0.85) -- (0.55, 0.85);
                \draw[red, line width=0.7mm] (0, 1.3) -- (0, 0.85);
                \draw[red, line width=0.7mm] (0, 0.3) -- (0, 0.6);
            \end{tikzpicture} \subcaption{Worst case if $u\in\mathscr{U}.$}
\label{fig:unidimension_c.} %
\end{minipage}\caption{Banning the decisions in $(a^{\prime},a^{\prime\prime})$ under perfect identification.}
\label{fig:restricting-discretion} 
\end{figure}

To build intuition, we focus on the perfect-identification case, $A^{*}(\theta)=\{a^{*}(\theta)\}$, and suppose first that
the principal also knows the agent's supermodular payoff function. Besides
setting a floor and a cap, the principal could ban intermediate decisions. When banning all decisions between, say, $a^{\prime}$ and
$a^{\prime\prime}$, the principal knows that the constrained agent selects the
lower decision when the state is below some threshold and the higher decision
when it is above---see Figure~\ref{fig:unidimension_a}.

When the principal does not know the agent's payoff function, however, his
choice rule is uncertain.
The proof of Proposition~\ref{prop_supermodular} shows that, for any cutoff
$c\in(a^{\prime},a^{\prime\prime})$, some strictly quasiconcave and
supermodular payoff function leads the agent to choose $a^{\prime}$ whenever
his preferred action lies in $(a^{\prime},c)$ and $a^{\prime\prime}$ whenever
it lies in $(c,a^{\prime\prime})$.
In particular, the principal must contemplate an agent who chooses $a^{\prime}$
in every state with $a^{*}(\theta)\in(a^{\prime},a^{\prime\prime})$, as well as
one who always chooses $a^{\prime\prime}$ in those states---see
Figure~\ref{fig:unidimension_b}. Allowing every decision in $[a^{\prime},a^{\prime\prime}]$ yields a higher
expected payoff than the average over all these cutoff rules, and hence a
higher payoff than the worst of them---see Figure~\ref{fig:unidimension_c.}.

\section{Conclusion}\label{sec:Conclusion}

Building on Cyert and March’s distinction between external and internal sources of uncertainty, we have analyzed how the latter shapes the design of organizational rules. We model internal uncertainty as Knightian uncertainty over agents’ payoff functions and study how a principal optimally constrains discretion when evaluating delegation sets under a max–min criterion. Our main finding is that, for broad classes of preference uncertainty, making rules more flexible weakly improves the principal's worst-case payoff, so there is always a robustly optimal delegation set that is convex; in particular, ``interval delegation'' is robustly optimal. This flexibility stands in stark contrast with Bayesian benchmarks under known preferences, where optimal rules can be intricate, forcing agents to choose between extremes, even in unidimensional environments.

A key technical ingredient is our characterization of visible sets and their
connection to constrained optimization: uncertainty regarding how the agent
trades off losses among suboptimal decisions implies that all constrained
optima lie in the set of points on the delegation set that are visible from the
unconstrained optimum. This geometric perspective on visibility underpins our
proof of the optimality of convex sets and allows us to characterize robustly
optimal delegation sets in several economically relevant cases.

Beyond its theoretical contribution, the analysis helps interpret heterogeneity in organizational practices. In contexts with weak alignment generated by short tenure and low-powered incentives---such as standardized jobs in logistics or the fast-food industry---our framework rationalizes strict rules and limited discretion. By contrast, in environments where career concerns or professional norms generate strong alignment---such as knowledge-intensive rotation programs or autonomous teams---our results provide a formal rationale for broad discretion in complex tasks and the suboptimality of micromanagement, even when principals are aware of the agent’s misalignment along some dimensions of their tasks.

The analysis suggests several directions for future work. Empirically, it yields testable predictions linking turnover, screening intensity, and team composition to the flexibility of delegation rules. Theoretically, incorporating internal uncertainty into organizational design models helps bridge formal organizational economics with the behavioral insights of Cyert and March, underscoring that managing the ``internal world'' of the firm is as central to performance as responding to external shocks.

 \bibliographystyle{apalike}
\bibliography{reference}

\begin{appendices}

  \section{Proofs}

\begin{proof}[\textbf{Proof of Lemma \ref{lem: Visible_continuous}}]
First, fix $D\in\mathcal{C}$. Take $x^k\rightarrow x$, and consider any
$y\in C(x,D)$. Let $y^k$ be the point closest to $x^k$ in
$[x^k,y]\cap D$. Then $y^k\in C(x^k,D)$. Because every $y^k$ is a convex
combination of $x^k$ and $y$, every accumulation point of $\{y^k\}$ must be a
convex combination of $x$ and $y$. Moreover, because $\{y^k\} \subset D$, every
accumulation point of $\{y^k\}$ must be in $D$ as well. Therefore, every
accumulation point belongs to $D\cap[x,y]=\{y\}$. It follows that
$y^k\rightarrow y$, proving lower hemicontinuity in $x$.

Next, fix $x\in A$. Suppose that $D^k\rightarrow D$ in the Hausdorff
metric. Given $y\in C(x,D)$, choose $z^k\in D^k$ with $z^k\rightarrow y$,
and let $y^k$ be the point closest to $x$ in $[x,z^k]\cap D^k$.
Then $y^k\in C(x,D^k)$. As above,
every accumulation point of $\{y^k\}$ lies in $[x, y]$.
Moreover, because $d(y^k, D) \leq d_H(D^k, D) \rightarrow 0$, where $d_H$
denotes the Hausdorff metric, we know that every accumulation point of
$\{y^k\}$ must be in $D$ as well. Therefore, every accumulation point belongs
to $[x, y] \cap D = \{y\}$. It follows that $y^k\rightarrow y$, proving lower
hemicontinuity in $D$.
\end{proof}

\begin{lem}\label{lem:visible_approx}

Fix a nonempty compact delegation set $D$. Let $a^*$ be any measurable selector
of $A^*$, and let $y:\Theta\rightarrow A$ be any measurable function.  There
exists a sequence of payoff functions $\{u^k\}_{k\geq 1}\subset
\mathscr{U}_{A^*}\cap\mathscr{U}_{gq}$ such that, for every state $\theta$ with
$y(\theta)\in C(a^*(\theta),D)$ and every $\varepsilon>0$,
\[
  \argmax_{a\in D}u^k(a,\theta)
  \subset B(y(\theta),\varepsilon)
\]
for all sufficiently large $k$.
\end{lem}

\begin{proof}
Let $e^1$ be the first unit vector in $\mathbb{R}^n$. For each $k\geq 1$,
define
\[
  h^k(z) \equiv -\frac{1}{k^2}(z_1)_+^2-(z_1)_-^2 -\sum_{i=2}^n z_i^2.
\]
By construction,
\begin{equation}\label{eq:hk_segment}
  h^k(z)\geq h^k(e^1) \quad\Longrightarrow\quad d(z,[0,e^1])\leq\frac{1}{k}.
\end{equation}
Indeed, if $z_1\leq 0$, $h^k(z) \geq h^k(e^1)$ implies
$\|z\|\leq 1/k$. If $z_1>0$, $h^k(z) \geq h^k(e^1)$ implies
  $z_1^2+k^2\sum_{i=2}^n z_i^2\leq 1$,
so $z_1\in(0,1]$ and the distance from $z$ to
$[0,e^1]$ is at most $1/k$.

Let $R:\mathbb{R}^n\rightarrow\mathbb{R}^{n\times n}$ be a Borel measurable
matrix-valued function such that $R(b)$ is invertible for every $b$, $R(0)=I$,
and $R(b)b=e^1$ whenever $b\neq 0$. Such a function can be constructed as follows.
For $b\neq 0$, let $s=\operatorname{sign}(b_1)$ and $r=b+s\|b\|e^1$,
where $\operatorname{sign}(0)=1$. Define
\[
  R(b) \equiv
  \operatorname{diag}\left(
    -\frac{s}{\|b\|},1,\ldots,1
  \right)
  \left(I-2\frac{rr^\top}{\|r\|^2}\right).
\]
It is straightforward to verify that $R(b)$ has the required
properties.

For every $\theta$, define $H(\theta) \equiv R(y(\theta)-a^*(\theta))$ and
construct
\[
  u^k(a,\theta) \equiv h^k\big(H(\theta)(a-a^*(\theta))\big).
\]
Because $a^*$, $y$, and $R$ are measurable, $u^k$ is measurable in $(a,\theta)$
and continuous in $a$. Moreover, each $u^k$ is strictly concave in $a$ and
uniquely maximized at $a^*(\theta)$. It is also straightforward to see that we
can write $u^k$ as
\[
  u^k(a,\theta)=
 -\big\|[W^k_1(\theta)(a-a^*(\theta))]_+\big\|^2
 -\big\|[W^k_2(\theta)(a-a^*(\theta))]_-\big\|^2,
\]
where $W_1^k(\theta)= \operatorname{diag}(1/k,1,\ldots,1)H(\theta)$ and
$W_2^k(\theta)=H(\theta)$. Hence $u^k\in\mathscr{U}_{A^*}\cap\mathscr{U}_{gq}$.

Finally, fix any state $\theta$ such that $y(\theta)\in C(a^*(\theta),D)$. If
$a^*(\theta) = y(\theta) \in D$, then for any $k$, $\argmax_{a \in D}u^k(a, \theta) =
y(\theta)$. Suppose $a^*(\theta) \neq y(\theta)$. By construction,
$H(\theta)(y(\theta)- a^*(\theta))=e^1$. Consider any $a^k\in\argmax_{a\in D}
u^k(a,\theta)$.  Since $y(\theta)\in D$, optimality of $a^k$ implies
$h^k(H(\theta)(a^k - a^*(\theta))) = u^k(a^k,\theta) \geq
u^k(y(\theta),\theta)=h^k(e^1)$. By (\ref{eq:hk_segment}), we have
\[
  d \left( H(\theta)(a^k-a^*(\theta)), \, [0,e^1] \right) \leq \frac{1}{k}.
\]
Because $H(\theta)$ is invertible and maps
$[a^*(\theta), \, y(\theta)]$ onto $[0, \, e^1]$, it follows that
\[
  d(a^k, \, [a^*(\theta), \, y(\theta)]) \leq\frac{\|H(\theta)^{-1}\|}{k} \longrightarrow 0.
\]
This implies that every accumulation point of $\{a^k\}$ belongs to $D \cap
[a^*(\theta), \, y(\theta)]$. But the assumption that $y(\theta) \in
C(a^*(\theta), \, D)$ requires $D \cap [a^*(\theta), \, y(\theta)] =
\{y(\theta)\}$. Thus, we have $a^k \rightarrow y(\theta)$. Since each $a^k$ is
chosen arbitrarily from $\argmax_{a \in D} u^k(a, \theta)$, we know that for
every $\varepsilon>0$, $\argmax_{a \in D} u^k(a, \theta) \subset B(y(\theta),
\, \varepsilon)$ for sufficiently large $k$ as desired.
\end{proof}

\begin{proof}[\textbf{Proof of Lemma \ref{lem: admissible_segment}}]
  Throughout the proof, we fix a delegation set $D$ and state $\theta$. First,
  consider any $a\in A_D(\theta)$. There exists $u\in\mathscr{U}$ such
that $a$ maximizes $u(\cdot,\theta)$ over $D$. Let $x\in A^*(\theta)$ be the
preferred action associated with $u$. Since $u$ is strictly star-shaped, every
action in $[x,a)$ is strictly preferred to $a$ whenever $a\neq x$. Therefore,
no such action can belong to $D$, implying that $a\in C(x,D)$. This also holds
when $a=x$. Hence,
\begin{equation}
  \label{eq:admissible_visible}
  A_D(\theta)
  \subseteq \bigcup_{x\in A^*(\theta)}C(x,D).
\end{equation}

Conversely, consider any $x\in A^*(\theta)$ and $z\in C(x,D)$. Since $A^*$ is
nonempty-valued, closed-valued, and weakly measurable, it admits a measurable
selector $a^*$. By modifying this selector at the single state $\theta$, we may
assume that $a^*(\theta)=x$.
Let $y(\cdot)$ be the constant function $y(\theta') \equiv z$ for every
$\theta'\in\Theta$.
Applying Lemma \ref{lem:visible_approx} for $a^*$ and $y$, we obtain
a sequence $\{u^k\}\subset \mathscr{U}_{A^*}\cap\mathscr{U}_{gq}
\subseteq\mathscr{U}$ such that, for every $\varepsilon>0$,
\[
  \argmax_{a\in D}u^k(a,\theta) \subset B(y(\theta),\varepsilon) = B(z,
  \varepsilon),
\]
for all sufficiently large $k$. In particular,
$B(z,\varepsilon)\cap A_D(\theta)\neq\emptyset$.
Since $\varepsilon>0$ is arbitrary, we have
$z\in\mathrm{cl}(A_D(\theta))$. Therefore,
\begin{equation}
  \label{eq:visible_admissible}
  \bigcup_{x\in A^*(\theta)}C(x,D) \subseteq\mathrm{cl}(A_D(\theta)).
\end{equation}
Combining (\ref{eq:admissible_visible}) and (\ref{eq:visible_admissible}) gives
(\ref{eq:AD=C}).

Finally, suppose that $\mathscr{U}=\mathscr{U}_{A^*}\cap\mathscr{U}_{ss}$.  We
show that every $y\in C(x,D)$, with $x\in A^*(\theta)$, can be uniquely
selected by an admissible payoff function. If $x=y$, an ordinary quadratic
payoff centered at $x$ uniquely selects $y$. Suppose $x\neq y$.  Pick a
sequence $y^k \in (y, \, x]$ such that $y^k \rightarrow y$. Let $\delta^k
\equiv \inf_{z \in [y^k, \, x]} d(z, D)$. Since $D$ is closed and $[y^k, x]
\subset D^c$, $d(z, D) > 0$ for any $z \in [y^k, \, x]$. Since $d(\,\cdot\,,
D)$ is continuous, we know $\delta^k > 0$.  Define $X^k \equiv
\mathrm{co}(\{y^k, \, B(x, \delta^k / 2)\}) \subset D^c$ and $X \equiv
\mathrm{cl}(\cup_k X^k)$. Since each $X^k$ is star-shaped with center $x$, so
is $X$. Define $g(a) = - \inf \{r \geq 0 :  a - x \in r( X - x)\}$, i.e., the
negative of the Minkowski functional associated with $X - x$. Since $X$ is
compact, star-shaped with center $x$, and $x \in \mathrm{int} X$, $g$ is
continuous, strictly star-shaped with center $x$. Let $a^*$ be a measurable
selector of $A^*$ satisfying $a^*(\theta) = x$.  Define $u: A \times \Theta
\rightarrow \mathbb{R}$ as $u(a, \theta') \equiv g(a + x - a^*(\theta'))$.
Since $g$ and $a^*$ are measurable, so is $u$. By properties of $g$, we know
that for each $\theta'$, $u(\,\cdot\,, \theta')$ is strictly star-shaped with
center $a^*(\theta')$. Thus, $u \in \mathscr{U}_{ss}$. By construction, we know
the upper level set $(g \geq -1) = X$. Since $X \cap D = \{y\}$, this means
that for all $a \in D \backslash \{y\}$, $g(a) < g(y)$. Therefore, $\argmax_{a
\in D} u(a, \theta) = \{y\}$, implying $y \in \hat{A}_D(\theta)$.
\end{proof}

\begin{lem}\label{lem:countablebasis}
There exists a sequence $\{b^{\ell}\}_{\ell\geq 1}$ of measurable selectors of
$A^*$ such that, for every $\theta$,
$A^*(\theta)=\mathrm{cl}\{b^1(\theta),b^2(\theta),\ldots\}$.
Consequently, for every delegation set $D$ and state $\theta$,
\[
  \mathrm{cl}\left(\bigcup_{x\in A^*(\theta)}C(x,D)\right)
  =\mathrm{cl}\left(\bigcup_{\ell\geq 1}C(b^{\ell}(\theta),D)\right).
\]
\end{lem}
\begin{proof}
The first assertion follows from Corollary 18.14 in
\citet{aliprantis2006infinite}, since $A^*$ is nonempty-valued,
closed-valued, and weakly measurable. For the second, fix $D$ and
$\theta$, and consider any $x\in A^*(\theta)$ and $a\in C(x,D)$.
Choose indices $\ell_k$ such that $b^{\ell_k}(\theta)\to x$.
By the first property of Lemma \ref{lem: Visible_continuous},
there exist $a^k\in C(b^{\ell_k}(\theta),D)$ with $a^k\to a$.
This proves one inclusion after taking closures. The other follows
because each $b^{\ell}$ is a selector of $A^*$.
\end{proof}

\begin{lem}\label{lem:visible_measurable}
Fix any delegation set $D$. For every measurable selector $a^*$ of $A^*$, the
correspondences $\theta\rightrightarrows C(a^*(\theta),D)$ and
$\theta\rightrightarrows \mathrm{cl}(C(a^*(\theta),D))$ are weakly measurable
and have measurable graphs.
\end{lem}
\begin{proof}
Consider $C(a^*(\cdot),D)$ first. For any open set $O\subset A$,
\[
  \{\theta:C(a^*(\theta),D)\cap O\neq\emptyset\}
  =(a^*)^{-1}\!\left(\{x:C(x,D)\cap O\neq\emptyset\}\right).
\]
The set inside the inverse image is open by the first property of Lemma
\ref{lem: Visible_continuous}. Since $a^*$ is measurable, $C(a^*(\cdot),D)$ is
weakly measurable.

For the measurable-graph property, define, for $k\geq 1$,
\[
  s^k(\theta,a)\equiv
  \min_{t\in[1/k,1]}
  d\big(ta^*(\theta)+(1-t)a,D\big),\qquad a\in D.
\]
Each $s^k$ is measurable in $(\theta,a)$. Indeed, the expression inside the
minimum is measurable in $(\theta,a)$ for fixed $t$ and continuous in $t$, so
its value equals the infimum over a countable dense subset of $[1/k,1]$.
Moreover,
\begin{align*}
  \mathrm{Gr}(C(a^*(\cdot),D))
  ={}&\{(\theta,a)\in\Theta\times D:a=a^*(\theta)\}\\
  &{}\bigcup \left(\bigcap_{k\geq 1}
  \{(\theta,a)\in\Theta\times D:s^k(\theta,a)>0\}\right).
\end{align*}
Thus $C(a^*(\cdot),D)$ has a measurable graph.

Finally, the closure of a set intersects an open set if and only if the
original set does. Hence $\mathrm{cl}(C(a^*(\cdot),D))$ is also weakly
measurable. Since it is closed-valued, it has a measurable graph by Theorem
18.6 in \citet{aliprantis2006infinite}.
\end{proof}

\begin{lem}\label{lem:near_worst_pair}
For every delegation set $D$, the function $\ubar{V}_D(\theta)$ is measurable.
Moreover, for every $\varepsilon>0$, there exist measurable functions
$a^*:\Theta\to A$ and $y:\Theta\to D$ such that $a^*(\theta)\in A^*(\theta)$
and $y(\theta)\in C(a^*(\theta),D)$ for every $\theta$, and
\begin{equation}\label{eq:near_worst_pair}
  v(y(\theta),\theta)
  \leq\ubar{V}_D(\theta)+\varepsilon
\end{equation}
for $F$-almost every $\theta$.
\end{lem}
\begin{proof}
Let $\{b^{\ell}\}_{\ell\geq 1}$ be the measurable selectors from Lemma
\ref{lem:countablebasis}. Define
\[
  g_{\ell}(\theta)\equiv
  \min_{a\in\mathrm{cl}(C(b^{\ell}(\theta),D))}
  v(a,\theta).
\]
By Lemma \ref{lem:visible_measurable}, the correspondence in this minimization
problem is nonempty, compact-valued, and weakly measurable. Since $v$ is
continuous, the measurable maximum theorem \citep[Theorem
18.19]{aliprantis2006infinite} implies that $g_{\ell}$ is measurable.  Lemmas
\ref{lem: admissible_segment} and \ref{lem:countablebasis}, together with
continuity of $v$, imply $\ubar{V}_D(\theta)=\inf_{\ell\geq
1}g_{\ell}(\theta)$.
In particular, $\ubar{V}_D$ is measurable.  For each $\theta$, let
$\ell(\theta)$ be the first index satisfying $g_{\ell(\theta)}(\theta)
  <\ubar{V}_D(\theta)+\frac{\varepsilon}{2}$.
Function $\ell(\cdot)$ is measurable because the family is countable.  Set
$a^*(\theta)=b^{\ell(\theta)}(\theta)$.

Now consider the correspondence
\[
  \Gamma(\theta)\equiv
  \left\{a\in C(a^*(\theta),D):
  v(a,\theta)<g_{\ell(\theta)}(\theta)
  +\frac{\varepsilon}{2}\right\}.
\]
It is nonempty, since the minimum defining $g_{\ell(\theta)}$ is taken over the
closure of the visible set and $v$ is continuous.  By Lemma
\ref{lem:visible_measurable}, $\Gamma$ has a measurable graph. Aumann's
measurable selection theorem \citep[Theorem 18.26]{aliprantis2006infinite},
applied to the completion of $F$, gives a measurable selector of $\Gamma$.
Taking a Borel version of this selector, we obtain a Borel measurable function
$y$ satisfying $y(\theta)\in C(a^*(\theta),D)$ and
\[
  v(y(\theta),\theta)
  <g_{\ell(\theta)}(\theta)+\frac{\varepsilon}{2}
  <\ubar{V}_D(\theta)+\varepsilon
\]
for $F$-almost every $\theta$, as desired.
\end{proof}

\begin{proof}[\textbf{Proof of Proposition \ref{prop:V_I=V_U}}]

We postpone the proof until after establishing
Lemma~\ref{lem: admissible_segment}.

\emph{(Equivalence)} We first establish equivalence by showing that, for any
delegation set $D$,
\begin{equation}
  \label{eq:equivalence_stronger}
  \inf_{u\in\mathscr{U}}
  \mathbb{E}_F[v(\tilde{a}(\theta;u,D),\theta)]
  =\mathbb{E}_F[\ubar{V}_D(\theta)].
\end{equation}
For this, we show that the left hand side is no higher than the right hand
side; the other direction is obvious by definition.

Consider arbitrary $\varepsilon>0$ and take the measurable functions $a^*$ and
$y$ from Lemma \ref{lem:near_worst_pair}. Applying Lemma
\ref{lem:visible_approx} to $D$, $a^*$, and $y$, we obtain a sequence
$\{u^k\}_{k\geq 1} \subset\mathscr U_{A^*}\cap\mathscr U_{gq} \subseteq\mathscr
U$ such that, for every $\theta$ and every $\delta>0$, $\argmax_{a\in
D}u^k(a,\theta) \subset B(y(\theta),\delta)$
for all sufficiently large $k$. Define
\[
  \hat v^k(\theta)\equiv
  \max_{a\in\argmax_{a'\in D}u^k(a',\theta)}v(a,\theta).
\]
By the measurable maximum theorem, $\hat v^k$ is measurable.
Since all constrained best responses converge to $y(\theta)$
and $v$ is continuous, $\hat v^k(\theta)\longrightarrow v(y(\theta),\theta)$
  for every $\theta$.
Boundedness of $v$, dominated convergence, and
(\ref{eq:near_worst_pair}) give
\[
  \inf_{u\in\mathscr U}
    \mathbb E_F[v(\tilde a(\theta;u,D),\theta)]
  \leq\lim_{k\to\infty}\mathbb E_F[\hat v^k(\theta)]
  =\mathbb E_F[v(y(\theta),\theta)]
  \leq\mathbb E_F[\ubar V_D(\theta)]+\varepsilon.
\]
Since $\varepsilon$ is arbitrary, we know the desired inequality and hence
(\ref{eq:equivalence_stronger}) holds.

\emph{(Existence)} We establish existence from the state-by-state formulation.
Since $A$ is compact, the space $\mathcal C$ of nonempty compact subsets of
$A$, endowed with the Hausdorff metric, is compact. It therefore suffices to
show that $D\mapsto\mathbb E_F[\ubar V_D(\theta)]$ is upper semicontinuous.

Suppose $D^k\to D$ in the Hausdorff metric and fix $\theta$.  For any $x\in
A^*(\theta)$ and $a\in C(x,D)$, the second property of Lemma \ref{lem:
Visible_continuous} gives $a^k\in C(x,D^k)$ with $a^k\to a$. By Lemma \ref{lem:
admissible_segment},
\[
  \limsup_{k\to\infty}\ubar V_{D^k}(\theta)
  \leq\lim_{k\to\infty}v(a^k,\theta)
  =v(a,\theta).
\]
Taking the infimum over $x\in A^*(\theta)$ and
$a\in C(x,D)$ gives $\limsup_{k\to\infty}\ubar V_{D^k}(\theta)
  \leq\ubar V_D(\theta)$.
By Lemma \ref{lem:near_worst_pair}, these payoff functions are
measurable in $\theta$; they are also uniformly bounded because
$v$ is continuous on the compact space $A\times\Theta$.
Fatou's lemma therefore gives
\[
  \limsup_{k\to\infty}\mathbb E_F[\ubar V_{D^k}(\theta)]
  \leq\mathbb E_F\left[\limsup_{k\to\infty}
  \ubar V_{D^k}(\theta)\right]
  \leq\mathbb E_F[\ubar V_D(\theta)].
\]
Thus the state-by-state formulation admits an optimal delegation set.
\end{proof}

The preceding arguments also show that our results do not depend
on how the agent breaks ties. Indeed, Lemma
\ref{lem:visible_approx} ensures that all constrained best
responses can be made arbitrarily close to any visible action,
while the equivalence proof above establishes the required bound
even under principal-favorable tie-breaking.

\begin{proof}[\textbf{Proof of Lemma \ref{lem: coC}}]
If $x\in D$, we have $x \in \mathrm{co} D$. Hence, $C(x,{\mathrm{co}D}) = \{x\}
=C(x,{D})$. Now,
suppose $x\notin D$ and consider any $a\in C(x,{\mathrm{co}D})$.
Since $a \in \mathrm{co} D$, we can write $a=\sum_{k=1}^{K}\eta^{k}a^{k}$ for some $a^{1},\ldots,a^{K}\in D$
and $\eta^{1},\ldots,\eta^{K}>0$ with $\sum_{k}\eta^{k}=1$. For
each $k$, let $\tilde{a}^{k}\equiv\tau^{k}x+(1-\tau^{k})a^{k}$ where
$\tau^{k}\equiv\max\{\tau\in[0,1]:~\tau x+(1-\tau)a^{k}\in D\}<1$.
By construction, $\tilde{a}^{k}\in C(x,{D})$ for all $k$. Rearranging gives 
\begin{equation}
\lambda x + (1 - \lambda) a = \sum_k \zeta^k \tilde{a}^{k},\label{eq:convexcomb}
\end{equation}
where 
\[
  \lambda = \frac{\sum_{k}
\frac{\eta^{k} \tau^{k}}{1 - \tau^{k}}}{1+\sum_{k}
\frac{\eta^{k} \tau^{k}}{1 - \tau^{k}}} \in [0, 1] \qquad \text{and} \qquad
\zeta^k = \frac{\frac{\eta^{k}}{1 - \tau^{k}}}{1 + \sum_{\tilde{k}}
\frac{\eta^{\tilde{k}}\tau^{\tilde{k}}}{1 - \tau^{\tilde{k}}}}, \,\,\forall k.
\]
Since $\sum_k \eta^k = 1$, we know
\[
  \sum_{k} \zeta^k = \frac{1}{1 + \sum_{\tilde{k}} \frac{\eta^{\tilde{k}}
  \tau^{\tilde{k}}}{1 - \tau^{\tilde{k}}}} \sum_k \frac{\eta^k}{1 - \tau^k} =
  \frac{1}{\sum_{\tilde{k}} \left(\eta^{\tilde{k}} + \frac{\eta^{\tilde{k}}
  \tau^{\tilde{k}}}{1 - \tau^{\tilde{k}}}\right)} \sum_{k} \left( \eta^k
    + \frac{\eta^k \tau^k}{1 - \tau^k} \right)
      = 1.
\]
Hence, (\ref{eq:convexcomb}) implies that $\lambda x + (1 - \lambda) a \in
\mathrm{co} C(x, D)$.
If $x\in\mathrm{co}D$, we know $a=x$. Then, $a =
\lambda x + (1 - \lambda) a
\in \mathrm{co} C(x, D)$, as desired.
If $x\notin\mathrm{co}D$, then $\lambda x + (1 -
\lambda) a \in \mathrm{co} C(x, D) \subset \mathrm{co} D$ implies
$\lambda = 0$; otherwise $a \notin
C(x, \mathrm{co} D)$. But $\lambda = 0$ requires $\tau^k = 0$ for all $k$.
Therefore, (\ref{eq:convexcomb}) reduces to $a = \sum_k \eta^k \tilde{a}^k \in
\mathrm{co}C(x, D)$, as desired.
%
\end{proof}

\begin{proof}[\textbf{Proof of Theorem \ref{theorem:convex}}]
  For any $\theta$ and $x \in A^*(\theta)$, we have
  \[
   \inf_{a\in C(x,\mathrm{co}D)}v(a,\theta)
   \geq\inf_{a\in\mathrm{co}C(x,D)}v(a,\theta)
   =\inf_{a\in C(x,D)}v(a,\theta).
  \]
  where the inequality follows from $C(a^*(\theta), \mathrm{co} D) \subset
  \mathrm{co} C(a^*(\theta), D)$ by Lemma \ref{lem: coC}, and the equality
  follows from quasiconcavity of $v(\,\cdot\,, \theta)$. Taking the infimum over
  $x\in A^*(\theta)$ gives
  \[
   \inf_{x \in A^*(\theta)} \inf_{a\in C(x,\mathrm{co}D)}v(a,\theta)
   \geq \inf_{x \in A^*(\theta)} \inf_{a\in C(x,D)}v(a,\theta).
  \]
  By Lemma \ref{lem: admissible_segment} and continuity of $v$, the left hand
  side is $\ubar{V}_{\mathrm{co} D}(\theta)$, while the right hand side is
  $\ubar{V}_{D}(\theta)$, proving the desired result.
\end{proof}

We now proceed to the proof of Proposition \ref{prop:mustconvex}, which is
based on Proposition \ref{prop:fulldimension}. 

\begin{proof}[\textbf{Proof of Proposition \ref{prop:mustconvex}}]

Consider an optimal delegation set $D$. We first show that either
$\mathrm{dim}D=0$ or $\mathrm{dim}D=n$. This is immediate if $n=1$. If
$n\geq2$, condition (\ref{eq:full_dimension_condition}) holds:
every affine subspace $L$ with $\mathrm{dim}L<n$ has zero Lebesgue measure,
so $F(\{\theta:A^*(\theta)\subseteq L\})=\mathbb{P}(a^*(\theta)\in L)=0$
because $a^*(\theta)$ has a density. Hence, by Proposition
\ref{prop:fulldimension}, $D$ cannot satisfy $0<\mathrm{dim}D<n$. If
$\mathrm{dim}D=0$, $D$ is a singleton, which is convex. Suppose
$\mathrm{dim}D=n$. We proceed to show that if $D$ is not convex,
$\mathrm{co}D$ strictly outperforms $D$, which will contradict the
optimality of $D$.

Pick any $x\in\mathrm{int}(\mathrm{co}D)\setminus D$. Such $x$ exists.
Indeed, since $D$ is not convex, there is $y\in\mathrm{co}D\setminus D$, and
since $\mathrm{dim}(\mathrm{co}D)=\mathrm{dim}D=n$, there is
$z\in\mathrm{int}(\mathrm{co}D)$. By convexity, every point of $(y,z]$
belongs to $\mathrm{int}(\mathrm{co}D)$, and the points of $(y,z]$ close
enough to $y$ belong to the open set $D^{c}$. Since $x\notin D$ and $D$ is
closed, there exists an open set $O\subset\mathbb{R}^{n}$ such that
$x\in O\subset D^{c}$. Since $x\in\mathrm{int}(\mathrm{co}D)$, there exists
an open set $O'\subset\mathbb{R}^{n}$ such that $x\in O'\subset\mathrm{co}D$.
Therefore, $O\cap O'$ is a nonempty open set with
$O\cap O'\subset\mathrm{co}D\setminus D\subset A$. Define
$\Theta'=a^{*-1}(O\cap O')$. Because $O\cap O'$ has positive Lebesgue
measure and $a^{*}(\theta)$ has a density that is positive almost everywhere
on $A$, $\Theta'$ has positive probability. For any $\theta'\in\Theta'$,
$a^*(\theta')\in\mathrm{co}D$ implies
$\{a^*(\theta')\}=\mathrm{cl}(C(a^*(\theta'),\mathrm{co}D))\subset
\mathrm{cl}(\mathrm{co}C(a^*(\theta'),D))=\mathrm{co}(\mathrm{cl}(
C(a^*(\theta'),D)))=\mathrm{co}(\mathrm{cl}A_D(\theta'))$, while
$a^*(\theta')\notin D$ implies $a^*(\theta')\notin\mathrm{cl}A_D(\theta')$
since $\mathrm{cl}A_D(\theta')\subset D$. By strict
quasiconcavity,\footnote{Since $a^*(\theta')\in\mathrm{co}(\mathrm{cl}
A_D(\theta'))\setminus\mathrm{cl}A_D(\theta')$, we can write
$a^*(\theta')=\eta c+(1-\eta)w$ with $\eta\in(0,1)$,
$c\in\mathrm{cl}A_D(\theta')$, and
$w\in\mathrm{co}(\mathrm{cl}A_D(\theta'))\setminus\{c\}$. Strict
quasiconcavity gives $v(a^*(\theta'),\theta')>\min\{v(c,\theta'),
v(w,\theta')\}$, and quasiconcavity gives
$v(w,\theta')\geq\min_{a\in\mathrm{cl}A_D(\theta')}v(a,\theta')$. By
continuity, this minimum equals $\inf_{a\in A_D(\theta')}v(a,\theta')$.} we
have
$\ubar{V}_{\mathrm{co}D}(\theta')=v(a^{*}(\theta'),\theta')>\inf_{a\in
A_{D}(\theta')}v(a,\theta')=\ubar{V}_{D}(\theta')$, for all
$\theta'\in\Theta'$. By Theorem \ref{theorem:convex},
$\ubar{V}_{\mathrm{co}D}(\theta')\geq\ubar{V}_{D}(\theta')$ for all
$\theta'\notin\Theta'$. Therefore, we have
$\mathbb{E}\ubar{V}_{\mathrm{co}D}>\mathbb{E}\ubar{V}_{D}$, contradicting
the optimality of $D$.
\end{proof}

\begin{proof}[\textbf{Proof of Proposition \ref{prop:interval-reduction}}]
Fix an interval $D=[a_{0},a_{1}]\subseteq A$ and a state $\theta$. We first
show that $A_{D}(\theta)=\pi_{D}(A^{*}(\theta))$.

Take any $u\in\mathscr{U}$. By (\ref{eq:uncertainty}),
$u\in\mathscr{U}_{A^{*}}\cap\mathscr{U}_{ss}$. Its preferred action
$a^{*}(\theta)$ belongs to $A^{*}(\theta)$, and strict star-shapedness implies
that $u(\,\cdot\,,\theta)$ is strictly increasing on $\{a\in A:a\leq
a^{*}(\theta)\}$ and strictly decreasing on $\{a\in A:a\geq a^{*}(\theta)\}$.
Hence, the agent's unique choice from $D$ is $\pi_{D}(a^{*}(\theta))$, and
$A_{D}(\theta)\subseteq\pi_{D}(A^{*}(\theta))$.

Conversely, take any $x\in A^{*}(\theta)$. Because $A^{*}$ is closed-valued and
weakly measurable, it admits a measurable selector by the
Kuratowski--Ryll-Nardzewski selection theorem
\citep[see][Chapter~18]{aliprantis2006infinite}. Redefining this selector at
$\theta$ to equal $x$ yields a measurable selector $s$ of $A^{*}$ with
$s(\theta)=x$. The payoff function $u(a,\theta^{\prime})=-(a-s(\theta^{\prime}))^{2}$
belongs to $\mathscr{U}_{A^{*}}\cap\mathscr{U}_{gq}\subseteq\mathscr{U}$, and
an agent with this payoff chooses $\pi_{D}(x)$ from $D$ in state $\theta$.
Therefore, $A_{D}(\theta)=\pi_{D}(A^{*}(\theta))$.

Since $A^{*}(\theta)$ is compact and $\pi_{D}$ is continuous and
non-decreasing, $\pi_{D}(A^{*}(\theta))$ is a compact set whose smallest and
largest elements are $\pi_{D}(\underline{a}^{*}(\theta))$ and
$\pi_{D}(\overline{a}^{*}(\theta))$. Every other element lies between these
two actions, so quasiconcavity of $v(\,\cdot\,,\theta)$ implies that, for every
$a\in A_{D}(\theta)$,
\[
  v(a,\theta)\geq
  \min\bigl\{
  v(\pi_{D}(\underline{a}^{*}(\theta)),\theta),\,
  v(\pi_{D}(\overline{a}^{*}(\theta)),\theta)
  \bigr\}.
\]
Both extreme actions belong to $A_{D}(\theta)$, so (\ref{eq: V_D}) yields
(\ref{eq:interval-worst-case}). The expression for $V^{I}$ then follows from
(\ref{eq:V_Isimplified}), because Theorem~\ref{theorem:convex} allows us to
restrict the supremum to convex delegation sets, which are compact intervals
when $A\subset\mathbb{R}$.
\end{proof}

 \begin{proof}[\textbf{Proof of Proposition \ref{prop:tight-ally}}]
 (i) Continuity of $a_{P}(\theta)$ and compactness of $\Theta$ imply
 that $A_{P}$ is a compact interval, say $A_{P}=[\underline{a}_{P},\overline{a}_{P}]$.
 Fix an optimal interval $D$, whose existence is guaranteed by Theorem \ref{theorem:convex}, and suppose that is not tight, so $(A_P)^c\cap D \neq\emptyset$. We show that switching to $\tilde{D}\equiv \{a\in A:a=\pi_{A_P}(a^\prime),a^\prime\in D\}\subseteq A_P$ by projecting $D$ onto the set of principal's preferred actions always weakly 
 improves the principal's max--min payoff. 
 
Suppose first that $D\cap \{a\in A:a> \overline{a}_{P}\}$ is nonempty, and for every $a'\in D\cap \{a\in A:a> \overline{a}_{P}\}$ let $\theta(a')$ be the set of states for which $a'\in C(a^{*}(\theta),D)$. As $a'$ is projected onto $\overline{a}_{P}$ in $\tilde{D}$, then for every $\theta \in \theta(a')$, 
\begin{equation}
C(a^{*}(\theta),\tilde{D}) \subseteq (C(a^{*}(\theta),D)\backslash \{a\in A:a> \overline{a}_{P}\})\cup\{\overline{a}_{P}\}.\label{visible_set_projection}
\end{equation}

This follows from the projection replacing all actions in $D\cap \{a\in A:a> \overline{a}_{P}\}$ with $\overline{a}_{P}$. Since $v(\cdot,\theta)$ is quasiconcave and $a_{P}(\theta)\leq\overline{a}_{P}$
 then $v(\overline{a}_{P},\theta)\geq\sup_{a\in D\cap \{a\in A:a> \overline{a}_{P}\}}v(a',\theta))\}$ and \eqref{visible_set_projection} imply that $\ubar{V}_{\tilde{D}}(\theta)\geq\ubar{V}_{D^ {}}(\theta)$ for each $\theta \in \theta(a')$.
 A similar argument applies to $D\cap \{a< \underline{a}_{P}\}$. We therefore obtain
 a weak improvement when switching to $\tilde{D}$, so there is always an optimal delegation set that is tight.

 (ii) Theorem \ref{theorem:convex} implies that there is always an optimal delegation set that is an interval. The agent's choices when restricted
 to intervals are the same as the Bayesian case when his preferences
 are known, therefore any optimal delegation set in the Bayesian case is also max min optimal. Theorem 3 in \cite{Holmstrom1984} shows that the ally principle
 holds when delegation sets are restricted to intervals. 
 \end{proof}

\begin{proof}[\textbf{Proof of Proposition \ref{prop:fulldimension}}]
Fix a delegation set $D$ with $0<\mathrm{dim}D<n$.
By (\ref{eq:full_dimension_condition}),
$A^*(\theta)\not\subseteq\mathrm{aff}D$ for almost every
$\theta$. For any such state, pick
$x\in A^*(\theta)\setminus\mathrm{aff}D$.
We first observe that $C(x,D)=D$. Indeed, if some $a\in D$
were not visible from $x$, there would exist
$a'\in[x,a)\cap D$, implying
$x\in\mathrm{aff}\{a,a'\}\subseteq\mathrm{aff}D$, a
contradiction.

By Lemma \ref{lem: admissible_segment},
$\mathrm{cl}(A_D(\theta))=D$ for almost every $\theta$.
Pick two distinct actions $a',a''\in D$ and let
$\hat a=(a'+a'')/2\in A$. Continuity and strict
quasiconcavity of $v(\,\cdot\,,\theta)$ imply that
\[
\ubar{V}_D(\theta) =\min_{a\in D}v(a,\theta)
\leq\min\{v(a',\theta),v(a'',\theta)\} <v(\hat a,\theta) =\ubar{V}_{\{\hat
a\}}(\theta)
\]
for almost every $\theta$. Taking expectations proves that
the singleton $\{\hat a\}$ strictly outperforms $D$.
\end{proof}

\begin{proof}[\textbf{Proof of Lemma \ref{lem:Ball-Bayesian}}]
 The Online Appendix gives the proof of this benchmark result as it does not relate directly to our robust design.
\end{proof}

\begin{proof}[\textbf{Proof of Proposition \ref{prop:Ball-Robust}}]


We provide an informal explanation here, and leave the formal proof in the
Online Appendix. To simplify the exposition,
consider the loss function $g(z)=-z$ so that the principal only cares
about the distance between the chosen action and her preferred
one. Suppose also that $\delta = 0$ so that the principal knows the agent's
most preferred action, and that the state is uniformly distributed.

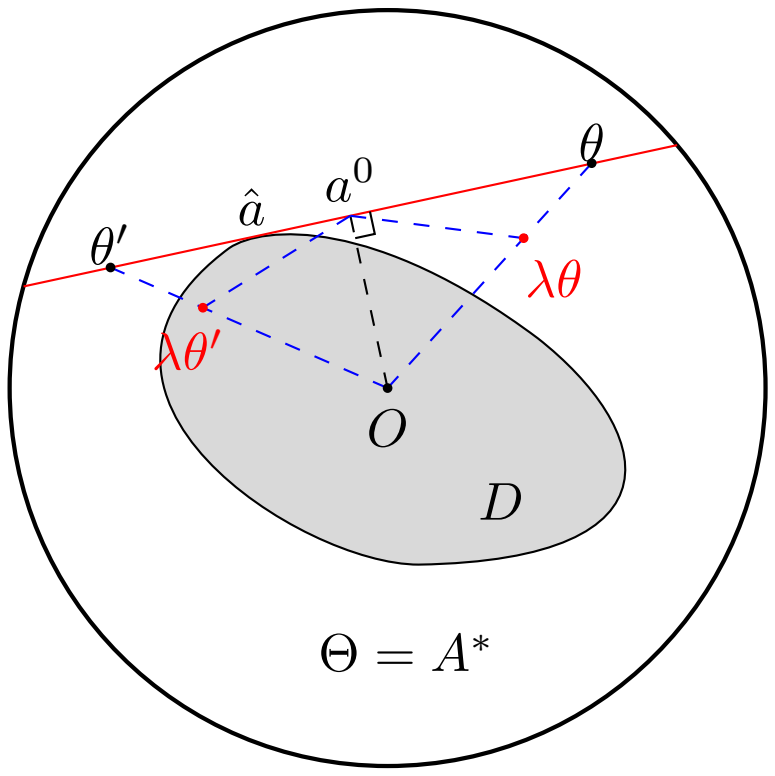
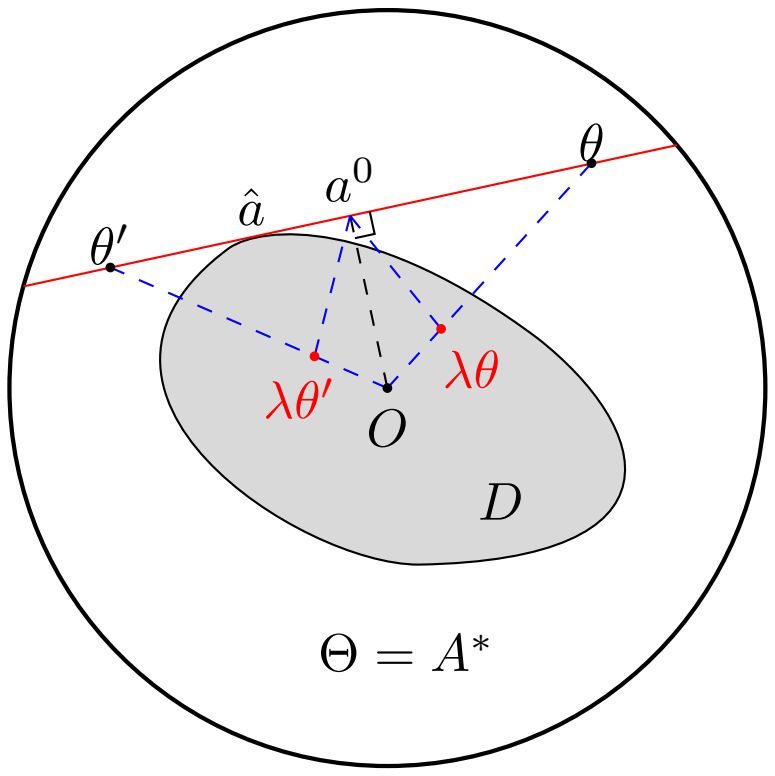
\begin{figure}[htpb]
\centering \begin{subfigure}[b]{.45\textwidth} \centering
  \begin{tikzpicture}[every node/.style={font=\footnotesize}, scale = 2.5]
    \draw[thick] (0, 0) circle (1);
    \draw[fill=gray!30, rotate=-15] (-.5, .25) .. controls + (-0.4, -0.5) and +
      (-.3, -.08) .. (.2, -.43) ..  controls + (.7, .2) and + (.35, -.15) ..
      (.35, .23) ..  controls + (-.5, .2) and + (.07, .08) .. (-.5, .25) --
      cycle;
    \node at (.3, -.3) {$D$};
    \draw[red] ({cos(40)}, {sin(40)}) -- ({cos(164.4)}, {sin(164.4)})
      node[midway, above, yshift=-.05cm, black] {$a^0$};
    \node at (-.36, .48) {$\hat{a}$};
    \draw[dashed] (0, 0) -- ({(cos(40) + cos(164.4)) / 2}, {(sin(40) +
      sin(164.4)) / 2});
    \draw ({0.87 * (cos(40) + cos(164.4)) / 2}, {0.87 * (sin(40) + sin(164.4)) /
      2}) -- ({0.87 * (cos(40) + cos(164.4)) / 2 + 0.03 * (cos(40) -
      cos(164.4))}, {0.87 * (sin(40) + sin(164.4)) / 2 + 0.03 * (sin(40) -
      sin(164.4))}) -- ({0.87 * (cos(40) + cos(164.4)) / 2 + 0.03 * (cos(40) -
      cos(164.4)) + 0.13 * (cos(40) + cos(164.4)) / 2}, {0.87 * (sin(40) +
        sin(164.4)) / 2 + 0.03 * (sin(40) - sin(164.4)) + 0.13 * (sin(40) +
      sin(164.4)) / 2});
    \draw[blue, dashed] (0, 0) -- (0.54, 0.595);
    \node at (.54, .65) {$\theta$};
    \draw[blue, dashed] (0, 0) -- (-0.733, 0.319);
    \node at (-.735, .38) {$\theta'$};
    \draw[fill] (.54, .595) circle (.01);
    \draw[fill] (-0.733, 0.319) circle (.01);
    \draw[fill] (0, 0) circle (.01) node[below] {$O$};
    \draw[blue, dashed] ({(cos(40) + cos(164.4)) / 2}, {(sin(40) + sin(164.4))
      / 2}) -- (0.54 / 1.5, 0.595 / 1.5);
    \draw[red, fill] (0.54 / 1.5, 0.595 / 1.5) circle (.01) node[below,
      xshift=.2cm] {$\lambda \theta$};
    \draw[blue, dashed] ({(cos(40) + cos(164.4)) / 2}, {(sin(40) + sin(164.4))
      / 2}) -- (-.733 / 1.5, 0.319 / 1.5);
    \draw[red, fill] (-.733 / 1.5, 0.319 / 1.5) circle (.01) node[below,
      xshift=-.1cm] {$\lambda \theta'$};
    \node at (0.05, -.7) {$\Theta = A^*$};
  \end{tikzpicture} \caption{$\frac{1}{2}<\lambda<1$.}
\label{fig:prop->1/2<1} \end{subfigure} \hfill{}
\begin{subfigure}[b]{.45\textwidth} \centering \begin{tikzpicture}[every
  node/.style={font=\footnotesize}, scale = 2.5]
    \draw[thick] (0, 0) circle (1);
    \draw[fill=gray!30, rotate=-15] (-.5, .25) .. controls + (-0.4, -0.5) and +
      (-.3, -.08) .. (.2, -.43) ..  controls + (.7, .2) and + (.35, -.15) ..
      (.35, .23) ..  controls + (-.5, .2) and + (.07, .08) .. (-.5, .25) --
      cycle;
    \node at (.3, -.3) {$D$};
    \draw[red] ({cos(40)}, {sin(40)}) -- ({cos(164.4)}, {sin(164.4)})
      node[midway, above, yshift=-.05cm, black] {$a^0$};
    \node at (-.36, .48) {$\hat{a}$};
    \draw[dashed] (0, 0) -- ({(cos(40) + cos(164.4)) / 2}, {(sin(40) +
      sin(164.4)) / 2});
    \draw ({0.87 * (cos(40) + cos(164.4)) / 2}, {0.87 * (sin(40) + sin(164.4)) /
      2}) -- ({0.87 * (cos(40) + cos(164.4)) / 2 + 0.03 * (cos(40) -
      cos(164.4))}, {0.87 * (sin(40) + sin(164.4)) / 2 + 0.03 * (sin(40) -
      sin(164.4))}) -- ({0.87 * (cos(40) + cos(164.4)) / 2 + 0.03 * (cos(40) -
      cos(164.4)) + 0.13 * (cos(40) + cos(164.4)) / 2}, {0.87 * (sin(40) +
        sin(164.4)) / 2 + 0.03 * (sin(40) - sin(164.4)) + 0.13 * (sin(40) +
      sin(164.4)) / 2});
    \draw[blue, dashed] (0, 0) -- (0.54, 0.595);
    \node at (.54, .65) {$\theta$};
    \draw[blue, dashed] (0, 0) -- (-0.733, 0.319);
    \draw[fill] (.54, .595) circle (.01);
    \draw[fill] (-0.733, 0.319) circle (.01);
    \node at (-.735, .38) {$\theta'$};
    \draw[fill] (0, 0) circle (.01) node[below] {$O$};
    \draw[blue, dashed] ({(cos(40) + cos(164.4)) / 2}, {(sin(40) + sin(164.4))
      / 2}) -- (0.54 / 3.8, 0.595 / 3.8);
    \draw[red, fill] (0.54 / 3.8, 0.595 / 3.8) circle (.01) node[below,
      xshift=.2cm] {$\lambda \theta$};
    \draw[blue, dashed] ({(cos(40) + cos(164.4)) / 2}, {(sin(40) + sin(164.4))
      / 2}) -- (-.733 / 3.8, 0.319 / 3.8);
    \draw[red, fill] (-.733 / 3.8, 0.319 / 3.8) circle (.01) node[below,
      xshift=-.1cm] {$\lambda \theta'$};
    \node at (0.05, -.7) {$\Theta = A^*$};
  \end{tikzpicture} \caption{$\lambda<\frac{1}{2}.$}
\label{fig:prop-<<1/2} \end{subfigure} 
 \caption{Optimality of $D^* = A^*$ for $\lambda > \frac{1}{2}$ and $D^* = \{0\}$
 for $\lambda < \frac{1}{2}$}
\label{fig:propotion} 
\end{figure}

Starting with the case that $\lambda>\frac{1}{2}$, consider an arbitrary
delegation set $D$. We will show that $D^{*}=\Theta$ provides
a strict improvement to the principal's worst average payoff with
the help of Figure \ref{fig:prop->1/2<1}. 

It is clear that if $\theta \in D$
then $\ubar{V}_D(\theta) =\ubar{V}_{D^*}(\theta)$, as the agent's choices are the same. For the case that
$\theta\notin D$, we will compare the overall performance
of $D$ and $D^{*}$ by restricting attention to their performance
over specific chords of the unit circle. To be precise, draw a tangent
line to $D$ at point $\hat{a}$. The portion of this
line inside $\Theta$ forms a chord of the unit circle --this
is the red line in Figure \ref{fig:prop->1/2<1}. Let $a^{0}$ be
the midpoint of this chord and consider any pair of states, $\theta$
and $\theta'$, which are symmetric with respect to $a^{0}$. Since
both $\hat{a}\in A_{D}(\theta)$ and $\hat{a}\in A_{D}(\theta')$,
the principal's worst-case ex post payoff at each of these two
states is bounded above by the payoff when the agent chooses $\hat{a}$.
Hence, we obtain an upper bound on the worst payoff at these two states
\begin{equation}
\ubar{V}_{D}(\theta)+\ubar{V}_{D}(\theta')\leq-
\|\hat{a}-\lambda\theta\|-\|\hat{a}-\lambda\theta'\|\leq-\|a^{0}-\lambda\theta\|-\|a^{0}-\lambda\theta'\|.\label{eq:propotion_upperbound}
\end{equation}
Since $\lambda>\frac{1}{2}$, elementary geometry implies that
$\|a^{0}-\lambda\tilde{\theta}\|>\|\theta-\lambda\tilde{\theta}\|$
for $\tilde{\theta}\in\{\theta,\theta'\}$ -- See Figure \ref{fig:prop->1/2<1}.
Combining these inequalities with (\ref{eq:propotion_upperbound}),
we have 
\[
\ubar{V}_{D}(\theta)+\ubar{V}_{D}(\theta')<-\|\theta-\lambda\theta\|-\|\theta'-\lambda\theta'\|=\ubar{V}_{D^{*}}(\theta)+\ubar{V}_{D^{*}}(\theta').
\]
Since this inequality holds for every symmetric pair of states on
this chord, summing these inequalities over all such pairs shows that
$D^{*}$ gives the principal a higher total payoff than $D$ on this
entire chord. Then, as this chord rotates along the boundary of $D$,
it sweeps across the entire region $\Theta\setminus D$.\footnote{Recall that the candidate optimal set $D$ must be convex.} Since $D^{*}$
outperforms $D$ chord-wise, this implies that $D^{*}$ gives the
principal a higher total payoff over $\Theta\setminus D$.

A similar argument establishes $D^{*}=\{0\}$ when $\lambda<1/2$.
In particular, if $\theta\in D$ then the principal's payoff under $D$ is
$-\|\theta-\lambda\theta\|=-(1-\lambda)\|\theta\|$, while it is
$-\|0-\lambda\theta\|=-\lambda\|\theta\|>-(1-\lambda)\|\theta\|$ under $D^{*}=\{0\}.$
If $\theta\notin D$, we can draw the same tangent chord as in our discussion of
$\lambda>1/2$ and consider a pair of states, $\theta$ and $\theta'$ symmetric
with respect to $a^0$---see Figure \ref{fig:prop-<<1/2}. Then, the same argument
implies that (\ref{eq:propotion_upperbound}) still holds. Since $\lambda
< \frac{1}{2} $, elementary geometry implies that
$\|a^{0}-\lambda\tilde{\theta}\|>\|0-\lambda\tilde{\theta}\|$ for
$\tilde{\theta}\in\{\theta,\theta'\}$. Therefore, we have 
\[
\ubar{V}_{D}(\theta)+\ubar{V}_{D}(\theta')<-\|0-\lambda\theta\|-\|0-\lambda\theta'\|=\ubar{V}_{D^*}(\theta)+\ubar{V}_{D^*}(\theta').
\]
Similarly as above, this inequality implies that $D^*$ outperforms $D$
chord-wise and rotating this chord along the boundary of $D$ implies that $D^*$
gives the principal a higher total payoff over $\Theta \setminus D$.
\end{proof}

\begin{proof}[\textbf{Proof of Proposition \ref{prop:Aligned-Misaligned}}]
Fix any delegation set $D\subseteq A$, and let
$D_{1}\equiv\{a_{1}:(a_{1},a_{2})\in D\text{ for some }a_{2}\}$ denote its
projection onto the conflicting dimensions, a compact set. Under full
delegation the agent chooses his preferred action, so that
$\ubar{V}_{A}(\theta)=\min_{x\in A^{*}(\theta)}v(x,\theta)$. Let
\[
  E_{1}(D)\equiv\{\theta_{1}\in\Theta_{1}:A_{1}^{*}(\theta_{1})\not\subseteq D_{1}\}
\]
be the set of conflicting states in which some possible preferred action lies
outside $D_{1}$. 
 
\paragraph{Step 1.}
\emph{(a) If $\theta_{1}\notin E_{1}(D)$, then
$\ubar{V}_{D}(\theta)\leq\ubar{V}_{A}(\theta)$ for every $\theta_{2}$.} Take any
$x=(x_{1},\theta_{2})\in A^{*}(\theta)$. If $x\in D$, then
$x\in A_{D}(\theta)$. Otherwise, since $x_{1}\in D_{1}$, there is $k\in D$
with $k_{1}=x_{1}$. Let $z$ be the point of $D$ on the segment $[x,k]$ that is
closest to $x$, which exists because $D$ is compact. Then
$[x,z]\cap D=\{z\}$, so that $z\in C(x,D)\subseteq\mathrm{cl}(A_{D}(\theta))$
by Lemma~\ref{lem: admissible_segment}. Moreover, $z=(x_{1},z_{2})$, so
(\ref{eq:bounds-loss-n1}) with $a_{2}^{P}(\theta)=\theta_{2}$ gives
$v(z,\theta)\leq v(x,\theta)$. In either case, $\ubar{V}_{D}(\theta)\leq v(x,\theta)$, and minimizing over
$x\in A^{*}(\theta)$ yields $\ubar{V}_{D}(\theta)\leq\ubar{V}_{A}(\theta)$.
 
\emph{(b) If $\theta_{1}\in E_{1}(D)$, then there is
$\tilde{\theta}_{2}\in\Theta_{2}$, which depends on $\theta_{1}$ but not on
$\theta_{2}$, such that}
\begin{equation}
  \label{eq:cube-outside}
  \ubar{V}_{A}(\theta)-\ubar{V}_{D}(\theta)
  \geq\ubar{\kappa}\Vert\tilde{\theta}_{2}-\theta_{2}\Vert_{q}^{q}-\bar{\kappa}n_{1}b^{q}
  \qquad\text{for every }\theta_{2}.
\end{equation}
Pick $x_{1}\in A_{1}^{*}(\theta_{1})\setminus D_{1}$, let $p_{1}$ be a point of
$D_{1}$ closest to $x_{1}$, and pick $\tilde{\theta}_{2}$ such that
$\tilde{\theta}\equiv(p_{1},\tilde{\theta}_{2})\in D$. Fix $\theta_{2}$, and
let $x\equiv(x_{1},\theta_{2})\in A^{*}(\theta)$. For every
$\lambda\in(0,1]$, the conflicting coordinates of
$\lambda x+(1-\lambda)\tilde{\theta}$ equal $p_{1}+\lambda(x_{1}-p_{1})$,
which is strictly closer to $x_{1}$ than $p_{1}$ and hence does not belong to
$D_{1}$. Thus, $[x,\tilde{\theta}]\cap D=\{\tilde{\theta}\}$, so that
$\tilde{\theta}\in C(x,D)\subseteq\mathrm{cl}(A_{D}(\theta))$ by
Lemma~\ref{lem: admissible_segment}. Using (\ref{eq:bounds-loss-n1}) and the
optimality of $a^{P}(\theta)$,
\[
  \ubar{V}_{D}(\theta)\leq v(\tilde{\theta},\theta)
  \leq v(p_{1},\theta_{2},\theta)-\ubar{\kappa}\Vert\theta_{2}-\tilde{\theta}_{2}\Vert_{q}^{q}
  \leq v(a^{P}(\theta),\theta)-\ubar{\kappa}\Vert\theta_{2}-\tilde{\theta}_{2}\Vert_{q}^{q}.
\]
Moreover, for every $x^{\prime}=(x_{1}^{\prime},\theta_{2})\in A^{*}(\theta)$,
(\ref{eq:bounds-loss-n2}) with $a_{2}=\theta_{2}=a_{2}^{P}(\theta)$ and
(\ref{eq:max-bias}) give
\[
  v(x^{\prime},\theta)\geq v(a^{P}(\theta),\theta)-\bar{\kappa}\Vert x_{1}^{\prime}-a_{1}^{P}(\theta)\Vert_{q}^{q}
  \geq v(a^{P}(\theta),\theta)-\bar{\kappa}n_{1}b^{q},
\]
so that $\ubar{V}_{A}(\theta)\geq v(a^{P}(\theta),\theta)-\bar{\kappa}n_{1}b^{q}$.
Combining the two displays yields (\ref{eq:cube-outside}).
 
\paragraph{Step 2.}
Let $F_{1}$ be the marginal distribution of $\theta_{1}$. By the independence
of $\theta_{1}$ and $\theta_{2}$,
\[
  \mathbb{E}[\ubar{V}_{A}(\theta)]-\mathbb{E}[\ubar{V}_{D}(\theta)]
  =\int_{\Theta_{1}}\left(\int_{\Theta_{2}}\left[\ubar{V}_{A}(\theta)-\ubar{V}_{D}(\theta)\right]f_{2}(\theta_{2})\,\mathrm{d}\theta_{2}\right)\mathrm{d}F_{1}(\theta_{1}).
\]
By Step 1(a), the inner integral is nonnegative for $\theta_{1}\notin E_{1}(D)$.
For $\theta_{1}\in E_{1}(D)$, Step 1(b) and $f_{2}\geq\gamma$ give
\begin{align*}
  \int_{\Theta_{2}}\left[\ubar{V}_{A}(\theta)-\ubar{V}_{D}(\theta)\right]f_{2}(\theta_{2})\,\mathrm{d}\theta_{2}
  &\geq\int_{\Theta_{2}}\left[\ubar{\kappa}\Vert\tilde{\theta}_{2}-\theta_{2}\Vert_{q}^{q}-\bar{\kappa}n_{1}b^{q}\right]f_{2}(\theta_{2})\,\mathrm{d}\theta_{2}\\
  &\geq\gamma\ubar{\kappa}\sum_{i=1}^{n_{2}}\int_{0}^{1}|\tilde{\theta}_{2,i}-s|^{q}\,\mathrm{d}s-\bar{\kappa}n_{1}b^{q}\\
  &\geq\frac{\gamma\ubar{\kappa}n_{2}}{(1+q)2^{q}}-\bar{\kappa}n_{1}b^{q},
\end{align*}
where the last inequality uses
$\int_{0}^{1}|t-s|^{q}\mathrm{d}s=\frac{t^{1+q}+(1-t)^{1+q}}{1+q}\geq\frac{1}{(1+q)2^{q}}$
for every $t\in[0,1]$. As this lower bound does not depend on $\theta_{1}$,
\[
  \mathbb{E}[\ubar{V}_{A}(\theta)]-\mathbb{E}[\ubar{V}_{D}(\theta)]
  \geq\left[\frac{\gamma\ubar{\kappa}n_{2}}{(1+q)2^{q}}-\bar{\kappa}n_{1}b^{q}\right]F_{1}(E_{1}(D)).
\]
By (\ref{eq:bounds-loss}), the term in brackets is strictly positive.
 
\paragraph{Conclusion}
Step 2 shows that
$\mathbb{E}[\ubar{V}_{D}(\theta)]\leq\mathbb{E}[\ubar{V}_{A}(\theta)]$ for every
delegation set $D$, so full delegation is max--min optimal. Now let $D$ be max
min optimal. Then the inequality holds with equality, and Step 2 implies
$F_{1}(E_{1}(D))=0$.  By Step 1(a),
$\ubar{V}_{D}(\theta)\leq\ubar{V}_{A}(\theta)$ for almost every $\theta$.
Since the two expectations coincide,
$\ubar{V}_{D}(\theta)=\ubar{V}_{A}(\theta)$ for almost every $\theta$.
 
Note that $F_{1}(E_{1}(D))=0$ means $D$ almost surely does not restrict the conflicting dimensions. 
In fact, for almost every $\theta$, $D$ contains every worst-case preferred
action $\hat{x}\in\argmin_{x\in A^{*}(\theta)}v(x,\theta)$. Otherwise, since
$\theta_{1}\notin E_{1}(D)$ almost surely, the point $z$ constructed in
Step 1(a) for $x=\hat{x}$ would differ from $\hat{x}$ only in the aligned
dimensions, so that (\ref{eq:bounds-loss-n1}) would give
$\ubar{V}_{D}(\theta)\leq v(z,\theta)<v(\hat{x},\theta)=\ubar{V}_{A}(\theta)$.
Hence, we conclude that full delegation is essentially unique.
\end{proof}
 
\begin{proof}[\textbf{Proof of Proposition \ref{fully_robust_convex}}]
Fix $F^{\prime}\in\mathcal{F}$. The proof of (\ref{eq:equivalence_stronger})
in the proof of Proposition~\ref{prop:V_I=V_U} uses only
that the state is distributed according to a probability measure on
$\Theta$.\footnote{The selectors constructed in that proof can be taken to be
measurable with respect to the completion of $F^{\prime}$; modifying the
resulting payoff function on an $F^{\prime}$-null set of states yields a
measurable payoff function in $\mathscr{U}$ with the same expected payoff.}
Hence, for every delegation set $D$,
\[
  \inf_{u\in\mathscr{U}}\mathbb{E}_{F^{\prime}}[v(\tilde{a}(\theta;u,D),\theta)]
  =\mathbb{E}_{F^{\prime}}[\ubar{V}_{D}(\theta)].
\]
Interchanging the two infima in (\ref{eq:doubly-robust-design}), the
principal's payoff from $D$ is
$W(D)\equiv\inf_{F^{\prime}\in\mathcal{F}}\mathbb{E}_{F^{\prime}}[\ubar{V}_{D}(\theta)]$.
By Theorem~\ref{theorem:convex},
$\ubar{V}_{D}(\theta)\leq\ubar{V}_{\mathrm{co}D}(\theta)$ for every $\theta$,
so that
$\mathbb{E}_{F^{\prime}}[\ubar{V}_{D}(\theta)]\leq\mathbb{E}_{F^{\prime}}[\ubar{V}_{\mathrm{co}D}(\theta)]$
for every $F^{\prime}\in\mathcal{F}$, and hence $W(D)\leq W(\mathrm{co}D)$.
This proves the inequality.
 
For the second claim, note that, as in the proof of
Proposition~\ref{prop:V_I=V_U}, the mapping
$D\mapsto\mathbb{E}_{F^{\prime}}[\ubar{V}_{D}(\theta)]$ is upper
semicontinuous on $(\mathcal{C},d_{H})$ for every $F^{\prime}\in\mathcal{F}$:
the argument relies only on the state-wise upper semicontinuity of
$D\mapsto\ubar{V}_{D}(\theta)$ and on Fatou's lemma. As an infimum of upper
semicontinuous functions, $W$ is upper semicontinuous, so it attains its
maximum on the compact space $(\mathcal{C},d_{H})$ at some $D^{*}$. By the
inequality, $W(\mathrm{co}D^{*})\geq W(D^{*})$, so $\mathrm{co}D^{*}$ is a
convex solution to (\ref{eq:doubly-robust-design}).
\end{proof}

\begin{proof}[\textbf{Proof of Proposition
\ref{prop_moneyandDelegation}}]

We show that, for any mechanism with transfers $(D,t)$,
there exists a delegation set $D_0$ such that $(D_0,0)$
weakly outperforms $(D,t)$ under both the ex ante and the
state-by-state formulations. By the equivalence of the two
formulations in the benchmark model without transfers,
it follows that they have the same optimal value when
transfers are allowed, and that $(D^*,0)$ is optimal under
both formulations.

Fix any mechanism $(D,t)$ and let $D_0\equiv\argmax_{a\in D}t(a)$.
Since $D$ is compact and $t$ is continuous, $D_0$ is
nonempty and compact. For any $u\in\mathscr{U}$ and
$\varepsilon\geq0$, let $\Gamma(u,\varepsilon, \theta) \equiv\argmax_{a\in D}
[\varepsilon u(a,\theta)+t(a)]$.
Notice that, for any $u\in\mathscr{U}_{A^*}\cap\mathscr{U}_{gq}$ and
$\varepsilon>0$, $\varepsilon u\in \mathscr{U}_{A^*}\cap\mathscr{U}_{gq}
\subseteq\mathscr{U}$.

Fix any such $u$ and a sequence $\varepsilon^k>0$ converging to zero. Consider
any state $\theta$ and any sequence $a^k\in\Gamma(u,\varepsilon^k, \theta)$.
By compactness of $D$, there is a convergent subsequence of $\{a^k\}$. Upper
hemicontinuity of $\Gamma(u,\cdot, \theta)$ implies that its limit $a^\infty$
belongs to $\Gamma(u,0, \theta)=D_0$.  With a slight abuse of notation, we
continue to denote this subsequence by $\{a^k\}$. For any $a\in D_0$, we have
\[
\varepsilon^k u(a^k,\theta)+t(a^k)
\geq\varepsilon^k u(a,\theta)+t(a) \Longrightarrow
u(a^k,\theta)
\geq u(a,\theta)
+\frac{t(a)-t(a^k)}{\varepsilon^k}
\geq u(a,\theta),
\]
where the first inequality follows from $a^k\in\Gamma(u,\varepsilon^k,\theta)$
and the last inequality follows from $a\in D_0$.  Letting $k\rightarrow\infty$,
we obtain $u(a^\infty,\theta)\geq u(a,\theta)$ for all $a\in D_0$. Thus,
$a^\infty\in\argmax_{a\in D_0}u(a,\theta)$.
The same argument applies to every accumulation point
of choices from $\Gamma(u,\varepsilon^k, \theta)$.
Consequently, continuity of $v$ and $t$ and
nonnegativity of transfers imply that, for every
$\theta$,
\begin{equation}
\label{eq:money_limit}
\limsup_{k\rightarrow\infty}
\min_{a\in\Gamma(u,\varepsilon^k, \theta)}
[v(a,\theta)-t(a)]
\leq
\max_{a'\in\argmax_{a\in D_0}u(a,\theta)}
v(a',\theta).
\end{equation}

Consider the state-by-state formulation first.
The principal's worst-case payoff in state $\theta$
satisfies
\begin{align*}
  & \inf_{u\in\mathscr{U}} \min_{a\in\Gamma(u,1, \theta)} [v(a,\theta)-t(a)] 
   \leq \inf_{u\in\mathscr{U}_{A^*}\cap\mathscr{U}_{gq}} \inf_{\varepsilon>0}
  \min_{a\in\Gamma(u,\varepsilon, \theta)} [v(a,\theta)-t(a)] \\
   \leq &\inf_{u\in\mathscr{U}_{A^*}\cap\mathscr{U}_{gq}}
  \max_{a'\in\argmax_{a\in D_0}u(a,\theta)} v(a',\theta) = \ubar{V}_{D_0}(\theta).
\end{align*}
The first inequality follows from
$\varepsilon u\in\mathscr{U}$ for every
$u\in\mathscr{U}_{A^*}\cap\mathscr{U}_{gq}$
and $\varepsilon>0$.
The second follows from (\ref{eq:money_limit}).
The equality follows from the earlier characterization
of worst-case payoffs for the benchmark model without transfers.
Thus, $(D_0,0)$ weakly outperforms $(D,t)$ under
the state-by-state formulation.

Next, consider the ex ante formulation. Let $\{\varepsilon^k\}$ be any sequence of
positive numbers converging to zero.
Then, let $\widehat{\mathscr{U}} := \mathscr{U}_{A^*}\cap\mathscr{U}_{gq}$,
$W(u,\varepsilon,\theta) := \min_{a\in\Gamma(u,\varepsilon,\theta)}[v(a,\theta)-t(a)]$,
and $D_0^*(u,\theta) := \argmax_{a\in D_0} u(a,\theta)$. Then
\begin{align*}
\inf_{u\in\mathscr{U}} \mathbb{E}_F[W(u,1,\theta)]
&\le \inf_{u\in\widehat{\mathscr{U}}}\, \inf_{\varepsilon>0} \mathbb{E}_F[W(u,\varepsilon,\theta)]
 \le \inf_{u\in\widehat{\mathscr{U}}}\, \limsup_{k\to\infty} \mathbb{E}_F[W(u,\varepsilon^k,\theta)] \\
&\le \inf_{u\in\widehat{\mathscr{U}}} \mathbb{E}_F\Bigl[\limsup_{k\to\infty} W(u,\varepsilon^k,\theta)\Bigr]
 \le \inf_{u\in\widehat{\mathscr{U}}} \mathbb{E}_F\Bigl[\max_{a\in D_0^*(u,\theta)} v(a,\theta)\Bigr] \\
&= \mathbb{E}_F[\ubar{V}_{D_0}(\theta)]
 = \inf_{u\in\mathscr{U}} \mathbb{E}_F\Bigl[\min_{a\in D_0^*(u,\theta)} v(a,\theta)\Bigr].
\end{align*}
The first inequality holds because $\varepsilon^k u\in\mathscr{U}$ for every $k$, the third
by Fatou's lemma, and the fourth by (\ref{eq:money_limit}); the first equality follows from
the earlier characterization and equivalence results for the benchmark model without
transfers. Thus, $(D_0,0)$ weakly outperforms $(D,t)$ under the ex ante formulation as well.

\end{proof}

\begin{proof}[\textbf{Proof of Proposition \ref{prop_monotoneOptimal}}]
For $i=1,2$, let $\mathscr{U}_{i}\equiv\mathscr{U}_{A^{*}}\cap\mathscr{U}_{T_{i}}$ and, for any delegation set $D$, let $W_{i}(D)$ denote the principal's worst-case payoff from $D$ when $\mathscr{U}=\mathscr{U}_{i}$, under either (\ref{eq: definition V_U}) or (\ref{eq: definition V_I}). Since $\mathscr{U}_{1}\subseteq\mathscr{U}_{2}$, the infimum defining $W_{2}(D)$ is taken over a larger set of payoff functions than that defining $W_{1}(D)$, so $W_{2}(D)\leq W_{1}(D)$ for every $D$.

Let $D_{0}\equiv[a_{0},a_{1}]$. Since $\mathscr{U}_{i}\subseteq\mathscr{U}_{A^{*}}\cap\mathscr{U}_{qc}$, the first step in the proof of Proposition~\ref{prop:interval-reduction} applies: in every state $\theta$, an agent with payoff function $u\in\mathscr{U}_{i}$ uniquely chooses $\pi_{D_{0}}(a_{u}^{*}(\theta))$ from $D_{0}$, where $a_{u}^{*}(\theta)\equiv\argmax_{a\in A}u(a,\theta)$. Hence, the principal's payoff from $D_{0}$ depends on $u$ only through its preferred-action function $a_{u}^{*}$. Moreover, for both $i=1$ and $i=2$, $\{a_{u}^{*}:u\in\mathscr{U}_{i}\}$ is the set of all measurable selectors of $A^{*}$: each $a_{u}^{*}$ is such a selector because $u\in\mathscr{U}_{A^{*}}$, and each such selector is the preferred-action function of some $u\in\mathscr{U}_{1}\subseteq\mathscr{U}_{2}$ by our assumption on $\mathscr{U}_{T_{1}}$. Therefore, the infima defining $W_{1}(D_{0})$ and $W_{2}(D_{0})$ coincide: $W_{1}(D_{0})=W_{2}(D_{0})$.

Finally, the optimality of $D_{0}$ when $\mathscr{U}=\mathscr{U}_{1}$ implies that, for every delegation set $D$,
\[
  W_{2}(D)\leq W_{1}(D)\leq W_{1}(D_{0})=W_{2}(D_{0}).
\]
Hence, $D_{0}$ is optimal when $\mathscr{U}=\mathscr{U}_{2}$.
\end{proof}

\begin{proof}[\textbf{Proof of Proposition \ref{prop_supermodular}}]
Throughout the proof,
$\mathscr{U}=\mathscr{U}_{A^{*}}\cap\mathscr{U}_{qc}\cap\mathscr{U}_{s}$. Let
\[
  \mathcal{S}^{\uparrow}(A^{*})\equiv\{a^{*}:\Theta\rightarrow A:\ a^{*}(\theta)\in A^{*}(\theta)\text{ for every }\theta,\ a^{*}\text{ is measurable and non-decreasing}\}
\]
be the set of measurable, non-decreasing selectors of $A^{*}$. We first note
that $\mathcal{S}^{\uparrow}(A^{*})$ is exactly the set of preferred-action
functions consistent with $\mathscr{U}$. If $u\in\mathscr{U}$, its preferred
action $a^{*}(\theta)$ is unique for every $\theta$, and since $u$ is
supermodular, $a^{*}$ is
non-decreasing; hence $a^{*}\in\mathcal{S}^{\uparrow}(A^{*})$. Conversely, any
$a^{*}\in\mathcal{S}^{\uparrow}(A^{*})$ is the preferred-action function of
$u(a,\theta)=-(a-a^{*}(\theta))^{2}$, which belongs to $\mathscr{U}$: it has
increasing differences in $(a,\theta)$ because $a^{*}$ is non-decreasing. In
particular, $\mathscr{U}\neq\emptyset$ if and only if
$\mathcal{S}^{\uparrow}(A^{*})\neq\emptyset$. Moreover, every
$u\in\mathscr{U}$ is strictly increasing below and strictly decreasing above
his preferred action, so from any interval the agent chooses the projection of its
preferred action onto that interval.

Fix a compact delegation set $D\subseteq A$ that is not an interval, and write
$\mathrm{co}D\setminus D$ as a disjoint union of open intervals
$\{(\ubar{a}^{k},\bar{a}^{k})\}_{k=1}^{K}$, the \emph{holes} of $D$, where $K$
is finite or countably infinite. We show that $\mathrm{co}D$ weakly
outperforms $D$ under both (\ref{eq: definition V_U}) and
(\ref{eq: definition V_I}). Since compact convex subsets of $A$ are compact
intervals, this proves the proposition. We first establish a lemma.

\begin{lem}
\label{lem_monotone_action}
Fix $a^{*}\in\mathcal{S}^{\uparrow}(A^{*})$ and, for every hole $k$, a cutoff
$c^{k}\in(\ubar{a}^{k},\bar{a}^{k})$. There exists $u\in\mathscr{U}$ with
preferred-action function $a^{*}$ such that, for every $\theta$,
\begin{equation}
  \label{eq:spmchoice}
  \argmax_{a\in D}u(a,\theta)=
  \begin{cases}
    \pi_{\mathrm{co}D}(a^{*}(\theta)), & \text{if }a^{*}(\theta)\in D\text{ or }a^{*}(\theta)\notin\mathrm{co}D,\\
    \ubar{a}^{k}, & \text{if }a^{*}(\theta)\in(\ubar{a}^{k},c^{k}),\\
    \{\ubar{a}^{k},\bar{a}^{k}\}, & \text{if }a^{*}(\theta)=c^{k},\\
    \bar{a}^{k}, & \text{if }a^{*}(\theta)\in(c^{k},\bar{a}^{k}).
  \end{cases}
\end{equation}
\end{lem}

\begin{proof}[Proof of Lemma \ref{lem_monotone_action}]
For every $k$, pick $x^{k},y^{k}\in(0,1]$ such that
$x^{k}(c^{k}-\ubar{a}^{k})=y^{k}(\bar{a}^{k}-c^{k})$. Define
$\alpha_{+}(a)\equiv x^{k}$ and $\alpha_{-}(a)\equiv-y^{k}$ if
$a\in(\ubar{a}^{k},\bar{a}^{k})$ for some $k$, and $\alpha_{+}(a)\equiv1$ and
$\alpha_{-}(a)\equiv-1$ otherwise. Let
\[
  u(a,\theta)\equiv
  \begin{cases}
    -\int_{a}^{a^{*}(\theta)}\alpha_{+}(s)\,\mathrm{d}s, & \text{if }a\leq a^{*}(\theta),\\
    \int_{a^{*}(\theta)}^{a}\alpha_{-}(s)\,\mathrm{d}s, & \text{if }a>a^{*}(\theta).
  \end{cases}
\]
Since $a^{*}$ is measurable and $\alpha_{+}$ and $\alpha_{-}$ are Borel and
bounded, $u$ is measurable and $u(\,\cdot\,,\theta)$ is Lipschitz continuous for
every $\theta$. Because $\alpha_{+}>0>\alpha_{-}$, $u(\,\cdot\,,\theta)$ is
strictly increasing below $a^{*}(\theta)$ and strictly decreasing above it, so
$u$ is strictly quasiconcave with $\argmax_{a\in A}u(a,\theta)=a^{*}(\theta)\in A^{*}(\theta)$.
Hence, $u\in\mathscr{U}_{A^{*}}\cap\mathscr{U}_{qc}$.

To see that $u$ is supermodular, note that for $a^{\prime}<a^{\prime\prime}$,
\[
  u(a^{\prime\prime},\theta)-u(a^{\prime},\theta)
  =\int_{a^{\prime}}^{a^{\prime\prime}}g(s,\theta)\,\mathrm{d}s,
  \qquad
  g(s,\theta)\equiv
  \begin{cases}
    \alpha_{+}(s), & \text{if }s<a^{*}(\theta),\\
    \alpha_{-}(s), & \text{if }s>a^{*}(\theta).
  \end{cases}
\]
Because $a^{*}$ is non-decreasing and $\alpha_{+}(s)>\alpha_{-}(s)$,
$g(s,\,\cdot\,)$ is non-decreasing for every $s$. Hence, $u$ has increasing
differences in $(a,\theta)$, so $u\in\mathscr{U}_{s}$.

Finally, consider the agent's choice from $D$. If $a^{*}(\theta)\in D$, he
chooses $a^{*}(\theta)$; if $a^{*}(\theta)<\min D$ ($a^{*}(\theta)>\max D$),
he chooses $\min D$ ($\max D$). In both cases, his choice is
$\pi_{\mathrm{co}D}(a^{*}(\theta))$. If $a^{*}(\theta)\in(\ubar{a}^{k},\bar{a}^{k})$,
he chooses either $\ubar{a}^{k}$ or $\bar{a}^{k}$, the closest available
actions on each side of $a^{*}(\theta)$. By construction,
$u(\ubar{a}^{k},\theta)=-x^{k}(a^{*}(\theta)-\ubar{a}^{k})$ and
$u(\bar{a}^{k},\theta)=-y^{k}(\bar{a}^{k}-a^{*}(\theta))$. The former is
strictly decreasing and the latter strictly increasing in $a^{*}(\theta)$, and
the two coincide at $a^{*}(\theta)=c^{k}$, so (\ref{eq:spmchoice}) holds.
\end{proof}

\paragraph{State-by-state criterion.}
Fix $\theta$, and let
$A^{*}_{\uparrow}(\theta)\equiv\{a^{*}(\theta):a^{*}\in\mathcal{S}^{\uparrow}(A^{*})\}$
be the set of preferred actions consistent with $\mathscr{U}$ in state
$\theta$. Since $\mathrm{co}D$ is an interval,
$A_{\mathrm{co}D}(\theta)=\pi_{\mathrm{co}D}(A^{*}_{\uparrow}(\theta))$. Take
any $x\in A^{*}_{\uparrow}(\theta)$. If $x\in D$ or $x\notin\mathrm{co}D$,
Lemma~\ref{lem_monotone_action} implies that
$\pi_{\mathrm{co}D}(x)\in A_{D}(\theta)$. If instead
$x\in(\ubar{a}^{k},\bar{a}^{k})$ for some $k$, applying
Lemma~\ref{lem_monotone_action} with a selector satisfying $a^{*}(\theta)=x$ and
a cutoff $c^{k}$ above (below) $x$ shows that $\ubar{a}^{k}\in A_{D}(\theta)$
($\bar{a}^{k}\in A_{D}(\theta)$). Hence, every action in
$A_{\mathrm{co}D}(\theta)$ either belongs to $A_{D}(\theta)$ or lies between
two actions in $A_{D}(\theta)$. Quasiconcavity of $v(\,\cdot\,,\theta)$ then
implies that $v(a,\theta)\geq\ubar{V}_{D}(\theta)$ for every
$a\in A_{\mathrm{co}D}(\theta)$, so that
$\ubar{V}_{\mathrm{co}D}(\theta)\geq\ubar{V}_{D}(\theta)$. Taking expectations
shows that $\mathrm{co}D$ weakly outperforms $D$ under
(\ref{eq: definition V_I}).

\paragraph{Ex ante criterion.}
Fix $a^{*}\in\mathcal{S}^{\uparrow}(A^{*})$, and for every hole $k$ let
$\Theta_{k}\equiv\{\theta:a^{*}(\theta)\in(\ubar{a}^{k},\bar{a}^{k})\}$. For
$c\in(\ubar{a}^{k},\bar{a}^{k})$ and $\theta\in\Theta_{k}$, let
$g_{c}(\theta)$ denote the principal's payoff when the agent follows the
cutoff rule with cutoff $c$ and breaks ties against her:
\[
  g_{c}(\theta)\equiv
  \begin{cases}
    v(\ubar{a}^{k},\theta), & \text{if }a^{*}(\theta)<c,\\
    \min\{v(\ubar{a}^{k},\theta),v(\bar{a}^{k},\theta)\}, & \text{if }a^{*}(\theta)=c,\\
    v(\bar{a}^{k},\theta), & \text{if }a^{*}(\theta)>c.
  \end{cases}
\]
For $\theta\in\Theta_{k}$, let
$\lambda(\theta)\equiv(a^{*}(\theta)-\ubar{a}^{k})/(\bar{a}^{k}-\ubar{a}^{k})\in(0,1)$.
Concavity of $v(\,\cdot\,,\theta)$ gives
\[
  v(a^{*}(\theta),\theta)
  \geq(1-\lambda(\theta))v(\ubar{a}^{k},\theta)+\lambda(\theta)v(\bar{a}^{k},\theta)
  =\frac{1}{\bar{a}^{k}-\ubar{a}^{k}}\int_{\ubar{a}^{k}}^{\bar{a}^{k}}g_{c}(\theta)\,\mathrm{d}c,
\]
where the equality holds because $g_{c}(\theta)=v(\bar{a}^{k},\theta)$ for
$c<a^{*}(\theta)$ and $g_{c}(\theta)=v(\ubar{a}^{k},\theta)$ for
$c>a^{*}(\theta)$. Integrating over $\Theta_{k}$ and applying Fubini's theorem,
\[
  \int_{\Theta_{k}}v(a^{*}(\theta),\theta)\,\mathrm{d}F(\theta)
  \geq\frac{1}{\bar{a}^{k}-\ubar{a}^{k}}\int_{\ubar{a}^{k}}^{\bar{a}^{k}}\left(\int_{\Theta_{k}}g_{c}(\theta)\,\mathrm{d}F(\theta)\right)\mathrm{d}c,
\]
so there is a cutoff $c^{k}\in(\ubar{a}^{k},\bar{a}^{k})$ such that
$\int_{\Theta_{k}}g_{c^{k}}(\theta)\,\mathrm{d}F(\theta)\leq\int_{\Theta_{k}}v(a^{*}(\theta),\theta)\,\mathrm{d}F(\theta)$.

Choose such a cutoff for every hole, and let $u\in\mathscr{U}$ be the payoff
function given by Lemma~\ref{lem_monotone_action}. Since ties are broken
against the principal, $v(\tilde{a}(\theta;u,D),\theta)=g_{c^{k}}(\theta)$ for
$\theta\in\Theta_{k}$, while
$\tilde{a}(\theta;u,D)=\pi_{\mathrm{co}D}(a^{*}(\theta))$ for
$\theta\notin\cup_{k}\Theta_{k}$. Because
$\pi_{\mathrm{co}D}(a^{*}(\theta))=a^{*}(\theta)$ for
$\theta\in\cup_{k}\Theta_{k}$, summing over holes yields
\[
  \mathbb{E}[v(\tilde{a}(\theta;u,D),\theta)]
  \leq\mathbb{E}[v(\pi_{\mathrm{co}D}(a^{*}(\theta)),\theta)].
\]
This holds for every $a^{*}\in\mathcal{S}^{\uparrow}(A^{*})$. Since every
$u\in\mathscr{U}$ chooses the projection of its preferred action from the
interval $\mathrm{co}D$, and the preferred-action functions consistent with
$\mathscr{U}$ are exactly $\mathcal{S}^{\uparrow}(A^{*})$,
\[
  \inf_{u\in\mathscr{U}}\mathbb{E}[v(\tilde{a}(\theta;u,D),\theta)]
  \leq\inf_{a^{*}\in\mathcal{S}^{\uparrow}(A^{*})}\mathbb{E}[v(\pi_{\mathrm{co}D}(a^{*}(\theta)),\theta)]
  =\inf_{u\in\mathscr{U}}\mathbb{E}[v(\tilde{a}(\theta;u,\mathrm{co}D),\theta)].
\]
Hence, $\mathrm{co}D$ weakly outperforms $D$ under
(\ref{eq: definition V_U}).
\end{proof}

\newpage

\section{Online Appendix}

\subsection{Additional Results}

\paragraph{Correspondence version of Proposition \ref{prop:mustconvex}}

We now extend Proposition \ref{prop:mustconvex} to a general
preferred-action correspondence $A^*$. We retain condition
(\ref{eq:full_dimension_condition}), which rules out optimal delegation
sets of intermediate dimension, and impose an additional support
condition: every nonempty relatively open subset of $A$ must contain
all possible preferred actions in a positive-probability set of states.
Under perfect identification, this condition reduces to full support
of the preferred-action distribution. With bias uncertainty, it ensures
that any hole in a full-dimensional delegation set contains the entire
set of possible preferred actions in some states, so convexification
strictly improves the principal's worst-case payoff in those states.

\begin{prop}\label{prop:mustconvex_correspondence}
Suppose that the principal's payoff $v(a,\theta)$ is strictly
quasiconcave in $a$ for each $\theta$, and condition
(\ref{eq:full_dimension_condition}) holds. Suppose also that, for every
nonempty relatively open set $O\subseteq A$,
\begin{equation}\label{eq:corr_local_containment}
F\bigl(\{\theta\in\Theta:A^*(\theta)\subseteq O\}\bigr)>0.
\end{equation}
Then every max--min optimal delegation set is convex.
\end{prop}

\subsection{Missing Proofs for Sections \ref{sec:Unidimensional} and \ref{sec:Multidimensional}}

\begin{proof}[\textbf{Analysis of Example \ref{exa: Uniform-unresponsive}}]
We first solve for the optimal delegation set when the principal knows
the agent's preferences and $u(a,\theta)=u_{A}(|a-\theta|,\theta)$ with $u_{A}(x,\theta)$ strictly decreasing in $ \{ x \geq 0 \} $ for each $\theta$. Define the backward and forward biases for $\theta\in[-1/2,1/2]$, 
\begin{align*}
T(\theta) & \equiv\int_{-1/2}^{\theta}(a^{*}(\theta)-a_{P}(z))dF(z)=\int_{-1/2}^{\theta}(\theta-a_{P}(z))dz,\\
S(\theta) & \equiv\int_{\theta}^{1/2}(a^{*}(\theta)-a_{P}(z))dF(z)=\int_{\theta}^{1/2}(\theta-a_{P}(z))dz.
\end{align*}

Condition (\ref{eq:exa-unresponsive}) implies that $a_{P}(\theta)<\theta$ if $\theta<0$, and $a_{P}(\theta)>\theta$ if $\theta>0$. In particular, 
\begin{equation}
    T(0)>0=a^{*}(0)>S(0),\label{conditionAM}
\end{equation}
and Proposition 1 in \citet{Alonso2008a} implies that delegation
is always valuable. Differentiating twice and using (\ref{eq:exa-unresponsive}) we have $T^{\prime\prime}(\theta)=2-da_{P}(\theta)/d\theta<0$
so  $T(\theta)$ is everywhere strictly concave. Then, Proposition 2.ii in \citet{Alonso2008a} coupled with
(\ref{conditionAM}) implies that the optimal delegation set consists of two decisions $a_{L}<a_{H}$, with $(a_{L}+a_{H})/2\in (-1/2,1/2)$. The principal's problem then simplifies to
\begin{align*}
    \max_{\hat{a}_L\leq \hat{a}_H} -\int_{-1/2}^{\frac{\hat{a}_{L}+\hat{a}_{H}}{2}} (\hat{a}_L -a_P (z))^2dz-\int_{\frac{\hat{a}_{L}+\hat{a}_{H}}{2}}^{1/2} (\hat{a}_H -a_P (z))^2dz.
\end{align*}
In particular, optimality implies that $a_{L}<a_{H}$ satisfy 
\begin{align*}
    \int_{-1/2}^{\frac{a_{L}+a_{H}}{2}} (a_L -a_P (z))dz=\int_{\frac{a_{L}+a_{H}}{2}}^{1/2} (a_H -a_P (z))dz.
\end{align*}

To derive the max--min optimal interval, we define the function $V$ in
$A_d\equiv\{(a_L,a_H)\in \mathbb{R} ^{2} : -1/2\leq a_L\leq a_H \leq 1/2\}$,  
\begin{align*}
    V(a_L,a_H)=-\int_{-1/2}^{a_L} (a_L -a_P (z))^2dz - \int_{a_L}^{a_H} (z -a_P
    (z))^2 dz -\int_{a_H}^{1/2} (a_H -a_P (z))^2 dz,
\end{align*}
which equals the max--min expected utility $\mathbb{E}[\underline{V}_D
(\theta)]$ for any convex $D$ such that $D\cap[-1/2,1/2]\neq \emptyset$. 

We will show that $V(\cdot,a_H)$ is strictly quasiconvex in $\{a_L:(a_L,a_H)\in
A_d\}$ and $V(a_L, \cdot)$ is strictly quasiconvex in $\{a_H:(a_L,a_H)\in A_d
\}$. This establishes that any non-degenerate $D=[a_L,a_H]$ with some end-point
in $(-1/2,1/2)$ is suboptimal. To see this, suppose that $a_L\in (-1/2,1/2)$.
Strict quasiconvexity of $V(\cdot,a_H)$ implies that $\max \{
V(-1/2,a_H),V(a_H,a_H) \}>V(a_L,a_H)$. If instead $a_H\in (-1/2,1/2)$, strict
quasiconvexity of $V(a_L,\cdot)$ then implies that $\max \{ V(a_L,a_L),V(a_L,1/2)
\}>V(a_L,a_H)$. Both statements ensure that if either $a_L\in (-1/2,1/2)$ or
$a_H\in (-1/2,1/2)$, then $[a_L,a_H]$ cannot be optimal.

For $-1/2\leq a_L\leq a_H \leq 1/2$, we have
\begin{align*}
\frac{\partial V}{\partial a_L} & =-2\int_{-1/2}^{a_L}(a_L-a_{P}(z))dF(z)=-2T(a_L),\\
\frac{\partial V}{\partial a_H} & =-2\int_{a_H}^{1/2}(a_H-a_{P}(z))dF(z)=-2S(a_H).
\end{align*}

Using (\ref{eq:exa-unresponsive}) we have that (i) $T(\theta)>0$ if $\theta \leq 0$; and (ii) $T$ is concave in $[-1/2,1/2]$. This implies that $T$ crosses zero at most once (from positive to negative), and therefore
there is a unique $\tilde{\theta}$ such that $\partial V / \partial a_L < 0$ if $a_L \in (-1/2,\tilde{\theta)}$ and $\partial V / \partial a_L > 0$ if $a_L>\tilde{\theta}$, which establishes strict quasiconvexity of $V(\cdot,a_H)$. Similarly, (\ref{eq:exa-unresponsive}) implies that (i) $S(\theta)<0$ if $\theta \geq 0$; and (ii) $S$ is convex in $[-1/2,1/2]$ with $S^\prime(1/2)=0$. So $S$ crosses zero at most once (and it does so from positive to negative) which, by a similar argument as before, establishes strict quasiconvexity of $V(a_L,\cdot)$. 

Finally, in the context of figure \ref{fig:holes}, $a_{P}^{*}=(\beta-3)/8$. 
Whenever $\beta\geq (17+4 \sqrt{19} ) / 3 =11.48$, then the max--min optimal solution is $D^{*}=\{a_{P}^{*}\}$, while $D^{*}=[-1/2,1/2]$ whenever $\beta\leq(17+4 \sqrt{19} )/3$.
\end{proof}

\begin{proof}[\textbf{Proof of Lemma \ref{lem:Ball-Bayesian}}]
We first show that a centered disk is optimal
over all compact delegation sets, and then characterize the optimal radius.
Fix any nonempty compact set $D$, and let
$\ell(\theta)=\min_{a\in D}\|a-\theta\|$ be the distance from $\theta$ to $D$ and $a(\theta)$ a nearest point, $\ell(\theta)=\|a(\theta)-\theta\|$. The distance $\ell(\theta)$ is locally Lipschitz and differentiable almost everywhere; at each point of differentiability we have that $a(\theta)$ is unique and satisfies
\[
a(\theta)=\theta-\tfrac12\nabla(\ell^2)(\theta).
\]
The agent chooses a nearest point in $D$. Therefore, the principal's loss satisfies, almost everywhere,
\[
\|a(\theta)-\lambda\theta\|^2
=(1-\lambda)^2\|\theta\|^2+\ell(\theta)^2
-(1-\lambda)\theta\cdot\nabla(\ell^2)(\theta).
\]
Define
\begin{align*}
w(r)&=r f(rd)+(1-\lambda)\frac{d}{dr}\bigl(r^2f(rd)\bigr)\\
&=(3-2\lambda)r f(rd)+(1-\lambda) r^2\frac{d}{dr}f(rd)\geq0,
\end{align*}
where the inequality is condition
(\ref{eq:disk-bayesian-density}). Note that radial symmetry implies that  $f(re)=f(rd)$ for any unit vector $e$. Using polar coordinates and integration by parts, the principal's expected utility $V(D)$ equals
\begin{align*}
V(D)
=-&(1-\lambda)^2\mathbb E[\|\theta\|^2]\\
&-\int_0^{2\pi}\left[
\int_0^1 w(r)\ell(re(\varphi))^2\,dr
-(1-\lambda) f(d)\ell(e(\varphi))^2
\right]d\varphi,
\end{align*}
where $e(\varphi)=(\cos\varphi,\sin\varphi)$.

The distance $\ell(\theta)$ is Lipschitz continuous with constant $1$, so
$\ell(re)\geq[\ell(e)-1+r]_+$ for $0\leq r\leq1$. Since $w(r)\geq0$, the expression in square brackets
is bounded below by
\[
K(\ell(e))=\int_0^1 w(r)[\ell(e)-1+r]_+^2\,dr-(1-\lambda) f(d)(\ell(e))^2.
\]
For $\ell(e)\geq1$, integration by parts gives
\[
\tfrac12K'(\ell(e))
=(\ell(e)-1)\int_0^1 r f(rd)\,dr
+\lambda\int_0^1 r^2f(rd)\,dr>0.
\]
Hence a global minimizer of the continuous function $K$ exists in
$[0,1]$. If it is $\ell(e)=1-\rho$, the disk $B(0,\rho)$ has
$\ell(re)=(r-\rho)_+$ for every direction $e$ and attains every preceding
bound. In particular,
\[
V(D)\leq -(1-\lambda)^2\mathbb E[\|\theta\|^2]
-2\pi\min_{\ell(e)\geq0}K(\ell(e)),
\]
with equality for a centered disk. This proves global disk optimality.

To obtain the optimal radius, note that for $0\leq\rho\leq1$,
\[
V(B(0,\rho))
=-2\pi(1-\lambda)^2\int_0^\rho r^3f(rd)\,dr
-2\pi\int_\rho^1(\rho-\lambda r)^2r f(rd)\,dr.
\]
The boundary terms cancel upon differentiation, giving
\[
\frac{d}{d\rho}V(B(0,\rho))=-4\pi J(\rho),\qquad
J(\rho)=\int_\rho^1(\rho-\lambda r)r f(rd)\,dr.
\]
We have $J(0)<0$, $J(\lambda)>0$, $J(1)=0$, and
\[
J''(\rho)=-(3-2\lambda)\rho f(\rho d)
-(1-\lambda)\rho^2\frac{d}{d\rho}f(\rho d)=-w(\rho)\leq0.
\]
Concavity implies that $J$ has exactly one zero $r^S\in(0,\lambda)$:
two zeros below $\lambda$ would contradict $J(\lambda)>0$, and
$J$ is strictly positive on $[\lambda,1)$ by concavity. Moreover,
$J<0$ before $r^S$ and $J>0$ between $r^S$ and $1$.
Thus, this radius uniquely maximizes the principal's expected payoff among centered disks and
strictly improves on both centralization and full delegation. Equation
(\ref{eq:disk-bayesian-radius}) follows from $J(r^S)=0$.

For the uniform prior, $f(rd)=1/\pi$. Direct integration gives
\[
\frac{d}{d\rho}V(B(0,\rho))
=-\frac{2}{3}(1-\rho)
\bigl[(3-2\lambda)\rho^2+(3-2\lambda)\rho-2\lambda\bigr].
\]
Removing the boundary root $\rho=1$ gives
$(r^S)^2+r^S=2\lambda/(3-2\lambda)$, which also shows that the optimal
Bayesian radius increases continuously with $\lambda$.
\end{proof}

\begin{proof}[\textbf{Proof of Proposition \ref{prop:Ball-Robust} (Case I:
  $\delta = 0$)}]
    
We first consider the case $\delta=0$. We begin with delegation sets
contained in $\Theta=B(0,1)$ and return to the original action space $A$
at the end. Since $g$ is strictly decreasing, $v(\cdot,\theta)$ is strictly
quasi-concave. Preferred actions have a positive density on $\Theta$, so
Propositions \ref{prop:mustconvex} and \ref{prop:fulldimension}, applied
to this auxiliary problem, imply that an optimal delegation set is either
a singleton or a convex set of dimension $2$.

Among all single-action delegation sets in $A$, $\{0\}$ is uniquely
optimal. Indeed, for any $d\neq0$, radial symmetry and concavity of $g$
give
\begin{align*}
\mathbb E_F[g(\|d-\lambda\theta\|)]
&=\frac12\mathbb E_F\bigl[g(\|d-\lambda\theta\|)
                         +g(\|d+\lambda\theta\|)\bigr]\\
&\leq\mathbb E_F\left[g\left(
 \frac{\|d-\lambda\theta\|+\|d+\lambda\theta\|}{2}\right)\right]\\
&<\mathbb E_F[g(\lambda\|\theta\|)].
\end{align*}
The last inequality follows from strict decrease of $g$ and the triangle
inequality, which is strict whenever $d$ and $\theta$ are not collinear.
The exceptional line has probability zero.

We now compare full-dimensional compact convex sets $D\subseteq\Theta$.
For this, we introduce changes of variables that facilitate the comparison.
Until we return to the original action space, optimality refers to
comparisons among delegation sets contained in $\Theta$.

For each $\phi\in[0,2\pi)$, define 
\begin{equation}
s(\phi)\equiv\max_{a=(a_{1},a_{2})\in D}\,\,a_{1}\cos\phi+a_{2}\sin\phi\label{eq:suppfunc}
\end{equation}
to be the support function of $D$, with each direction being represented
by $(\cos\phi,\sin\phi)$. Since $D\subseteq\Theta$, the support function $s$ is Lipschitz:
\[
|s(\phi)-s(\psi)|
\leq\| (\cos\phi,\sin\phi)-(\cos\psi,\sin\psi)\|
\leq|\phi-\psi|.
\]
Let $G\subseteq[0,2\pi)$ be the set of its differentiability points,
which has full Lebesgue measure. For every $\phi\in G$, the maximizer
$\hat a(\phi)$ in (\ref{eq:suppfunc}) is unique and satisfies
\[
s'(\phi)=-\hat a_1(\phi)\sin\phi+\hat a_2(\phi)\cos\phi.
\]
Indeed, for any maximizing action $a$, the function
$s(\psi)-a_1\cos\psi-a_2\sin\psi$ has a minimum at $\psi=\phi$.
Its derivative there is zero. Together with
$a_1\cos\phi+a_2\sin\phi=s(\phi)$, this identifies $a$ uniquely.
For every $\phi\in G$, the line
\[
H(\phi)=\{(\theta_1,\theta_2)\in\mathbb R^2:
\theta_1\cos\phi+\theta_2\sin\phi=s(\phi)\}
\]
is a supporting line of $D$ at $\hat a(\phi)$. If $|s(\phi)|<1$,
$\Theta\cap H(\phi)$ is a chord of the unit disk; if $|s(\phi)|=1$,
it is the single point $\hat a(\phi)$. Define
\[
\Phi=\{\phi\in G:|s(\phi)|<1\}.
\]

For each $\phi\in\Phi$, denote the two endpoints of chord $\Theta\cap H(\phi)$
by $\kappa(\phi,-1)$ and $\kappa(\phi,1)$ respectively, in the way
that $\kappa(\phi,1)-\kappa(\phi,-1)$ is in the direction of
$(\cos(\phi+\frac{\pi}{2}),\sin(\phi+\frac{\pi}{2}))$ -- see Figure
\ref{fig:changevariable}. We can then parameterize this
entire chord by $r\in[-1,1]$ as $\kappa(\phi,r)=[(1-r)\kappa(\phi,-1)+(1+r)\kappa(\phi,1)]/2$.
Simple calculation shows that $\kappa(\phi,r)\equiv(\kappa_{1}(\phi,r),\kappa_{2}(\phi,r))$
is given by 
\begin{align*}
\kappa_{1}(\phi,r) & \equiv s(\phi)\cos\phi-r\sqrt{1-s(\phi)^{2}}\sin\phi,\\
\kappa_{2}(\phi,r) & \equiv s(\phi)\sin\phi+r\sqrt{1-s(\phi)^{2}}\cos\phi.
\end{align*}
By construction, $\kappa(\phi,0)$ is the midpoint of this chord,
with respect to which $\kappa(\phi,r)$ and $\kappa(\phi,-r)$ are
symmetric for any $r\in[-1,1]$. Moreover, there is a unique $\hat{r}(\phi)\in[-1,1]$
such that $\kappa(\phi,\hat{r}(\phi))=\hat{a}(\phi)$ -- see Figure
\ref{fig:changevariable}.

\begin{figure}[htpb]
  \centering
  \begin{subfigure}[t]{.45\textwidth}
    \centering
\centering \begin{tikzpicture}[every node/.style={font=\footnotesize}, scale = 2.5]
    \draw[thick] (0, 0) circle (1);
    \draw[fill=gray!30, rotate=-15] (-.5, .25) .. controls + (-0.4, -0.5) and +
      (-.3, -.08) .. (.2, -.43) ..  controls + (.7, .2) and + (.35, -.15) ..
      (.35, .23) ..  controls + (-.5, .2) and + (.07, .08) .. (-.5, .25) --
      cycle;
    \node at (.3, -.3) {$D$};
    \draw[red] ({cos(40)}, {sin(40)}) node[right, black] {$\kappa(\phi, -1)$}
      -- ({cos(164.4)}, {sin(164.4)}) node[left, black] {$\kappa(\phi, 1)$};
    \draw[fill] (0.3, 0.54) circle (.01) node[below] {$\kappa(\phi, r)$};
    \node[rotate=12.3] at (-.4, .48) {$\hat{a}(\phi)$};
    \node[rotate=101] at (-.42, .58) {$=$};
    \node[rotate=12.3] at (-.44, .68) {$\kappa(\phi, \hat{r}(\phi))$};
    \draw[dashed] (0, 0) -- ({(cos(40) + cos(164.4)) / 2}, {(sin(40) +
      sin(164.4)) / 2}) node[above, rotate=12.3, xshift=+.2cm, yshift=-0.02cm]
      {$\kappa(\phi, 0)$};
    \draw ({0.87 * (cos(40) + cos(164.4)) / 2}, {0.87 * (sin(40) + sin(164.4)) /
      2}) -- ({0.87 * (cos(40) + cos(164.4)) / 2 + 0.03 * (cos(40) -
      cos(164.4))}, {0.87 * (sin(40) + sin(164.4)) / 2 + 0.03 * (sin(40) -
      sin(164.4))}) -- ({0.87 * (cos(40) + cos(164.4)) / 2 + 0.03 * (cos(40) -
      cos(164.4)) + 0.13 * (cos(40) + cos(164.4)) / 2}, {0.87 * (sin(40) +
        sin(164.4)) / 2 + 0.03 * (sin(40) - sin(164.4)) + 0.13 * (sin(40) +
      sin(164.4)) / 2});
    \draw[fill] (0, 0) circle (.01) node[below] {$O$};
    \draw[>=latex, ->, red] (0.5, 0.6) -- ({.43 + 0.35 * (cos(40) + cos(164.4)) /
      2}, {.6 + .35 * (sin(40) + sin(164.4)) / 2 + .3}) node[above, rotate=12.3]
      {direction $(\cos \phi, \sin \phi)$};
    \node at (0.05, -.7) {$\Theta$};
  \end{tikzpicture} \caption{Change of variables}
\label{fig:changevariable} 
  \end{subfigure}\hfill{}
\begin{subfigure}[t]{.45\textwidth} \centering \begin{tikzpicture}[every
  node/.style={font=\footnotesize}, scale = 2.5]
    \draw[thick] (0, 0) circle (1);
    \draw[fill=gray!30, rotate=-15] (-.5, .25) .. controls + (-0.4, -0.5) and +
      (-.3, -.08) .. (.2, -.43) ..  controls + (.7, .2) and + (.35, -.15) ..
      (.35, .23) ..  controls + (-.5, .2) and + (.07, .08) .. (-.5, .25) --
      cycle;
    \node at (.3, -.3) {$D$};
    \draw[red] ({cos(40)}, {sin(40)}) -- ({cos(164.4)}, {sin(164.4)})
      node[midway, above, yshift=-.05cm, black] {$a^0$};
    \node at (-.36, .48) {$\hat{a}$};
    \draw[dashed] (0, 0) -- ({(cos(40) + cos(164.4)) / 2}, {(sin(40) +
      sin(164.4)) / 2});
    \draw ({0.87 * (cos(40) + cos(164.4)) / 2}, {0.87 * (sin(40) + sin(164.4)) /
      2}) -- ({0.87 * (cos(40) + cos(164.4)) / 2 + 0.03 * (cos(40) -
      cos(164.4))}, {0.87 * (sin(40) + sin(164.4)) / 2 + 0.03 * (sin(40) -
      sin(164.4))}) -- ({0.87 * (cos(40) + cos(164.4)) / 2 + 0.03 * (cos(40) -
      cos(164.4)) + 0.13 * (cos(40) + cos(164.4)) / 2}, {0.87 * (sin(40) +
        sin(164.4)) / 2 + 0.03 * (sin(40) - sin(164.4)) + 0.13 * (sin(40) +
      sin(164.4)) / 2});
    \draw[blue, dashed] (0, 0) -- (0.54, 0.595);
    \node at (.54, .65) {$\theta$};
    \draw[blue, dashed] (0, 0) -- (-0.733, 0.319);
    \draw[fill] (.54, .595) circle (.01);
    \draw[fill] (-0.733, 0.319) circle (.01);
    \node at (-.735, .38) {$\theta'$};
    \draw[fill] (0, 0) circle (.01) node[below] {$O$};
    \draw[blue, dashed] ({(cos(40) + cos(164.4)) / 2}, {(sin(40) + sin(164.4))
      / 2}) -- (0.54 / 3.8, 0.595 / 3.8);
    \draw[red, fill] (0.54 / 3.8, 0.595 / 3.8) circle (.01) node[below,
      xshift=.2cm] {$\lambda \theta$};
    \draw[blue, dashed] ({(cos(40) + cos(164.4)) / 2}, {(sin(40) + sin(164.4))
      / 2}) -- (-.733 / 3.8, 0.319 / 3.8);
    \draw[red, fill] (-.733 / 3.8, 0.319 / 3.8) circle (.01) node[below,
      xshift=-.1cm] {$\lambda \theta'$};
    \node at (0.05, -.7) {$\Theta$};
  \end{tikzpicture} \caption{$\lambda<\frac{1}{2}$}
\label{fig:prop-<1/2} \end{subfigure} 
\caption{Proof of Proposition \ref{prop:Ball-Robust}}
\label{fig:ballproof}
\end{figure}
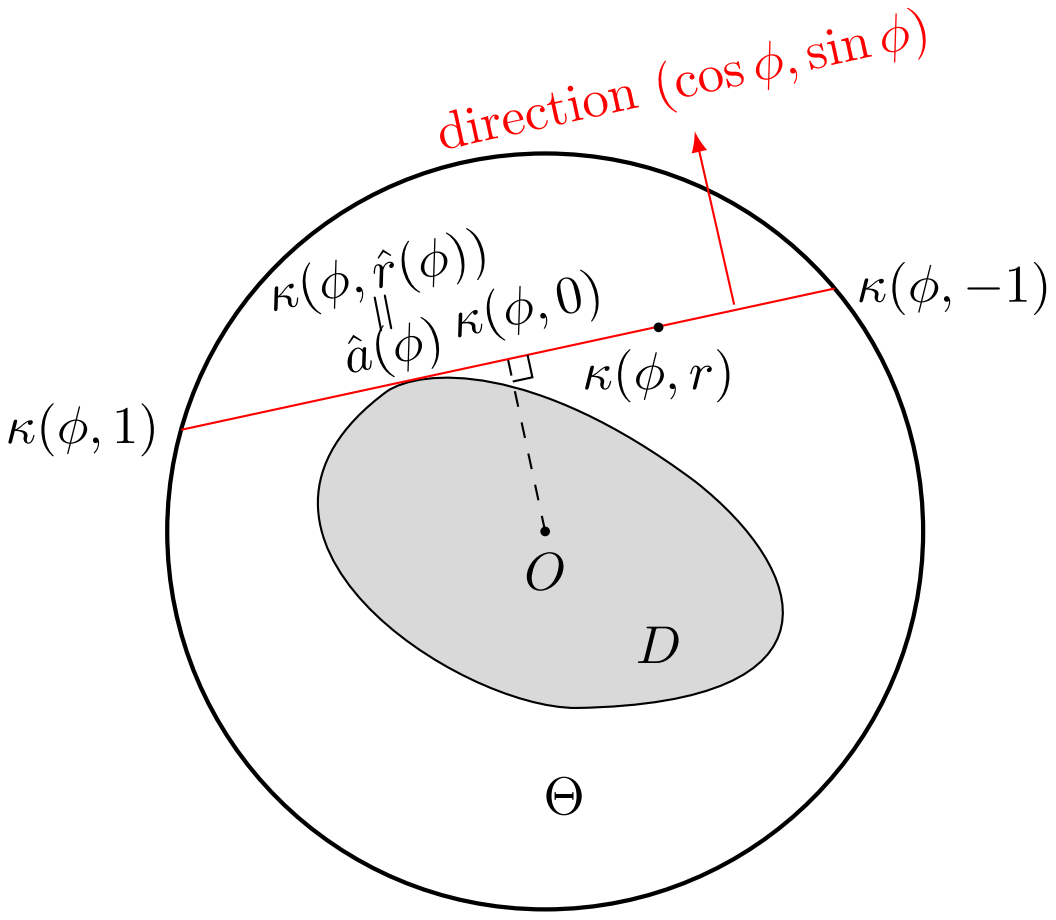
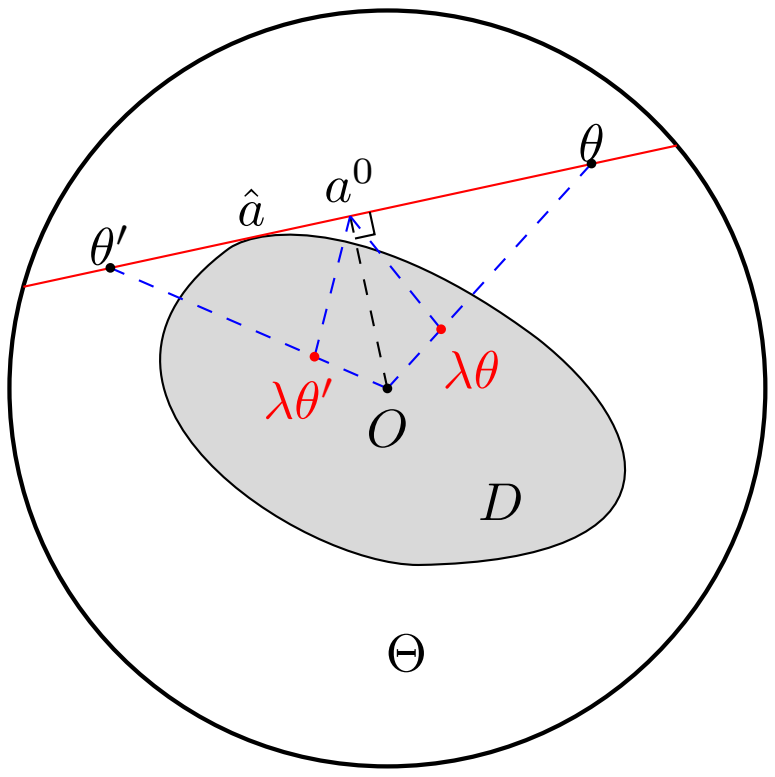

The following lemma allows us to express the principal's payoff over
$\Theta\setminus D$ as an integral over chords.

\begin{lem}\label{lem:changevariables}
For any measurable $h:\Theta\setminus D\to\mathbb R$ integrable with
respect to the state distribution, extending $h$ by zero on $D$, we have
\begin{align}
2\int_{\Theta\setminus D}h(\theta)f(\theta)\mathrm d\theta
=\int_\Phi\int_0^1
\bigl[&h(\kappa(\phi,-r))|J(\phi,-r)|\nonumber\\
&+h(\kappa(\phi,r))|J(\phi,r)|\bigr]
f(\kappa(\phi,r))\mathrm dr\mathrm d\phi,
\label{eq:changevariable}
\end{align}
where
\begin{equation}\label{eq:AbJacobian}
|J(\phi,r)|=\sqrt{1-s(\phi)^2}\,
\|\hat a(\phi)-\kappa(\phi,r)\|.
\end{equation}
\end{lem}

\begin{proof}
Consider first the parameterization
\[
\Psi(\phi,t)=
\bigl(s(\phi)\cos\phi-t\sin\phi,\,
      s(\phi)\sin\phi+t\cos\phi\bigr).
\]
This map is Lipschitz on $[0,2\pi]\times[-1,1]$. At every
$\phi\in G$, its absolute Jacobian is $|s'(\phi)-t|$.
Every point of $\mathrm{int}\Theta\setminus D$ lies on exactly two
supporting lines of $D$. The directions outside $G$ generate only a
null set of states: the set $([0,2\pi)\setminus G)\times[-1,1]$
has planar Lebesgue measure zero, and so does its image under the
Lipschitz map $\Psi$.

Write $q(\phi)=\sqrt{1-s(\phi)^2}$. The restriction of $\Psi$ to
\[
\{(\phi,t):\phi\in\Phi,\ |t|<q(\phi),\ t\neq s'(\phi)\}
\]
therefore has exactly two preimages for almost every state in
$\Theta\setminus D$, and none in $D$. The excluded points
$t=s'(\phi)$ have zero Jacobian. The area formula for Lipschitz maps,
with multiplicity, gives\footnote{See Chapter~2, Section~3, Theorem~3.3 and Remark~3.4(2) in \citet{Simon2018}.}
\[
2\int_{\Theta\setminus D}h(\theta)f(\theta)\mathrm d\theta
=\int_\Phi\int_{-q(\phi)}^{q(\phi)}
h(\Psi(\phi,t))f(\Psi(\phi,t))
|s'(\phi)-t|\mathrm dt\mathrm d\phi.
\]
The weighted area formula applies to measurable integrands; continuity
of $f$ is not required.

Substituting $t=rq(\phi)$ gives $\Psi(\phi,t)=\kappa(\phi,r)$ and
\[
|J(\phi,r)|=q(\phi)|s'(\phi)-rq(\phi)|
=q(\phi)\|\hat a(\phi)-\kappa(\phi,r)\|,
\]
which is (\ref{eq:AbJacobian}). Since
$\|\kappa(\phi,-r)\|=\|\kappa(\phi,r)\|$, radial symmetry gives
$f(\kappa(\phi,-r))=f(\kappa(\phi,r))$. Pairing $r$ and $-r$
yields (\ref{eq:changevariable}).
\end{proof}

The next lemma establishes the key inequality for performance comparison.
\begin{lem}
\label{lem:boundmidpoint} For every $\phi\in\Phi$ and $r\in(0,1]$,
\begin{align}
 & \ubar{V}_{D}(\kappa(\phi,-r))|J(\phi,-r)|+\ubar{V}_{D}(\kappa(\phi,r))|J(\phi,r)|\nonumber \\
\leq &
g(\|\lambda\kappa(\phi,-r)-\kappa(\phi,0)\|)|J(\phi,-r)|+g(\|\lambda\kappa(\phi,r)-\kappa(\phi,0)\|)|J(\phi,r)|,\label{eq:boundmidpoint}
\end{align}
with strict inequality if $\kappa(\phi,\hat{r}(\phi))\neq\kappa(\phi,0)$. 
\end{lem}

\begin{proof}
For notational simplicity, let $\theta\equiv\kappa(\phi,-r)$, $\theta'\equiv\kappa(\phi,r)$,
$\hat{a}\equiv\kappa(\phi,\hat{r}(\phi))$, and $a^{0}\equiv\kappa(\phi,0)$.
See Figure \ref{fig:prop-<1/2}. By (\ref{eq:AbJacobian}), to show
(\ref{eq:boundmidpoint}), it suffices to show 
\begin{align}
 & \ubar{V}_{D}(\theta)\times \|\hat{a}-\theta\|+\ubar{V}_{D}(\theta')\times
 \|\hat{a}-\theta'\|\nonumber \\
\leq &
g(\|\lambda\theta-a^{0}\|)\times\|\hat{a}-\theta\|+g(\|\lambda\theta'-a^{0}\|)\times\|\hat{a}-\theta'\|,\label{eq:boundmidpoint'}
\end{align}
with strict inequality if $\hat{a}\neq a^{0}$.
Since $\hat a\in C(\theta,D)\cap C(\theta',D)$, Lemma
\ref{lem: admissible_segment} and continuity of $v$ imply
$\ubar V_D(\theta)\leq g(\|\lambda\theta-\hat a\|)$ and
$\ubar V_D(\theta')\leq g(\|\lambda\theta'-\hat a\|)$. Hence,
\begin{equation}
\ubar{V}_{D}(\theta)\times\|\hat{a}-\theta\|+\ubar{V}_{D}(\theta')\times\|\hat{a}-\theta'\|\leq
g(\|\lambda\theta-\hat{a}\|)\times\|\hat{a}-\theta\|+g(\|\lambda\theta'-\hat{a}\|)\times\|\hat{a}-\theta'\|.\label{eq:boundtagentpoint}
\end{equation}
If $\hat{a}=a^{0}$, (\ref{eq:boundtagentpoint}) implies (\ref{eq:boundmidpoint'}).
Now, assume that $\hat{a}\neq a^{0}$. Equivalently, this means that
$\hat{r}(\phi)\neq0$. We show the desired inequality for $\hat{r}(\phi)>0$;
the other case is analogous. Since $\hat{r}(\phi)>0$, we have $\|\hat{a}-\theta\|>\|\hat{a}-\theta'\|$,
and $\|\lambda\theta-\hat{a}\|>\|\lambda\theta-a^{0}\|$ -- see Figure
\ref{fig:prop-<1/2}. Therefore, we have 
\begin{align*}
 & \ubar{V}_{D}(\theta)\times\|\hat{a}-\theta\|+\ubar{V}_{D}(\theta')\times\|\hat{a}-\theta'\|\\
\leq & g(\|\lambda\theta-\hat{a}\|)\times\|\hat{a}-\theta\|+g(\|\lambda\theta'-\hat{a}\|)\times\|\hat{a}-\theta'\|\\
= & [g(\|\lambda\theta-\hat{a}\|)+g(\|\lambda\theta'-\hat{a}\|)]\times\|\hat{a}-\theta'\|+g(\|\lambda\theta-\hat{a}\|)(\|\hat{a}-\theta\|-\|\hat{a}-\theta'\|)\\
\leq & [g(\|\lambda\theta-a^{0}\|)+g(\|\lambda\theta'-a^{0}\|)]\times\|\hat{a}-\theta'\|+g(\|\lambda\theta-\hat{a}\|)(\|\hat{a}-\theta\|-\|\hat{a}-\theta'\|)\\
< & [g(\|\lambda\theta-a^{0}\|)+g(\|\lambda\theta'-a^{0}\|)]\times\|\hat{a}-\theta'\|+g(\|\lambda\theta-a^{0}\|)(\|\hat{a}-\theta\|-\|\hat{a}-\theta'\|)\\
= & g(\|\lambda\theta-a^{0}\|)\times\|\hat{a}-\theta\|+g(\|\lambda\theta'-a^{0}\|)\times\|\hat{a}-\theta'\|,
\end{align*}
where the first inequality is (\ref{eq:boundtagentpoint}). The second
inequality comes from the fact that $\|\lambda\theta-\hat{a}\|+\|\lambda\theta'-\hat{a}\|\geq\|\lambda\theta-a^{0}\|+\|\lambda\theta'-a^{0}\|$
and $\|\lambda\theta-a^{0}\|=\|\lambda\theta'-a^{0}\|$, which in turn
implies $g(\|\lambda\theta-\hat{a}\|)+g(\|\lambda\theta'-\hat{a}\|)\leq g(\|\lambda\theta-a^{0}\|)+g(\|\lambda\theta'-a^{0}\|)$
since $g$ is decreasing and concave. The strict inequality holds
because (i) $\|\lambda\theta-\hat{a}\|>\|\lambda\theta-a^{0}\|$, which
in turn implies $g(\|\lambda\theta-\hat{a}\|)<g(\|\lambda\theta-a^{0}\|)$
since $g$ is strictly decreasing, and (ii) $\|\hat{a}-\theta\|>\|\hat{a}-\theta'\|$. 
\end{proof}


\begin{lem}
When $\lambda<\frac{1}{2}$, $D^{*}\equiv\{0\}$ is uniquely optimal 
\end{lem}

\begin{proof}

Since $\lambda < \frac{1}{2}$, for every $\phi\in\Phi$ and $r\in[-1,1]$, we have
$\|\lambda\kappa(\phi,r)-\kappa(\phi,0)\|\geq\|\lambda\kappa(\phi,r)-0\|$ by
elementary geometry -- see Figure \ref{fig:prop-<1/2}. This implies
$g(\|\lambda\kappa(\phi,r)-\kappa(\phi,0)\|)\leq g(\|\lambda\kappa(\phi,r)-0\|)=V_{\{0\}}(\kappa(\phi,r))$.
Then, by Lemma \ref{lem:boundmidpoint}, for every $\phi\in\Phi$
and $r\in(0,1]$, we have 
\begin{align}
 & \ubar{V}_{D}(\kappa(\phi,-r))|J(\phi,-r)|+\ubar{V}_{D}(\kappa(\phi,r))|J(\phi,r)|\nonumber \\
\leq & \ubar{V}_{\{0\}}(\kappa(\phi,-r))|J(\phi,-r)|+\ubar{V}_{\{0\}}(\kappa(\phi,r))|J(\phi,r)|,\label{eq:l<1/2keyinequality}
\end{align}
with strict inequality if $\hat{r}(\phi)\neq0$. Hence, $\mathbb{E}
[V_{D}(\theta); \Theta \backslash D] \leq \mathbb{E} [ V_{\{0\}}(\theta);
\Theta \backslash D]$ by (\ref{eq:changevariable}). Moreover, for every $\theta\in D\setminus\{0\}$, we have
$V_{D}(\theta)=g(\|\lambda\theta-\theta\|)<g(\|\lambda\theta-0\|)=V_{\{0\}}(\theta)$.
Since $D$ has nonempty interior and $f$ is positive almost everywhere,
the comparison on $D\setminus\{0\}$ is strict after integration.
Combining it with the comparison on $\Theta\setminus D$ gives
\[
\mathbb E_F[\ubar V_D(\theta)]
<\mathbb E_F[\ubar V_{\{0\}}(\theta)].
\]
Thus no full-dimensional convex delegation set is optimal.
The preliminary reduction rules out all other optimal sets except
singletons, among which $\{0\}$ is uniquely optimal.

\end{proof}


\begin{lem}
\label{lem:l>=00003D00003D00003D00003D00003D00003D00003D1/2optimality}
When $\lambda>\frac{1}{2}$, $D^{*}\equiv \Theta$ is uniquely optimal. 
\end{lem}
\begin{proof}
Since $\lambda > \frac{1}{2}$, for every $\phi\in\Phi$ and $r\in[-1,1]\setminus\{0\}$,
$\|\lambda\kappa(\phi,r)-\kappa(\phi,0)\|>\|\lambda\kappa(\phi,r)-\kappa(\phi,r)\|$
by elementary geometry. This implies
$g(\|\lambda\kappa(\phi,r)-\kappa(\phi,0)\|)<g(\|\lambda\kappa(\phi,r)-\kappa(\phi,r)\|)=V_{\Theta}(\kappa(\phi,r))$.
Then, by Lemma \ref{lem:boundmidpoint}, for every $\phi\in\Phi$
and $r\in(0,1]$, we have 
\begin{align}
 & \ubar{V}_{D}(\kappa(\phi,-r))|J(\phi,-r)|+\ubar{V}_{D}(\kappa(\phi,r))|J(\phi,r)|\nonumber \\
< & \ubar{V}_{\Theta}(\kappa(\phi,-r))|J(\phi,-r)|+\ubar{V}_{\Theta}(\kappa(\phi,r))|J(\phi,r)|.\label{eq:l>1/2keyinequality}
\end{align}
Hence, $\mathbb{E} [V_{D}(\theta); \Theta \backslash D ] \leq
\mathbb{E}[V_{\Theta}(\theta); \Theta \backslash D]$ by
(\ref{eq:changevariable}). It is obviously true that
$V_{D}(\theta)=V_{\Theta}(\theta)$ for any $\theta\in D$. Hence, $\mathbb{E}
[\ubar{V}_{D}(\theta); D ] \leq \mathbb{E}[ \ubar{V}_{{\Theta}} (\theta); D]$. Therefore,
we know $\mathbb{E} [\ubar{V}_{D}(\theta)] \leq \mathbb{E}[
\ubar{V}_{{\Theta}} (\theta)]$, establishing the optimality of $D^* = \Theta$.
For uniqueness, suppose $D\neq\Theta$. Since $D$ is closed and convex,
$\Theta\setminus D$ has positive area and hence positive probability.
Moreover, for every $\phi\in\Phi$ and $r>0$,
\[
|J(\phi,-r)|+|J(\phi,r)|
\geq 2r(1-s(\phi)^2)>0.
\]
Applying (\ref{eq:changevariable}) also with $h=1$, the strict paired
comparison in (\ref{eq:l>1/2keyinequality}) therefore implies
\[
\mathbb E_F[\ubar V_D(\theta)]
<\mathbb E_F[\ubar V_\Theta(\theta)].
\]
Finally, full delegation strictly outperforms $\{0\}$ when
$\lambda>1/2$, and $\{0\}$ is the best single-action menu.
The preliminary reduction then establishes uniqueness among all
nonempty compact subsets of $\Theta$.
\end{proof}

\begin{lem}
\label{lem_unique_disk_half}
When $\lambda=\frac{1}{2}$, $D^{*}$ is optimal if and only if $D^{*}=B(0,\rho)$
for some $\rho\in[0,1]$. 
\end{lem}

\begin{proof}
  First, we can apply the same argument as in the proof of Lemma
  \ref{lem:l>=00003D00003D00003D00003D00003D00003D00003D1/2optimality} to show
  the optimality of $\Theta$. The only difference is that inequality
  (\ref{eq:l>1/2keyinequality}) becomes
\begin{align}
 & \ubar{V}_{D}(\kappa(\phi,-r))|J(\phi,-r)|+\ubar{V}_{D}(\kappa(\phi,r))|J(\phi,r)|\nonumber \\
\leq & \ubar{V}_{\Theta}(\kappa(\phi,-r))|J(\phi,-r)|+\ubar{V}_{\Theta}(\kappa(\phi,r))|J(\phi,r)|,\label{eq:l=00003D00003D00003D00003D00003D00003D00003D1/2keyinequality}
\end{align}
with strict inequality if $\hat{r}(\phi)\neq0$, which affects the uniqueness
argument below.

\begin{figure}[htpb]
\centering \begin{tikzpicture}[every node/.style={font=\footnotesize}, scale = 2.5]
    \draw[thick] (0, 0) circle (1);
    \draw[fill=gray!30] (0, 0) circle (.464);
    \node at (.25, -.23) {$D$};
    \draw[red, thick] ({0.464 * cos(19)}, {0.464 * sin(19)}) arc (19:102:.464);
    \draw[dashed] ({(cos(40) + cos(164.4)) / 2}, {(sin(40) + sin(164.4)) / 2}) --
      (.3, .543);
    \draw[dashed] (0.3, 0.543) -- ({0.464 * cos(19) + 0.003}, {0.464 * sin(19) +
      0.003}) node[right, yshift=.1cm, xshift=-.1cm] {$\hat{a}'$};
    \draw[fill] (0.3, 0.543) circle (.01) node[above, rotate=12.3, xshift=.05cm]
      {$\theta$};
    \draw[dashed] (0.3, 0.543) -- (0, 0);
    \draw[fill] ({0.5 * 0.3}, {0.5 * 0.543}) circle (0.01) node[right]
      {$\lambda \theta$}; 
    \draw[dashed] (0, 0) -- ({(cos(40) + cos(164.4)) / 2}, {(sin(40) +
      sin(164.4)) / 2}) node[above, rotate=12.3, xshift=+.0cm, yshift=-0.02cm]
      {$\hat{a}$};
    \draw[fill] (0, 0) circle (.01) node[below] {$O$};
  \end{tikzpicture} \caption{Every ball is optimal when $\lambda=\frac{1}{2}$}
\label{fig:l=00003D00003D00003D00003D00003D00003D00003D1/2ball} 
\end{figure}
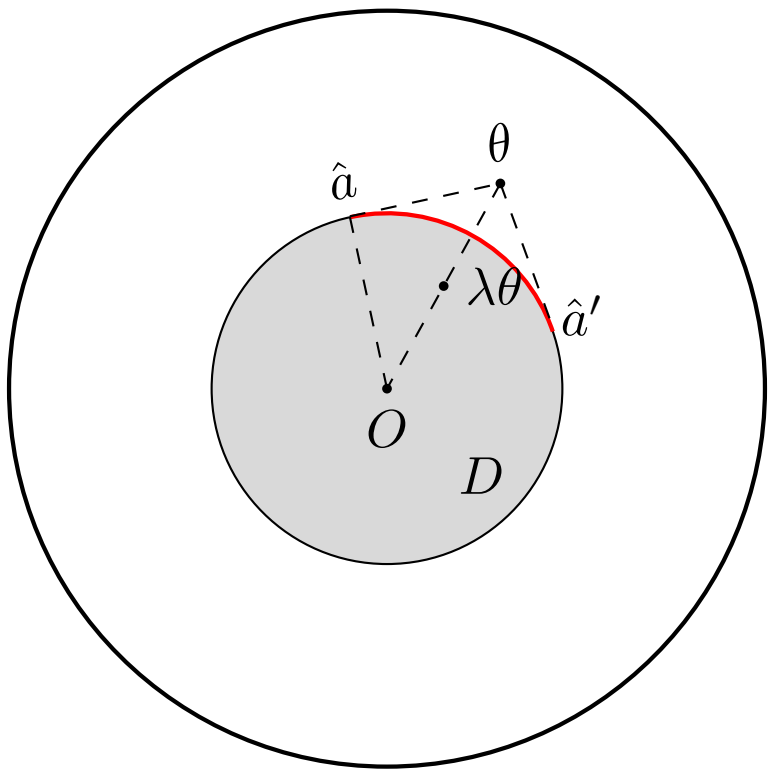

Second, consider $D=B(0,\rho)$ for $\rho\in[0,1)$. If $\rho=0$,
$\ubar V_D(\theta)=g(\|\theta\|/2)=\ubar V_\Theta(\theta)$
immediately. Suppose $0<\rho<1$. For $\theta\notin D$, the visible
set $C(\theta,D)$ is the arc between the two tangent points illustrated
in Figure \ref{fig:l=00003D00003D00003D00003D00003D00003D00003D1/2ball}.
Every action $a$ on this arc satisfies $a\cdot\theta\geq\rho^2$ and
hence
\[
\|a-\theta/2\|^2
=\rho^2-a\cdot\theta+\|\theta\|^2/4
\leq\|\theta\|^2/4,
\]
with equality at either tangent point. The visibility characterization
therefore gives $\ubar V_D(\theta)=g(\|\theta\|/2)
=\ubar V_\Theta(\theta)$. The same equality holds when $\theta\in D$,
since both delegation sets induce the choice $\theta$.

Finally, consider an optimal delegation set $D\subseteq\Theta$.
If $D$ is a singleton, it must be $\{0\}$ by the preliminary argument.
Otherwise, $D$ is convex and full-dimensional. Equality in the integrated
comparison and the strict part of Lemma \ref{lem:boundmidpoint} imply
$\hat r(\phi)=0$, and hence $s'(\phi)=0$, for almost every
$\phi\in\Phi$. At each differentiability point with $|s(\phi)|=1$,
we also have $s'(\phi)=0$, since $-1\leq s\leq1$. Thus $s'=0$
almost everywhere on $[0,2\pi]$. Because $s$ is Lipschitz, it is
absolutely continuous and therefore constant. Write $s\equiv\rho$.
Since $s(\phi)+s(\phi+\pi)\geq0$ and $s\leq1$, we have
$\rho\in[0,1]$. Hence $D=B(0,\rho)$.
\end{proof}

We now return to delegation sets in the original action space $A$.
If $D\cap\Theta=\emptyset$, Lemma \ref{lem:inD} gives a single action
$d\in D$ that weakly outperforms $D$. Since $d\neq0$, the preliminary
comparison shows that $D$ is strictly outperformed by $\{0\}$.
If $D\cap\Theta\neq\emptyset$, the same lemma gives
$\ubar V_D(\theta)\leq\ubar V_{D\cap\Theta}(\theta)$ in every state.
Thus the preceding comparisons establish optimality of the stated
candidates in the original problem.

If $\lambda>1/2$ and $D$ is optimal, $D\cap\Theta$ must be optimal
among sets contained in $\Theta$, so $D\cap\Theta=\Theta$.
Conversely, any delegation set containing $\Theta$ implements full
delegation, and its actions outside $\Theta$ are never chosen.
Hence $\Theta$ is the unique minimal optimum.
If $\lambda<1/2$ and $D$ is optimal, $D\cap\Theta=\{0\}$.
Theorem \ref{theorem:convex} implies that $\mathrm{co}D$ is also optimal,
so $(\mathrm{co}D)\cap\Theta=\{0\}$. If $D$ contained a nonzero
$d$, the segment $[0,d]\subseteq\mathrm{co}D$ would contain a nonzero
point of $\Theta$, a contradiction. Thus $D=\{0\}$.
At $\lambda=1/2$, both $\{0\}$ and $\Theta$ remain optimal in the
original problem.
\end{proof}

\begin{proof}[\textbf{Proof of Proposition \ref{prop:Ball-Robust} (Case II:
    $\delta >
  0$)}]
If the principal selects full delegation, then the agent will always pick his preferred action $a^*(\theta)$ for any $\theta$. In particular,
\[
(1+\delta)\theta\in
\argmax_{a\in A^*(\theta)}\|a-\lambda\theta\|,
\qquad\forall\theta.
\]
Consider an alternative max--min design problem $P'$ in which the
agent's preferred action is known to be $(1+\delta)\theta$.
Since this action belongs to $A^*(\theta)$, the visibility
characterization implies that the principal's worst-case payoff from
any fixed delegation set is weakly higher in $P'$.
Rescaling actions by $1+\delta$ yields the perfect-identification
problem with parameter $\lambda'=\lambda/(1+\delta)$ and loss function
$g_\delta(z)=g((1+\delta)z)$. The state density is unchanged, and
$g_\delta$ remains concave and strictly decreasing. We apply the
case $\delta=0$ established above.
By the case $\delta=0$ established above, when
$\lambda'=\frac{\lambda}{1+\delta}<1/2$, the unique max--min solution of the
alternative problem is to offer $D^*=\{0 \}$, which means that the principal's worst
payoff under any other $D'$ is strictly lower than under $D^*=\{0 \}$. In the
original problem, the principal's worst payoff under $D^*=\{0 \}$ is the same
as the principal's worst payoff under $D^*=\{0 \}$ in the alternative problem.
However, in the original problem, the principal's worst payoff under $D'$ is
weakly lower than the principal's worst payoff under $D'$ in the alternative
problem. Thus, when  $\lambda'=\frac{\lambda}{1+\delta}<1/2$, the unique
max--min solution of the original problem is to offer $D^*=\{0 \}$.

By the case $\delta=0$ established above, when
$\lambda'=\frac{\lambda}{1+\delta}>1/2$, the unique minimal max--min solution of the
alternative problem is to offer full delegation $D^*=B(0,(1+\delta))$, which
means the principal's worst payoff under any other $D'\not \supset D^*$ is
strictly lower than under $D^*=B(0,(1+\delta))$. Recall that any set $D' \supset
D^*$ is equivalent to full delegation. We therefore focus on the minimal delegation set
for stating uniqueness results.
In the original problem, the principal's worst payoff under
$D^*=B(0,(1+\delta))$ is the same as the principal's worst payoff under
$D^*=B(0,(1+\delta))$ in the alternative problem. In fact, in the worst case,
the agent simply chooses $(1+\delta)\theta$ at state $\theta$.  However, in the
original problem, the principal's worst payoff under $D'$ is weakly lower than
the principal's worst payoff under $D'$ in the alternative problem. Thus, when
$\lambda'=\frac{\lambda}{1+\delta}>1/2$, the unique minimal max--min solution
of the original problem is to offer $D^*=B(0,(1+\delta))$.

Finally, if $\lambda'=1/2$, both $\{0\}$ and $B(0,1+\delta)$ are
optimal in the alternative problem. Their worst-case payoffs are
unchanged when the principal faces the full correspondence $A^*$,
whereas the worst-case payoff from any other delegation set cannot
increase. Therefore, both delegation sets are optimal in the original
problem as well.
\end{proof}

\subsection{Proof of Proposition \ref{prop:mustconvex_correspondence}}

\begin{proof}[\textbf{Proof of Proposition \ref{prop:mustconvex_correspondence}}]
Consider an optimal delegation set $D$. By Proposition
\ref{prop:fulldimension} and condition
(\ref{eq:full_dimension_condition}), either $\mathrm{dim}D=0$ or
$\mathrm{dim}D=n$. In the former case, $D$ is a singleton, which is
convex. Suppose $\mathrm{dim}D=n$. We show that if $D$ is not convex,
its convexification strictly outperforms it, contradicting optimality.

Suppose that $D$ is not convex. There exists
a nonempty open ball $O$ such that $O\subseteq\mathrm{int}\mathrm{co}D\setminus D$.
Indeed, if $\mathrm{int}\mathrm{co}D\subseteq D$, closedness of $D$ and
$\mathrm{cl}(\mathrm{int}\mathrm{co}D)=\mathrm{co}D$ would imply $\mathrm{co}D\subseteq D$, contradicting
nonconvexity. Thus $\mathrm{int}\mathrm{co}D\setminus D$ is nonempty and open,
and contains such a ball. Since $O\subseteq A$, condition
(\ref{eq:corr_local_containment}) implies that
$\Theta'\equiv\{\theta\in\Theta:A^*(\theta)\subseteq O\}$
has positive probability.

Fix any $\theta\in\Theta'$. Since $A^*(\theta)\subseteq \mathrm{co}D$, every
possible preferred action is available under $\mathrm{co}D$, and hence
\[
\ubar V_{\mathrm{co}D}(\theta)=\min_{x\in A^*(\theta)}v(x,\theta).
\]
The minimum exists because $A^*(\theta)$ is compact and $v$ is
continuous. Choose $x_\theta\in A^*(\theta)$ attaining this minimum.
By construction, $x_\theta\in \mathrm{co}D\setminus D$. Lemma \ref{lem: coC}
therefore gives $ \{x_\theta\}=C(x_\theta,\mathrm{co}D)
\subseteq\mathrm{co}C(x_\theta,D)$.
Because $x_\theta\notin D$, it does not belong to $C(x_\theta,D)$.
A finite convex representation of $x_\theta$ thus allows us to write $
x_\theta=\lambda a+(1-\lambda)b$,
where $\lambda\in(0,1)$, $a\in C(x_\theta,D)$,
$b\in\mathrm{co}C(x_\theta,D)$, and $a\neq b$. Strict
quasiconcavity and quasiconcavity, respectively, imply
\[
v(x_\theta,\theta)
>
\min\{v(a,\theta),v(b,\theta)\}
\geq
\inf_{c\in C(x_\theta,D)}v(c,\theta).
\]
Using Lemma \ref{lem: admissible_segment} and continuity of $v$,
we obtain
\[
  \ubar V_D(\theta) =\inf_{x\in A^*(\theta)} \inf_{a\in C(x,D)}v(a,\theta)
  \leq\inf_{a\in C(x_\theta,D)}v(a,\theta)
  <v(x_\theta,\theta) =\ubar V_{\mathrm{co}D}(\theta).
\]
Thus convexification strictly improves the principal's worst-case
payoff in every state in $\Theta'$.

By Theorem \ref{theorem:convex},
$\ubar V_{\mathrm{co}D}(\theta)\geq\ubar V_D(\theta)$ in every other state.
Since $F(\Theta')>0$, taking expectations gives $ \mathbb{E}_F[\ubar
V_{\mathrm{co}D}(\theta)] > \mathbb{E}_F[\ubar V_D(\theta)]$,
contradicting the optimality of $D$. Therefore, every max--min
optimal delegation set is convex.
\end{proof}

\end{appendices}

\end{document}